\documentclass[12pt,journal,onecolumn]{IEEEtran}
\usepackage[T1]{fontenc}
\usepackage{amsmath,amssymb,amsthm,mathtools}
\usepackage{cite,booktabs,array,enumitem,graphicx,tikz}
\usepackage{needspace}
\usepackage[hidelinks,pdfauthor={Qi Chen and Minquan Cheng},pdftitle={Quasi-Uniform Arrays With Three Columns}]{hyperref}

\definecolor{ink}{gray}{0.15}
\setlist{itemsep=2pt,topsep=4pt,leftmargin=*}
\newtheorem{theorem}{Theorem}[section]
\newtheorem{proposition}[theorem]{Proposition}
\newtheorem{lemma}[theorem]{Lemma}
\newtheorem{corollary}[theorem]{Corollary}
\theoremstyle{definition}
\newtheorem{definition}[theorem]{Definition}
\newtheorem{example}[theorem]{Example}
\newtheorem{openproblem}{Open Problem}
\theoremstyle{remark}
\newtheorem{remark}[theorem]{Remark}
\newcommand{\Z}{\mathbb Z}
\newcommand{\CT}{\operatorname{CT}}
\newcommand{\lcm}{\operatorname{lcm}}
\newcommand{\one}{\mathbf 1}
\newcommand{\vv}{\boldsymbol{v}}
\newcommand{\profile}{\boldsymbol{g}}
\newcommand{\ra}{\mathbf r}
\definecolor{tealfig}{RGB}{0,102,113}
\definecolor{pale}{RGB}{230,240,243}
\allowdisplaybreaks[2]
\title{Quasi-Uniform Arrays With Three Columns}
\author{Qi Chen and Minquan Cheng%
\thanks{Qi Chen is with the School of Telecommunication Engineering, Xidian University, Xi'an 710071, China \mbox{(e-mail: \href{mailto:qichen@xidian.edu.cn}{qichen@xidian.edu.cn})}.}%
\thanks{Minquan Cheng is with the Key Laboratory of Education Blockchain and Intelligent Technology, Ministry of Education, and the Guangxi Key Laboratory of Multi-Source Information Mining and Security, Guangxi Normal University, Guilin 541004, China \mbox{(e-mail: \href{mailto:chengqinshi@hotmail.com}{chengqinshi@hotmail.com})}.}}
\begin{document}
\lefthyphenmin=3\relax
\righthyphenmin=3\relax
\maketitle
\begin{abstract}
For any positive integer $n$, an $n$-column array is quasi-uniform if, in every projection onto a nonempty set of columns, all tuples that occur have the same multiplicity.
A profile prescribes the number of distinct tuples in each such projection. It is realizable if some quasi-uniform array has exactly these counts.
We characterize realizability for three columns in terms of coverings of biregular bipartite graphs and give explicit constructions.
For arbitrary alphabet sizes, the coordinatewise logarithm of every three-column profile satisfying the elementary divisibility and size conditions is the entropy function of three finite-valued random variables. Consequently, information inequalities cannot rule out any such profile.
When the alphabet sizes are pairwise coprime (type~A), exactly one profile is realizable. The distinct rows of every realization form the full Cartesian product.
For alphabet sizes $pq,pr,qr$ with $p,q,r$ pairwise coprime (type~B), we classify all profiles with at most $3pqr$ distinct rows. Among profiles in this range that satisfy the elementary conditions, exactly five are unrealizable up to column permutation.
For equal alphabet sizes (type~C), we classify all admissible profiles with common alphabet size at most nine.
We also give an eventual divisibility criterion for realizability when all profile entries except the first alphabet size are scaled together.
\end{abstract}
\section{Introduction}\label{sec:introduction}
\subsection{The Realizability Problem}\label{sec:problem}
\IEEEPARstart{L}{et} $n$ be a positive integer. A finite array with $n$ columns is \emph{quasi-uniform} if, whenever we restrict its rows to a nonempty set of columns, all distinct tuples in the resulting projection have the same multiplicity. A \emph{profile} prescribes the number of distinct tuples in each of the $2^n-1$ projections. It is \emph{realizable} if some quasi-uniform array has these counts. Since all full rows occur equally often, keeping one copy of each preserves quasi-uniformity and the profile.

For $n=2$, the number of distinct pairs must be a positive multiple of both alphabet sizes $v_1,v_2$ and cannot exceed $v_1v_2$. Theorem~\ref{thm:two-columns} shows that these conditions suffice. Shifting both coordinates cyclically by one partitions the pairs into orbits of size $\lcm(v_1,v_2)$. Each orbit uses every symbol equally often within each column, so unions of orbits give every allowed count.

In this paper, we focus on quasi-uniform arrays with three columns. The main difficulty is that the three pair projections must arise from the same set of triples. The seven counts are the alphabet sizes $v_1,v_2,v_3$, the numbers $g_{ij}$ of distinct pairs in columns $i$ and $j$, and the number $N$ of distinct rows. For given $v_1,v_2,v_3$ and $N$, which triples $(g_{12},g_{13},g_{23})$ are possible?

The elementary divisibility and size conditions~\eqref{eq:divisibility}--\eqref{eq:conditional} do not settle this question, even for small alphabets. Consider the profile
\[
 (v_1,v_2,v_3;g_{12},g_{13},g_{23};N)=(3,3,3;6,6,6;12).
\]
Each symbol would occur four times and each supported pair twice. Fix a symbol in column~1. It occurs with two symbols in each of columns~2 and~3, so its four rows fill a $2\times2$ rectangle. Any two symbols in column~1 have a common neighbor in column~2, since two subsets of size two in a three-element set intersect. This common neighbor occurs with only two symbols in column~3. The two rectangles must therefore use the same two symbols in column~3. This holds for each pair of rectangles, leaving the third symbol unused.

Yet the coordinatewise logarithm of this profile is an entropy function. By continuity of binary entropy, there is a Bernoulli random variable $W$ with entropy $\log_2(3/2)$ bits. Let $B_1,B_2,B_3$ be independent fair bits, independent of $W$, and put $X_i=(W,B_i)$ for $i=1,2,3$. For every nonempty $A\subseteq\{1,2,3\}$,
\[
 H\big((X_i)_{i\in A}\big)=\log_2(3/2)+|A|.
\]
These are the required logarithms, although each $X_i$ takes four values.

Theorem~\ref{thm:entropic} shows that for arbitrary alphabet sizes the coordinatewise logarithm of every three-column profile satisfying~\eqref{eq:divisibility}--\eqref{eq:conditional} is an entropy function. Thus no inequality valid for all entropy functions can rule out any such profile.

\subsection{Related Work and Motivation}\label{sec:related}

Chan~\cite{Chan2001} expressed linear information inequalities in terms of projection sizes of quasi-uniform box assignments. Chan and Yeung~\cite{ChanYeung2002} related the same inequalities to finite groups. For three variables the closure of the entropy region is the polymatroidal region~\cite{ZhangYeung1997}. Exact entropicity on its boundary imposes further restrictions~\cite{Matus2006,ChenYeung2012}. Even when the entropies are attainable, the opening example raises two questions. Can they be attained by a quasi-uniform distribution? If so, how can one construct its support?

Variable-strength orthogonal arrays (VOAs) are quasi-uniform arrays. Let $M$ be a connected matroid of rank at least two on a column set $E$, let $r$ be its rank function, and let $v\ge2$ be an integer. Chen, Cheng, and Bai~\cite{ChenChengBai2021,ChenChengBai2025} showed that a random vector has the matroidal entropy function $(\log v)r$ if and only if it is uniformly distributed on the rows of a $\operatorname{VOA}(M,v)$. Such an array has $v^{r(E)}$ rows. In the projection onto any nonempty $A\subseteq E$, each tuple that occurs has multiplicity $v^{r(E)-r(A)}$. This gives quasi-uniformity and $g_A=v^{r(A)}$.

Chen, Cheng, and Bai~\cite[Def.~10]{ChenChengBai2025} also introduced \emph{mixed-level variable-strength orthogonal arrays} (MVOAs) by replacing the matroid with a loopless integer polymatroid of rank at least two on $E$. With $r$ now denoting its rank function, the same multiplicity formula shows that MVOAs are quasi-uniform with $g_A=v^{r(A)}$. The alphabet sizes $v_i=v^{r(\{i\})}$ can therefore differ from column to column. In this paper we allow arbitrary alphabet sizes and prescribe the pair levels and joint level individually.

Saleem, Thakor, and Tiwari~\cite{SaleemThakorTiwari2021} gave a recursive algorithm for verifying quasi-uniform entropy vectors. Thakor and Saleem~\cite[eq.~(30)]{ThakorSaleem2022} asked whether the logarithm of
\[
 (9,9,6;\,54,54,54;\,216)
\]
is a quasi-uniform entropy vector. This profile lies outside the MVOA class because $9$ and $6$ are not powers of a common integer $v\ge2$. Both projections involving the third column must contain every possible pair, since $9\cdot6=54$. Theorem~\ref{thm:two-complete} gives an affirmative answer, and Example~\ref{ex:216} specifies all $216$ rows. Thakor~\cite[Prop.~3]{Thakor2024} constructed another example with two complete pair supports, which we discuss in Section~\ref{sec:two-complete}.

Thakor and Tiwari~\cite{ThakorTiwari2025} studied constructions based on functional dependence, quasi-uniformity and independent random vectors, as well as converse bounds under entropy constraints. Lewis \emph{et al.}~\cite{Lewis2025} obtained an improved inner bound on a four-dimensional face of $\Gamma_3$ by studying a two-dimensional subset of that face. The sufficient condition for entropicity in Theorem~\ref{thm:entropic} depends only on the arithmetic of the seven levels and applies regardless of the face containing $\log g$. Section~\ref{sec:entropic-proof} relates the proof to the known criterion on a two-dimensional face.

For equal alphabet sizes, homogeneous Latin trades~\cite{Bagheri2012,MarbachJi2015} yield quasi-uniform arrays whose supported pairs all have the same multiplicity. Trade constructions give examples of realizing supports, and an obstruction to realizability rules out the corresponding trades. Section~\ref{sec:sym-cutoff} gives an example of a realizing support that cannot be decomposed into a trade.

\subsection{Main Contributions}\label{sec:contributions}

Fixing a symbol of the third column gives a bipartite graph on the first two alphabets. Its edges are the pairs occurring with that symbol. Uniformity prescribes the nonzero degrees in each graph, the degrees in their union and the number of graphs containing each edge. Theorem~\ref{thm:slices} shows that these three requirements characterize realizability for arbitrary alphabet sizes. They also explain the obstruction in Section~\ref{sec:problem}, where each graph must be a rectangle after isolated vertices are removed.

The three alphabet types arise by separating factors shared by all three sizes, by two sizes and by individual sizes. Divide $v_1,v_2,v_3$ by $d=\gcd(v_1,v_2,v_3)$ and let $p,q,r$ be the pairwise greatest common divisors of the quotients in the order $12,13,23$. No prime divides all three quotients, so $p,q,r$ are pairwise coprime. Removing $(pq,pr,qr)$ leaves three pairwise coprime integers. For instance, $(9,9,6)$ gives $d=3$, quotients $(3,3,2)$ and $(p,q,r)=(3,1,1)$. With coordinatewise multiplication,
\[
 (9,9,6)=
 \underbrace{(1,1,2)}_{\text{type A}}\cdot
 \underbrace{(3,3,1)}_{\text{type B}}\cdot
 \underbrace{(3,3,3)}_{\text{type C}}.
\]
Independent products multiply all seven levels. Section~\ref{sec:products} uses this observation to give a second realization of the example. Theorem~\ref{thm:product-obstruction} shows why a factorization of the alphabet sizes alone cannot settle the general problem.

\emph{Type A.} Pairwise coprimality forces the full Cartesian product. The support is therefore unique.

\emph{Type B.} For alphabet sizes $(pq,pr,qr)$, write the pair levels as $(apqr,bpqr,cpqr)$ and $N=Kpqr$. Simultaneous cyclic shifts give realizations of admissible profiles exactly for $K\le abc$ (Theorem~\ref{thm:Boffset} and Corollary~\ref{cor:coprime-cyclic}). Theorem~\ref{thm:main} classifies all admissible profiles for $K\le3$, including those beyond this range. There are exactly five exceptions up to column permutation, all at $K=3$. For $K\ge4$, Theorem~\ref{thm:linear-iiib} gives a linear sufficient bound on the smallest factor. Theorem~\ref{thm:max-all} shows that for each fixed $K$ only finitely many exceptions are possible, even when two factors remain small.

\emph{Type C.} For equal alphabet sizes $m$, write the pair levels as $(ma,mb,mc)$ and $N=Km$. Under two conditional independences, Theorems~\ref{thm:qua-parts} and~\ref{thm:qua-eventual} give a partition criterion, determine when all sufficiently large sizes work and establish the sharp order of the cutoff at $b=c=4a$, $K=4a^2$. For equal pair levels, Theorem~\ref{thm:symmetric-near} determines the possible sizes near maximum pair multiplicity by bounding the sizes of connected components. In particular, it rules out a $(3,4,11)$-Latin trade (Corollary~\ref{cor:trade-four}). For $m\le9$, Theorem~\ref{thm:small-equal} classifies all $357$ admissible profiles up to column permutation. Exactly $277$ are realizable.

\emph{Arbitrary alphabet sizes.} Theorem~\ref{thm:entropic} applies even to the five type~B exceptions and the $80$ excluded type~C profiles. When all levels except $v_1$ are scaled together, Theorem~\ref{thm:scale} identifies the least eventual period of realizability with the least positive scale at which the local pattern equations have a signed integer solution. The graph formulation also gives two ways to count labeled realizing supports in Section~\ref{sec:exact}.

\subsection{Organization of the Paper}\label{sec:organization}

Section~\ref{sec:preliminaries} develops the arithmetic of levels. Section~\ref{sec:basic} states the main results, and Section~\ref{sec:general} gives the covering criterion and general constructions. Table~\ref{tab:roadmap} locates the proofs. Sections~\ref{sec:matching-factors}--\ref{sec:max} treat type~B. The integer combinations of local patterns used in Section~\ref{sec:max} also yield the scaling theorem in Section~\ref{sec:scale}. Sections~\ref{sec:equal}--\ref{sec:small} treat type~C. Section~\ref{sec:geometry} returns to the entropy question raised by the opening example. Sections~\ref{sec:exact} and~\ref{sec:discussion} give exact tests, counts, verification results and open problems.

\begin{table}[!htbp]
\centering
\caption{Main results and where they are proved. Profiles are assumed admissible. Parameters for types B and C are given in Sections~\ref{sec:B} and~\ref{sec:C}.}\label{tab:roadmap}
\footnotesize
\renewcommand{\arraystretch}{1.18}
\setlength{\tabcolsep}{3pt}
\begin{tabular*}{\linewidth}{@{\extracolsep{\fill}}l>{\raggedright\arraybackslash}p{.211\linewidth}>{\raggedright\arraybackslash}p{.377\linewidth}ll@{}}
\toprule
Family & Hypotheses & Conclusion & Result & Proof\\
\midrule
General & Arbitrary sizes & Exact graph-covering criterion & \ref{thm:slices} & \ref{sec:slices}\\
A & Pairwise coprime sizes & Unique support, the full product & \ref{prop:minimal} & \ref{sec:A}\\
\midrule
B & $K\le abc$ & Balanced offsets realize the profile & \ref{thm:Boffset} & \ref{sec:B}\\
B & $K\le3$ & Exactly five exceptions, all at $K=3$ & \ref{thm:main} & \ref{sec:multiplier-two}, \ref{sec:finish}\\
B & $K\ge4$ & Suffices that $\min(p,q,r)\ge3K-1$ & \ref{thm:linear-iiib} & \ref{sec:linear-proof}\\
B & Fixed $K\ge2$ & Suffices that $\max(p,q,r)\ge R(K)$ for a computable $R(K)$ & \ref{thm:max-all} & \ref{sec:max-finish}--\ref{sec:max-explicit}\\
\midrule
C & $b=c=d$, $K=ad$ & Exact partition criterion & \ref{thm:qua-parts} & \ref{sec:qua-boundary}\\
C & Same family & Eventual realizability criterion and cutoff of order $a\log a$ at $d=4a$ & \ref{thm:qua-eventual} & \ref{sec:qua-short}--\ref{sec:qua-cutoff}\\
C & $a=b=c=d$, $\ell=d-k$, $k\ge1$, $d\ge(k+1)^2$ & Exactly the positive sums of sizes $d$ through $d+k$, with sharp cutoff & \ref{thm:symmetric-near} & \ref{sec:sym-cover}--\ref{sec:sym-cutoff}\\
C & $a=b=c=d\ge4$ & All $1\le\ell<d$ attainable iff $m\in\langle d,d+1\rangle$ & \ref{thm:all-symmetric} & \ref{sec:sym-cutoff}\\
C & $(3,4,m)$-Latin trades, $m\ge4$ & Exist iff $m\notin\{6,7,11\}$ & \ref{cor:trade-four} & \ref{sec:sym-cutoff}\\
C & $m\le9$ & $277$ realizable, $80$ excluded & \ref{thm:small-equal} & \ref{sec:small}\\
\midrule
General & Arbitrary sizes & $\log g$ is entropic on finite alphabets & \ref{thm:entropic} & \ref{sec:entropic-proof}\\
General & Scale all but $v_1$ & Computable least eventual period & \ref{thm:scale} & \ref{sec:scale-criterion}\\
General & Fixed symbol labels & Exact counts by constant term and slice multiplicities & \ref{thm:count}, \ref{cor:count-slices} & \ref{sec:count-exact}\\
C & Fixed $a,b,c,K$ with a realizable size & Count of realizable sizes up to a bound and least eventual period & \ref{prop:realizable-sizes} & \ref{sec:open-C}\\
\bottomrule
\end{tabular*}
\end{table}

\section{Level Functions and Arithmetic Preliminaries}
\label{sec:preliminaries}

For a positive integer $v$, write $[v]=\{0,\ldots,v-1\}$. In modular arithmetic we identify $[v]$ with the cyclic group $\Z_v=\mathbb Z/v\mathbb Z$. For a positive integer $n$, index the columns by $N_n=\{1,\ldots,n\}$. We abbreviate $\{i\}$ and $\{i,j\}$ to $i$ and $ij$ in subscripts and function arguments, and similarly for larger index sets when unambiguous. For a finite set $X$ and an integer $0\le k\le |X|$, $\binom{X}{k}$ is the family of its $k$-element subsets. Logarithms are to base two unless indicated otherwise.

\begin{definition}
Let $\vv=(v_1,\ldots,v_n)\in\Z_{>0}^n$. An array with alphabet sizes $\vv$ is a nonempty finite list of rows in $\prod_{i\in N_n}[v_i]$, with repetitions allowed. We require column $i$ to use every symbol of $[v_i]$ and allow a bijective relabeling of each alphabet.

For $A\subseteq N_n$, the \emph{projection} onto $A$ restricts each row to the columns in $A$, retaining multiplicities. Its \emph{support} is the set of distinct resulting tuples. The size $g_A$ of this set is the \emph{level} on $A$. The array is \emph{quasi-uniform} if, for each nonempty $A$, all tuples in the projection support have the same multiplicity.
\end{definition}

The \emph{level function} $g:2^{N_n}\to\Z_{>0}$ is given by $g(A)=g_A$. In particular, $g_i=v_i$ and $g_\emptyset=1$, since the projection onto $\emptyset$ contains only the empty tuple.

A \emph{profile} on $N_n$ is a family $\profile=(g_A)_{\emptyset\ne A\subseteq N_n}$ of positive integers specifying the desired levels. We identify it with the function $g$ obtained by adjoining $g_\emptyset=1$. A profile is \emph{realizable} if some quasi-uniform array has level function $g$. Such an array is a \emph{realization} of $\profile$, and its set of distinct rows is a \emph{realizing support}. A \emph{construction} is a procedure for producing a realization.

In a quasi-uniform array the full rows have a common multiplicity. Keeping one copy of each distinct row divides every projection multiplicity by this same integer and preserves all levels. We call the resulting set of rows a \emph{quasi-uniform support}. For three columns, write $N=g_{123}$ for the number of distinct rows and denote the support by $Q$, so that
\begin{equation}\label{eq:support}
 Q\subseteq[v_1]\times[v_2]\times[v_3],\qquad |Q|=N.
\end{equation}
For three columns we list the nonempty levels in the order
\[
 \profile=(v_1,v_2,v_3;g_{12},g_{13},g_{23};N)\in\Z_{>0}^7.
\]

In a support $Q$ realizing $\profile$, each tuple occurring on $A$ has multiplicity $N/g_A$. In particular, the multiplicities of a symbol in column $i$ and of a supported pair in columns $i,j$ are
\begin{equation}\label{eq:rho-lambda}
 \rho_i=\frac{N}{v_i},\qquad \lambda_{ij}=\frac{N}{g_{ij}}
 \qquad(i,j\in N_3,\ i\ne j).
\end{equation}

For distinct columns $i,j$ of any $n$-column array, the \emph{pair support graph} is the simple bipartite graph on disjoint copies of $[v_i]$ and $[v_j]$ whose edges are the pairs in the projection support. We call these \emph{supported pairs}. In a quasi-uniform array the graph is biregular, with degrees $g_{ij}/v_i$ and $g_{ij}/v_j$ on the two sides, by the extension count in Proposition~\ref{prop:level-calculus}.

\subsection{Level Calculus for an Arbitrary Number of Columns}\label{sec:levels}

A \emph{polymatroid} on $N_n$ is a nondecreasing submodular function $h:2^{N_n}\to\mathbb R_{\ge0}$ with $h(\emptyset)=0$. We identify $h$ with the vector of its $2^n-1$ nonempty coordinates. The \emph{polymatroidal region} $\Gamma_n\subseteq\mathbb R^{2^n-1}$ consists of these vectors.

Let $X=(X_i)_{i\in N_n}$ be a discrete random vector of finite joint entropy, with each $X_i$ taking values in a finite or countable alphabet. For $A\subseteq N_n$, write $X_A=(X_i)_{i\in A}$, with $X_\emptyset$ constant. The \emph{entropy function} of $X$ maps $A$ to $H(X_A)$. The \emph{entropy region} $\Gamma_n^*$ consists of all such functions, and its closure $\overline{\Gamma_n^*}$ is the \emph{almost entropic region}.

A random vector $X$ is \emph{quasi-uniform} if every nonempty subvector $X_A$ is uniform on its finite support. We call its entropy function \emph{quasi-uniform} as well. A uniform random row $X$ of a quasi-uniform array has this property. Each $X_A$ is uniform on the $g_A$ projected tuples in $\prod_{i\in A}[v_i]$, so the entropy function $h$ of $X$ satisfies
\begin{equation}\label{eq:entropy-levels}
 h(A)=H(X_A)=\log g_A,\qquad A\subseteq N_n.
\end{equation}
Let $\Theta_n^*$ be the set of level functions of $n$-column quasi-uniform arrays, allowing all finite alphabet sizes. For any candidate function $g:2^{N_n}\to\Z_{>0}$, write $g_A=g(A)$ and $(\log g)(A)=\log g_A$. Define
\begin{equation}\label{eq:theta-def}
 \Theta_n=\left\{g:2^{N_n}\to\Z_{>0}\ \middle|\ \begin{array}{l}
 g_\emptyset=1,\\
 g_B\mid g_A\text{ for }B\subseteq A\subseteq N_n,\\
 \log g\in\overline{\Gamma_n^*}
 \end{array}\right\}.
\end{equation}
For fixed alphabet sizes $\vv=(v_1,\ldots,v_n)$, write $\Theta_n^*(\vv)$ and $\Theta_n(\vv)$ for the respective sets restricted to $g_i=v_i$ for every $i\in N_n$.
In~\eqref{eq:theta-def} we require $\log g$ to be almost entropic. For three columns, $\overline{\Gamma_3^*}=\Gamma_3$ while $\Gamma_3^*$ is a proper subset of $\Gamma_3$~\cite{ZhangYeung1997,ChenYeung2012}.

\Needspace{7\baselineskip}
\begin{proposition}[Multiplicative monotonicity and submodularity]
\label{prop:level-calculus}
The level function of every quasi-uniform array on $N_n$ satisfies
\begin{align}
 &g_B\mid g_A\quad(B\subseteq A\subseteq N_n),\label{eq:general-div}\\
 &g_{A\cap B}g_{A\cup B}\le g_Ag_B
       \quad(A,B\subseteq N_n).\label{eq:general-submod}
\end{align}
Moreover, equality in \eqref{eq:general-submod} holds exactly when, for
every fixed tuple occurring on $A\cap B$, the set of its extensions on $(A\setminus B)\cup(B\setminus A)$ is the Cartesian product of the two corresponding sets of extensions.
\end{proposition}
\begin{proof}
Let the array have $L$ rows, counting repetitions. For $B\subseteq A$, each tuple occurring on $B$ appears in $L/g_B$ rows, and each of its extensions to $A$ appears in $L/g_A$ rows. Thus the number of distinct extensions is $(L/g_B)/(L/g_A)=g_A/g_B$, proving~\eqref{eq:general-div}. This count includes $B=\emptyset$, with one empty tuple.

Now let $C=A\cap B$ and $U=A\cup B$. Fix a tuple occurring on $C$. It has $g_A/g_C$, $g_B/g_C$ and $g_U/g_C$ extensions to $A$, $B$ and $U$, respectively. Restriction to $A$ and $B$ determines an extension to $U$ uniquely whenever it exists. Hence
\[
 \frac{g_U}{g_C}\le\frac{g_A}{g_C}\frac{g_B}{g_C}.
\]
Multiplication by $g_C^2$ gives~\eqref{eq:general-submod}. Since the counts are the same for every tuple on $C$, equality holds precisely when every pair of extensions to $A$ and $B$ of each such tuple occurs jointly.
\end{proof}

For a uniformly chosen row $X$, equality in~\eqref{eq:general-submod} is equivalent by~\eqref{eq:entropy-levels} to
$I(X_{A\setminus B};X_{B\setminus A}\mid X_{A\cap B})=0$.
When $A$ and $B$ are disjoint, it reduces to independence of $X_A$ and $X_B$.

Listing the support of a quasi-uniform random vector gives a quasi-uniform array with distinct rows. Thus the quasi-uniform entropy functions are precisely the functions $\log g$ with $g\in\Theta_n^*$. By~\eqref{eq:general-div} we obtain
\[
 \Theta_n^*\subseteq\Theta_n,\qquad
 \Theta_n^*(\vv)\subseteq\Theta_n(\vv).
\]

\begin{example}[Four binary columns]\label{ex:binary-four}
For $A\subseteq N_4$ put $g_A=2^{\min(2,|A|)}$. We have $g_B\mid g_A$ whenever $B\subseteq A$, and $\log g$ is the rank function of the uniform matroid $U_{2,4}$. To see that $\log g$ is almost entropic, take independent uniform random variables $X,Y$ on $\mathbb F_3$. Any two of the linear forms $X,Y,X+Y,X-Y$ are linearly independent over $\mathbb F_3$, so each pair is uniform on $\mathbb F_3^2$ and determines the other two variables. The entropy function of this vector is $(\log 3)\log g$. Since the almost entropic region is a cone, $g\in\Theta_4$.

Suppose a quasi-uniform array had these levels. Its four distinct rows would contain each binary pair once in every two columns. Order the rows by the first two columns as $00,01,10,11$. To contain each pair once with each of the first two columns, column~3 must read $0110$ or $1001$. The same holds for column~4. These last two columns thus contain only two distinct pairs, contradicting $g_{34}=4$. Hence $g\notin\Theta_4^*$.
\end{example}

\subsection{The Three-Column Arithmetic Outer Bound}\label{sec:arithmetic}

For $n=3$ we represent $g$ with $g_\emptyset=1$ by its profile $\profile$ in the coordinate order $1,2,3,12,13,23,123$. Thus $\Theta_3^*(\vv)$ consists of the realizable profiles with alphabet sizes $\vv$.

\Needspace{7\baselineskip}
\begin{proposition}[Elementary necessary conditions]\label{prop:elementary}
Every $\profile\in\Theta_3^*(\vv)$ has positive integer entries and satisfies, for
distinct $i,j,k\in N_3$,
\begin{align}
 v_i\mid g_{ij},\quad v_j\mid g_{ij},\quad g_{ij}\mid N,&
 \label{eq:divisibility}\\
 \max(v_i,v_j)\le g_{ij}\le v_i v_j,&\label{eq:pairbounds}\\
 \max(g_{12},g_{13},g_{23})\le N\le v_1v_2v_3,&\label{eq:totalbounds}\\
 v_iN\le g_{ij}g_{ik}.&\label{eq:conditional}
\end{align}
\end{proposition}

\begin{proof}
Equation~\eqref{eq:general-div} gives~\eqref{eq:divisibility}. Each projection contains at least as many tuples as any of its subprojections and at most as many as the product of its alphabet sizes. This gives~\eqref{eq:pairbounds} and~\eqref{eq:totalbounds}.
Fix a symbol in column $i$. By the extension count in Proposition~\ref{prop:level-calculus}, it has $g_{ij}/v_i$ neighbors in column $j$ and $g_{ik}/v_i$ in column $k$. Its $N/v_i$ distinct rows use distinct pairs of these neighbors. Thus
\[
 \frac{N}{v_i}\le
 \frac{g_{ij}}{v_i}\frac{g_{ik}}{v_i},
\]
which is \eqref{eq:conditional}.
\end{proof}

We call a profile \emph{admissible} if it satisfies~\eqref{eq:divisibility}--\eqref{eq:conditional}. For fixed alphabet sizes $\vv$, these profiles form $\Theta_3(\vv)$. Indeed, \eqref{eq:divisibility} gives all the required divisibilities. Taking logarithms of $N\ge g_{ij}$, $g_{ij}\le v_iv_j$ and $v_iN\le g_{ij}g_{ik}$ gives the nine elemental inequalities for $\Gamma_3$. Monotonicity and subadditivity imply the remaining size bounds. The assertion follows from $\overline{\Gamma_3^*}=\Gamma_3$. By Theorem~\ref{thm:entropic}, replacing $\overline{\Gamma_3^*}$ by $\Gamma_3^*$ in~\eqref{eq:theta-def} leaves $\Theta_3$ unchanged.

For $\vv=(3,3,3)$, the profile $(3,3,3;6,6,6;12)$ satisfies~\eqref{eq:divisibility}--\eqref{eq:conditional}, with equality in~\eqref{eq:conditional} for each $i$. The opening example shows that it is unrealizable. Thus $\Theta_3^*(\vv)\subsetneq\Theta_3(\vv)$ for these alphabet sizes.

\subsection{Local Greatest-Common-Divisor Parameters}\label{sec:local}
For distinct $i,j,k\in N_3$, set $d_{ij}=\gcd(v_i,v_j)$,
$d=\gcd(v_1,v_2,v_3)$, and
\begin{equation}\label{eq:localgcd}
 c_{123}=d,\qquad c_{ij}=\frac{d_{ij}}d,\qquad
 c_i=\frac{v_i d}{d_{ij}d_{ik}}.
\end{equation}
More generally, for $\emptyset\ne A\subseteq N_n$, define
$d_A=\gcd(v_i:i\in A)$ and
$c_A=\prod_{A\subseteq B\subseteq N_n}d_B^{(-1)^{|B\setminus A|}}$.
Put $m_A=\lcm(v_i:i\in A)$. To prove that each $c_A$ is a positive integer, fix a prime $p$. For a positive rational number $v$ let $\nu_p(v)$ be the exponent of $p$ in the numerator minus that in the denominator. For integers $t\ge1$ put $S_t=\{i\in N_n:\nu_p(v_i)\ge t\}$. Then $\nu_p(d_A)=\sum_{t\ge1}\one_{\{A\subseteq S_t\}}$, where $\one$ denotes the indicator of the stated condition.
For a fixed $t$, the contribution to the exponent of $p$ in $c_A$ is
\[
 \sum_{A\subseteq B\subseteq S_t}(-1)^{|B\setminus A|}
 =\one_{\{A=S_t\}},
\]
by the binomial theorem, with an empty sum if $A\not\subseteq S_t$. Thus $\nu_p(c_A)$ counts the indices $t$ with $S_t=A$. These exponents are nonnegative for every prime, proving integrality. For $d_A$ it counts those with $A\subseteq S_t$, and for $m_A$ those with $A\cap S_t\ne\emptyset$. In $\prod_{i\in A}v_i$ each $t$ contributes $|A\cap S_t|$. Consequently, with all products over nonempty $B\subseteq N_n$ satisfying the indicated conditions,
\begin{align}
 d_A&=\prod_{B\supseteq A}c_B,\qquad
 m_A=\prod_{B\cap A\ne\emptyset}c_B,\label{eq:local-general}\\
 \prod_{i\in A}v_i&=\prod_{B\cap A\ne\emptyset}c_B^{|A\cap B|}.\nonumber
\end{align}
We restrict the inversion to nonempty $A$. At the empty set, taking $d_\emptyset=1$ would give the reciprocal of $m_{N_n}$, which need not be integral. For $n=3$ the nonempty sets give~\eqref{eq:localgcd}.

\Needspace{7\baselineskip}
\begin{lemma}\label{lem:localgcd}
The parameters in \eqref{eq:localgcd} are positive integers. The three
$c_i$ are pairwise coprime, and so are $c_{12},c_{13},c_{23}$. For distinct $i,j,k\in N_3$,
\begin{align}
 v_i&=c_i c_{ij}c_{ik}d,\label{eq:vi-factor}\\
 M:=\lcm(v_1,v_2,v_3)&=c_1c_2c_3c_{12}c_{13}c_{23}d,\label{eq:M-factor}\\
 m_{ij}:=\lcm(v_i,v_j)&=M/c_k.\label{eq:mij-factor}
\end{align}
\end{lemma}

\begin{proof}
For a prime $p$, order the indices so that $e_i\le e_j\le e_k$, where $e_\ell=\nu_p(v_\ell)$ for $\ell\in N_3$.
By~\eqref{eq:localgcd}, the exponents of $p$ in $d,c_{jk},c_k$ are $e_i,e_j-e_i,e_k-e_j$, respectively. Those in $c_{ij},c_{ik},c_i,c_j$ are zero. Hence all factors are integral, and $p$ divides at most one of the three singleton factors and at most one of the three pair factors. Multiplying the indicated factors gives the exponents $e_i,e_j,e_k$ in the three alphabet sizes and $e_k$ in $M$. Omitting $c_k$ from $M$ leaves exponent $e_j$ in $m_{ij}$, and omitting $c_i$ or $c_j$ leaves exponent $e_k$ in the other two pair least common multiples.
\end{proof}

For a three-column profile, define the normalized pair levels $k_{ij}$ and multiplier $K$ by
\begin{equation}\label{eq:normalized}
 k_{ij}=g_{ij}/m_{ij},\qquad K=N/M.
\end{equation}
These are positive integers for every admissible profile. Conversely, let $k_{ij}$ and $K$ be positive integers. By~\eqref{eq:divisibility}--\eqref{eq:conditional} and Lemma~\ref{lem:localgcd}, the levels $g_{ij}=k_{ij}m_{ij}$ and $N=KM$ give an admissible profile precisely when the following conditions hold for all distinct $i,j,k\in N_3$.
\begin{align}
 1\le k_{ij}\le c_{ij}d,\qquad
 &1\le K\le c_{12}c_{13}c_{23}d^2,\label{eq:normalized-bounds}\\
 K\le k_{ij}k_{ik}c_{jk},\qquad
 &k_{ij}\mid Kc_k.\label{eq:normalized-conditions}
\end{align}
Divisibility in \eqref{eq:normalized-conditions} also gives $g_{ij}\le N$.

Table~\ref{tab:notation} collects the parameters used in the three-column results. We specify the scope of $d$ because its meaning changes when we specialize to equal alphabets.

\begin{table}[!htbp]
\centering
\caption{Notation for three columns. The indices $i,j,k$ are distinct. Slice parameters use column~3 as the index.}\label{tab:notation}
\small
\renewcommand{\arraystretch}{1.12}
\begin{tabular*}{\linewidth}{@{\extracolsep{\fill}}ll>{\raggedright\arraybackslash}p{.607\linewidth}@{}}
\toprule
Scope & Symbols & Meaning\\
\midrule
Levels & $v_i,g_{ij},N$ & Alphabet size, number of supported pairs, number of distinct rows\\
Support & $\rho_i,\lambda_{ij}$ & Multiplicities of a symbol and a supported pair, $N/v_i$ and $N/g_{ij}$\\
Factorization & $d_{ij},d$ & $\gcd(v_i,v_j)$ and $\gcd(v_1,v_2,v_3)$\\
 & $c_{ij},c_i$ & $d_{ij}/d$ and $v_i d/(d_{ij}d_{ik})$\\
 & $m_{ij},M$ & $\lcm(v_i,v_j)$ and $\lcm(v_1,v_2,v_3)$\\
Normalization & $k_{ij},K$ & Pair level $g_{ij}/m_{ij}$ and multiplier $N/M$\\
\midrule
Type B & $p,q,r$ & Pairwise coprime factors giving sizes $(pq,pr,qr)$\\
Types B and C & $a,b,c$ & Normalized pair levels in the order $12,13,23$\\
Type C & $m,d,\ell$ & Common size $m$. A repeated pair degree is denoted by $d$. In the symmetric case $\ell=K/d$ is the pair multiplicity.\\
\midrule
Slices & $s_1,s_2$ & Numbers of nonisolated vertices, $g_{13}/v_3$ and $g_{23}/v_3$\\
Union & $\Delta_1,\Delta_2$ & Degrees in the pair support graph, $g_{12}/v_1$ and $g_{12}/v_2$\\
\bottomrule
\end{tabular*}
\end{table}

\Needspace{8\baselineskip}
\subsection{Complete Classification With Two Columns}\label{sec:two-columns}

For two columns the profile lists the levels in the order $1,2,12$. Thus $g_{12}$ counts the distinct full rows.

\begin{theorem}\label{thm:two-columns}
Let $v_1,v_2$ be positive integers, $d_{12}=\gcd(v_1,v_2)$, and
$m_{12}=\lcm(v_1,v_2)$. A two-column profile $(v_1,v_2;g_{12})$ is
realizable if and only if
\begin{equation}\label{eq:two-column-criterion}
 g_{12}=km_{12},\qquad k\in\{1,\ldots,d_{12}\}.
\end{equation}
In particular, $\Theta_2^*(\vv)=\Theta_2(\vv)$.
\end{theorem}
\begin{proof}
Both $v_1$ and $v_2$ divide $g_{12}$, so $g_{12}=km_{12}$ for a positive integer $k$. Since $g_{12}\le v_1v_2=d_{12}m_{12}$, we have $k\le d_{12}$. Conversely, take
\begin{equation}\label{eq:two-column-construction}
 Q=\{(t\bmod v_1,(t+j)\bmod v_2):
       t\in[m_{12}],\ j\in[k]\}.
\end{equation}
The second entry minus the first, reduced modulo $d_{12}$, recovers $j$ since $0\le j<k\le d_{12}$. With $j$ known, the entries determine $t$ modulo both $v_1$ and $v_2$, hence modulo $m_{12}$. The $km_{12}$ rows are therefore distinct. For each $j$, every symbol in column $i$ occurs $m_{12}/v_i$ times, proving uniformity.
\end{proof}
\section{Three Alphabet Types and Main Results}\label{sec:basic}
In~\eqref{eq:vi-factor} the factors $c_i$, $c_{ij}$ and $d$ describe contributions from single columns, pairs of columns and all three columns, respectively. Sections~\ref{sec:A}--\ref{sec:C} study the three corresponding types of alphabet sizes. Section~\ref{sec:entropic-main} gives an entropy result for arbitrary alphabet sizes.

\subsection{Pairwise Coprime Alphabet Sizes}\label{sec:A}

\begin{proposition}[Minimal levels and type A]\label{prop:minimal}
For $\vv\in\Z_{>0}^3$, the componentwise least profile in $\Theta_3(\vv)$ is given by
\[
 g_A=\lcm(v_i:i\in A)\qquad(\varnothing\ne A\subseteq N_3).
\]
This profile is realizable. If $v_1,v_2,v_3$ are pairwise coprime (\emph{type A}), it is the only profile in $\Theta_3(\vv)$, and every realizing support is the full Cartesian product.
\end{proposition}

\begin{proof}
By~\eqref{eq:divisibility}, $\lcm(v_i:i\in A)\mid g_A$ for every nonempty $A\subseteq N_3$.
To attain all these lower bounds simultaneously, take
\begin{equation}\label{eq:minimal}
 Q=\{(t\bmod v_1,t\bmod v_2,t\bmod v_3):t\in[M]\},\qquad M=\lcm(v_1,v_2,v_3).
\end{equation}
Two indices give the same projection on $A$ precisely when their difference is divisible by every $v_i$ with $i\in A$, or equivalently by $\lcm(v_i:i\in A)$. Since this least common multiple divides $M$, each projected tuple occurs $M/\lcm(v_i:i\in A)$ times. For $A=N_3$ the multiplicity is one.
In type A, these least common multiples equal the corresponding products,
so the lower and upper support bounds coincide. In particular, $N=v_1v_2v_3$ forces full support.
\end{proof}

\subsection{Pairwise Shared Coprime Factors}\label{sec:B}

For \emph{type B}, the alphabet sizes are $(pq,pr,qr)$, where $p,q,r$ are pairwise coprime positive integers. Then $m_{12}=m_{13}=m_{23}=M=pqr$. With \emph{pair parameters} $a=k_{12}$, $b=k_{13}$, $c=k_{23}$ and multiplier $K=N/M$, the profile is
\begin{equation}\label{eq:B}
 (pq,pr,qr;\,apqr,bpqr,cpqr;\,Kpqr).
\end{equation}
For positive integers $a,b,c,K$, the elementary conditions~\eqref{eq:divisibility}--\eqref{eq:conditional} reduce to
\begin{equation}\label{eq:Bconditions}
 \begin{gathered}
 1\le a\le p,\qquad 1\le b\le q,\qquad 1\le c\le r,\\
 a\mid K,\quad b\mid K,\quad c\mid K,\qquad
 K\le\min(abr,acq,bcp).
 \end{gathered}
\end{equation}

Permuting the columns permutes the pairs $(p,a),(q,b),(r,c)$. We also use the parameterization~\eqref{eq:B} for positive integers $p,q,r$ that need not be pairwise coprime. In this case $pqr$ may differ from $M$ or from a pairwise least common multiple, so $a,b,c,K$ need not be the normalized parameters in~\eqref{eq:normalized}. For positive integer parameters, substituting~\eqref{eq:B} into~\eqref{eq:divisibility}--\eqref{eq:conditional} still gives~\eqref{eq:Bconditions} as the exact conditions for admissibility.

\begin{theorem}[Balanced offsets]\label{thm:Boffset}
Let $p,q,r$ be positive integers, not necessarily pairwise coprime. Let $a,b,c$ be positive integers with $a\le p$, $b\le q$ and $c\le r$. If $K$ is a positive multiple of $\lcm(a,b,c)$ and $K\le abc$, then the profile~\eqref{eq:B} is realizable.
\end{theorem}

\begin{proof}
We first construct a set $D$ of $K$ distinct offsets in $[a]\times[b]\times[c]$. Adding one to each coordinate modulo $a,b,c$, respectively, partitions the box into orbits of length $\ell=\lcm(a,b,c)$. Since $\ell\mid K$ and $K\le abc$, we may take $D$ to be the union of any $K/\ell$ orbits. Each orbit uses every value equally often in its coordinate. Thus in $D$ each first coordinate value occurs $K/a$ times, each second coordinate value $K/b$ times and each third coordinate value $K/c$ times.

For each $(x,y,z)\in\Z_p\times\Z_q\times\Z_r$ and $(\alpha,\beta,\gamma)\in D$, take the row
\begin{equation}\label{eq:Bconstruction}
 \big((x,y),(x+\alpha,z),(y+\beta,z+\gamma)\big),
\end{equation}
where the sums are taken modulo $p,q,r$, respectively. Each row determines $x,y,z$. The differences recover $\alpha,\beta,\gamma$ uniquely since $a\le p$, $b\le q$ and $c\le r$. Thus all $Kpqr$ rows are distinct.

A supported pair in columns $1,2$ determines $\alpha$ and all of $x,y,z$. A pair in columns $1,3$ determines $\beta$ and leaves only $z$ to be recovered once $\gamma$ is chosen. A pair in columns $2,3$ determines $\gamma$ and $z$, and subtraction of $\alpha,\beta$ recovers $x,y$. Thus each offset triple in $D$ with the prescribed coordinate gives exactly one extension. The three pair multiplicities are $K/a,K/b,K/c$, respectively.

For a fixed offset triple, specifying a symbol in column $1$, $2$ or $3$ leaves just $z$, $y$ or $x$ free, respectively. The singleton multiplicities are therefore $Kr,Kq,Kp$. Dividing the row count by these multiplicities and the pair multiplicities gives~\eqref{eq:B}.
\end{proof}

For $(v_1,v_2,v_3)=(2,3,6)$ we have $(p,q,r)=(1,2,3)$. The seven admissible profiles,
written as $(b,c,K)$ with $a=1$, are
\[
 \begin{gathered}
 (1,1,1),\ (1,2,2),\ (1,3,3),\ (2,1,2),\\
 (2,2,2),\ (2,2,4),\ (2,3,6).
 \end{gathered}
\]
All seven profiles satisfy $K\le abc$, so Theorem~\ref{thm:Boffset} shows that each is realizable.

More generally, when $p=1$, conditions~\eqref{eq:Bconditions} give $a=1$ and $K\le bc=abc$. The same construction then covers every admissible profile of the form~\eqref{eq:B}. For larger factors an admissible multiplier can exceed $abc$.
\begin{theorem}[Type B at small multipliers]\label{thm:main}
Let $p,q,r$ be pairwise coprime positive integers and let $a,b,c,K$ be positive integers satisfying~\eqref{eq:Bconditions}.
For $K=1$ or $2$, the profile~\eqref{eq:B} is realizable.
For $K=3$, it is unrealizable if and only if $a=b=c=1$ and, up to a permutation of the columns,
\[
 (p,q,r)\in\{(3,4,5),(3,4,7),(3,4,11),(3,4,17),(3,5,7)\}.
\]
\end{theorem}
We prove Theorem~\ref{thm:main} in Section~\ref{sec:finish}. For $K=3$, either $\min\{p,q,r\}\ge4$ or $\max\{p,q,r\}\ge18$ suffices for realizability. Both thresholds are sharp, as the exception $(3,4,17)$ shows. For larger multipliers, we first give a sufficient condition that requires all three factors to be large.

\Needspace{7\baselineskip}
\begin{theorem}[A linear bound on the smallest factor]\label{thm:linear-iiib}
Let $K\ge4$ be an integer. Every admissible profile~\eqref{eq:B} with multiplier $K$ and pairwise coprime factors $p,q,r$ is realizable if
\[
 \min\{p,q,r\}\ge3K-1.
\]
\end{theorem}

\Needspace{8\baselineskip}
The next result allows two factors to remain small.

\begin{theorem}[A bound on the largest factor]\label{thm:max-all}
For each integer $K\ge2$ there exists a computable positive integer $R(K)$ such that every admissible profile~\eqref{eq:B} with multiplier $K$ and pairwise coprime factors $p,q,r$ is realizable if
\[
 \max\{p,q,r\}\ge R(K).
\]
\end{theorem}

We prove Theorems~\ref{thm:linear-iiib} and~\ref{thm:max-all} in Sections~\hyperref[proof:linear-iiib]{\ref*{sec:linear-proof}} and~\hyperref[proof:max-all]{\ref*{sec:max-finish}}, respectively. For fixed $K\ge2$, Theorem~\ref{thm:max-all} confines all exceptions to $p,q,r<R(K)$, leaving only finitely many possibilities.

\subsection{Equal Alphabet Sizes}\label{sec:C}
For \emph{type C} all three alphabet sizes equal a positive integer $m$. With positive integer pair parameters $a,b,c$ and multiplier $K\in\Z_{>0}$, the profile and the elementary conditions~\eqref{eq:divisibility}--\eqref{eq:conditional} are
\begin{align}
 & (m,m,m;ma,mb,mc;mK),\label{eq:C}\\
 & 1\le a,b,c\le m,\quad a\mid K,\quad b\mid K,\quad c\mid K,\notag\\
 & K\le\min\{ab,ac,bc\}.\label{eq:Cconditions}
\end{align}
For~\eqref{eq:C}, the three pair support graphs are regular of degrees $a,b,c$, respectively, and the pair multiplicities are $K/a,K/b,K/c$. We may permute the columns so that $a\le b\le c$. Here and in Sections~\ref{sec:equal}--\ref{sec:small}, $d$ denotes a repeated pair degree. The common alphabet size is $m$.

For integers $1\le a\le d$, let $\mathcal M(a,d)$ consist of the integers $m\ge d$ for which the profile $(m,m,m;ma,md,md;mad)$ is realizable.

This is the case $b=c=d$ and $K=ad$ in~\eqref{eq:C}. A uniform random row $(X_1,X_2,X_3)$ of any realizing support satisfies
\[
 I(X_2;X_3\mid X_1)=I(X_1;X_3\mid X_2)=0.
\]
Let $\mathcal P(a,d)$ be the set of partitions of $d$ into parts of size at least $a$.
For $\lambda\in\mathcal P(a,d)$ and $a\le i\le d$, let $\lambda_i$ denote the number of parts of size $i$ in $\lambda$.
The number of variables in the following criterion depends only on $a$ and $d$.

\Needspace{9\baselineskip}
\begin{theorem}[Partition criterion under two conditional independences]\label{thm:qua-parts}
Let $a,d,m$ be integers with $1\le a\le d\le m$. Then $m\in\mathcal M(a,d)$ if and only if there are nonnegative integers $z_\lambda$ and $n_i$, indexed respectively by $\lambda\in\mathcal P(a,d)$ and $a\le i\le d$, such that
\begin{align}
 \sum_{\lambda}z_\lambda&=m,\qquad
 \sum_{\lambda}z_\lambda\lambda_i=d n_i\quad(a\le i\le d),\label{eq:qua-parts}\\
 z_\lambda>0 &\ \Longrightarrow\ 
 n_i\ge\lambda_i\quad(a\le i\le d).\label{eq:qua-parts-cap}
\end{align}
\end{theorem}

We prove Theorem~\ref{thm:qua-parts} in Section~\hyperref[proof:qua-parts]{\ref*{sec:qua-boundary}}. For fixed $a,d$, we next ask when every sufficiently large alphabet size belongs to $\mathcal M(a,d)$. Whenever this holds, define the \emph{realizability cutoff} $C(a,d)$ to be the least integer $m_0\ge d$ such that $m\in\mathcal M(a,d)$ for every integer $m\ge m_0$.

\Needspace{8\baselineskip}
\begin{theorem}[Eventual realizability and sharp order of the cutoff]\label{thm:qua-eventual}
Let $a,d$ be integers with $1\le a\le d$.
\begin{enumerate}[label=\textup{(\roman*)}]
\item If $a=1$, then $\mathcal M(1,d)$ contains every integer $m\ge d$. If $a\ge2$, then $\mathcal M(a,d)$ contains all sufficiently large integers if and only if $d\ge4a$ or $(a,d)=(2,6)$.
\item At $d=4a$, the cutoff satisfies
\[
 C(a,4a)=\Theta(a\log a)\qquad\text{as }a\to\infty.
\]
\end{enumerate}
\end{theorem}

Section~\ref{sec:qua-short} determines $\mathcal M(a,d)$ for $d<4a$. We complete the proof of Theorem~\ref{thm:qua-eventual}(i) in Section~\hyperref[proof:qua-eventual]{\ref*{sec:qua-large}} and prove part~(ii) in Section~\hyperref[proof:qua-cutoff]{\ref*{sec:qua-cutoff}}.

When $a=b=c=d$, condition~\eqref{eq:Cconditions} gives $K=d\ell$ for an integer $1\le\ell\le d$.
We call $(m,m,m;md,md,md;md\ell)$ the \emph{symmetric profile} with parameters $(m,d,\ell)$.
In any realizing support, each supported pair occurs $\ell$ times. At $\ell=d$, the only partition in $\mathcal P(d,d)$ is $(d)$, so Theorem~\ref{thm:qua-parts} gives $d\mid m$ as the exact criterion.

For $\ell<d$, put $k=d-\ell$. Write $\langle d,d+1,\ldots,d+k\rangle$ for the set of nonnegative integer combinations of the listed sizes. For $k=1,2,3$, the respective lower bounds on $d$ in the next theorem are $4,9,16$.

\Needspace{11\baselineskip}
\begin{theorem}[Symmetric profiles with pair multiplicity near its maximum]\label{thm:symmetric-near}
Let $k\ge1$ and $d\ge(k+1)^2$ be integers.
\begin{enumerate}[label=\textup{(\roman*)}]
\item For every integer $m\ge d$, the symmetric profile with parameters $(m,d,d-k)$ is realizable if and only if
\[
 m\in\langle d,d+1,\ldots,d+k\rangle.
\]
Equivalently, writing $m=hd+r$ with $0\le r<d$, the criterion is $r\le hk$.
\item The least integer $m_0\ge d$ for which this profile is realizable for every integer $m\ge m_0$ is
\[
 m_0=d\left\lceil\frac{d-1}{k}\right\rceil.
\]
\end{enumerate}
\end{theorem}

The proof of Theorem~\ref{thm:symmetric-near}(i) proceeds from the arithmetic equivalence in Section~\ref{sec:sym-cover} to necessity in Section~\hyperref[proof:sym-necessity]{\ref*{sec:sym-components}} and sufficiency in Sections~\ref{sec:sym-cyclic} and~\hyperref[proof:sym-sufficiency]{\ref*{sec:sym-mixed}}. We prove part~(ii) in Section~\hyperref[proof:sym-cutoff]{\ref*{sec:sym-cutoff}}.

For $k=1$, the criterion also determines when every multiplicity below $d$ is attainable. The realizing support may depend on the multiplicity.

\Needspace{6\baselineskip}
\begin{theorem}[Pair multiplicities for symmetric profiles]\label{thm:all-symmetric}
For integers $m\ge d\ge4$, the following statements are equivalent.
\begin{enumerate}[label=\textup{(\roman*)}]
\item For each integer $1\le\ell<d$, the symmetric profile with parameters $(m,d,\ell)$ is realizable.
\item The symmetric profile with parameters $(m,d,d-1)$ is realizable.
\item $m$ is a nonnegative integer combination of $d$ and $d+1$.
\end{enumerate}
For each integer $d\ge4$, the least integer $m_0\ge d$ for which the first statement holds for every integer $m\ge m_0$ is $d(d-1)$.
\end{theorem}

\Needspace{10\baselineskip}
For $m\le9$, the following theorem covers all $357$ admissible profiles of type~C up to column permutation.

\begin{theorem}[Classification through alphabet size nine]\label{thm:small-equal}
Let $1\le a\le b\le c\le m\le9$ be integers and let $K\le ab$ be a positive multiple of $\operatorname{lcm}(a,b,c)$. The profile $(m,m,m;ma,mb,mc;mK)$ is unrealizable if and only if one of the following holds.
\begin{enumerate}[label=\textup{(\roman*)}]
\item $b=c$, $K=ab$, and $\gcd(m,b)<a$.
\item $a=b=c=d\geq4$, $K=d(d-1)$, and
$m\bmod d>\lfloor m/d\rfloor$.
\item $(m,a,b,c,K)$ equals $(8,3,4,6,12)$ or $(9,4,6,8,24)$.
\end{enumerate}
\end{theorem}

We prove Theorem~\ref{thm:all-symmetric} in Section~\hyperref[proof:all-symmetric]{\ref*{sec:sym-cutoff}}. There we also deduce the exact existence criterion for $(3,4,m)$-Latin trades in Corollary~\ref{cor:trade-four}. For Theorem~\ref{thm:small-equal}, Sections~\ref{sec:equal-obstructions} and~\ref{sec:small-exclude} establish the exclusions and Sections~\ref{sec:small-general} and~\ref{sec:small-extra} give the realizations. Section~\hyperref[proof:small-equal]{\ref*{sec:small-equal}} completes the proof.

\Needspace{12\baselineskip}
\subsection{Entropicity of Admissible Profiles}\label{sec:entropic-main}

By~\eqref{eq:entropy-levels}, a uniform random row of a realizing support has entropy function $\log g$. The elementary conditions~\eqref{eq:divisibility}--\eqref{eq:conditional} suffice to attain these entropies even when the profile is unrealizable.

\begin{theorem}[Entropicity for arbitrary alphabet sizes]\label{thm:entropic}
For every admissible three-column profile $g\in\Theta_3$, there exist finite-valued random variables $X_1,X_2,X_3$ such that
\[
 H(X_A)=\log g_A\qquad(\emptyset\ne A\subseteq N_3).
\]
In particular, $\{\log g:g\in\Theta_3\}\subseteq\Gamma_3^*$.
\end{theorem}

We prove Theorem~\ref{thm:entropic} in Section~\hyperref[proof:entropic]{\ref*{sec:entropic-proof}}. Each $X_A$ has at least $g_A$ support points, with equality exactly when it is uniform on its support. Theorem~\ref{thm:slices} characterizes when all seven equalities can hold simultaneously.

\Needspace{10\baselineskip}
\section{Realizability Criteria and Constructions for Arbitrary Alphabet Sizes}\label{sec:general}
Throughout this section, let $\profile\in\Theta_3(\vv)$ be an admissible profile with alphabet sizes $\vv$. Thus the elementary conditions~\eqref{eq:divisibility}--\eqref{eq:conditional} of Proposition~\ref{prop:elementary} hold.

Theorem~\ref{thm:slices} characterizes realizability in terms of coverings of biregular bipartite graphs. In Section~\ref{sec:cyclic}, we consider realizations invariant under a simultaneous cyclic shift. In Sections~\ref{sec:two-complete}--\ref{sec:all-CI}, we investigate four special cases of the graph-covering problem in which the prescribed profile imposes additional structure on the slices. These cases lead to explicit constructions or necessary and sufficient conditions for realizability. Finally, in Sections~\ref{sec:products} and~\ref{sec:disjoint-unions}, we study two operations for obtaining new realizations from existing ones, namely, independent products and disjoint unions.

\subsection{A Graph-Covering Criterion for Realizability}\label{sec:slices}
In a realizing support $Q$, the \emph{slice} at $z\in[v_3]$ is the set of pairs $(x,y)$ such that $(x,y,z)\in Q$. Regard the slice as a bipartite graph on disjoint copies of $[v_1]$ and $[v_2]$. The union of the slices is the pair support graph for columns $1,2$. In each slice the two sides have $s_1,s_2$ nonisolated vertices of degrees $\lambda_{13},\lambda_{23}$, respectively. In the union the two degrees are $\Delta_1,\Delta_2$, and every edge belongs to $\lambda_{12}$ slices, where
\begin{equation}\label{eq:sliceparameters}
 \begin{gathered}
 s_1=g_{13}/v_3,\qquad s_2=g_{23}/v_3,\\
 \lambda_{13}=N/g_{13},\qquad \lambda_{23}=N/g_{23},\\
 \Delta_1=g_{12}/v_1,\qquad\Delta_2=g_{12}/v_2,\\
 \lambda_{12}=N/g_{12}.
 \end{gathered}
\end{equation}

\Needspace{10\baselineskip}
\begin{theorem}[Slice-cover criterion]\label{thm:slices}
An admissible profile $\profile$ is realizable if and only if there are matrices $U,B_z\in\{0,1\}^{v_1\times v_2}$, $z\in[v_3]$, with row and column indices in $[v_1]$ and $[v_2]$, satisfying the following conditions with parameters~\eqref{eq:sliceparameters}.
\begin{enumerate}[label=\textup{(\roman*)}]
\item every $B_z$ has exactly $s_1$ nonzero rows, each with sum $\lambda_{13}$, and
exactly $s_2$ nonzero columns, each with sum $\lambda_{23}$;
\item every row of $U$ has sum $\Delta_1$, and every column has sum $\Delta_2$;
\item $\sum_{z=0}^{v_3-1}B_z=\lambda_{12}U$ entrywise over the integers.
\end{enumerate}
\end{theorem}

\begin{proof}
For a realizing support, let $B_z$ be the indicator matrix of the slice at $z$ and $U$ that of the projection onto columns $1,2$. Each nonzero row of $B_z$ corresponds to a supported pair $(x,z)$, so its sum is $\lambda_{13}$. Since the slice contains $N/v_3$ rows of the array, the number of nonzero rows of $B_z$ is $(N/v_3)/\lambda_{13}=s_1$. The same count for columns gives $s_2$ and $\lambda_{23}$, proving (i).
Each first symbol has $(N/v_1)/\lambda_{12}=\Delta_1$ second neighbors, and each second symbol has $\Delta_2$ first neighbors, proving (ii). Finally, $\sum_z(B_z)_{xy}$ counts the extensions of $(x,y)$ and equals $\lambda_{12}U_{xy}$, proving (iii).

Conversely, given such matrices, take all triples $(x,y,z)$ for which $(B_z)_{xy}=1$. These rows are distinct. Each slice has
$s_1\lambda_{13}=N/v_3$ edges, so there are $N$ rows and all third symbols have
the correct multiplicity. By (i), the numbers of supported pairs in columns $1,3$ and $2,3$ are $v_3s_1=g_{13}$ and $v_3s_2=g_{23}$, with the prescribed multiplicities. By (ii) the matrix $U$ has $v_1\Delta_1=g_{12}$ ones, and by (iii) each corresponding pair occurs $\lambda_{12}$ times. The singleton counts in columns $1,2$ are thus $\lambda_{12}\Delta_i=N/v_i$ for $i=1,2$.
\end{proof}

\begin{table}[!htb]
\centering\small
\caption{Specialization of the exact slice criterion.}
\label{tab:slice-special}
\begin{tabular}{@{}lcc@{}}
\toprule
Quantity & Type B & Type C\\
\midrule
Alphabet sizes & $(pq,pr,qr)$ & $(m,m,m)$\\
Number of slices & $qr$ & $m$\\
Nonisolated vertices $(s_1,s_2)$ & $(bp,cp)$ & $(b,c)$\\
Slice degrees $(\lambda_{13},\lambda_{23})$ & $(K/b,K/c)$ & $(K/b,K/c)$\\
Degrees in the union $(\Delta_1,\Delta_2)$ & $(ar,aq)$ & $(a,a)$\\
Edge multiplicity $\lambda_{12}$ & $K/a$ & $K/a$\\
Number of rows & $Kpqr$ & $Km$\\
\bottomrule
\end{tabular}
\end{table}

Table~\ref{tab:slice-special} gives these parameters for types B and C. For example, in type C each of the $m$ slices has $b$ nonisolated first symbols and $c$ nonisolated second symbols. Their union is an $a$-regular bipartite graph.

\begin{figure}[!htb]
\centering
\begin{tikzpicture}[scale=.80]
\foreach \shift/\label in {0/{$B_0$},4/{$B_1$},8/{$B_2$},13/{$U$}}{
 \begin{scope}[xshift=\shift cm]
  \draw[step=1cm,gray!60,thin] (0,0) grid (3,2);
  \node at (1.5,2.48) {\label};
 \end{scope}
}
\foreach \xx/\yy in {0.5/1.5,2.5/0.5,5.5/1.5,4.5/0.5,10.5/1.5,9.5/0.5,
                     13.5/1.5,14.5/1.5,15.5/1.5,13.5/0.5,14.5/0.5,15.5/0.5}{
 \fill[ink] (\xx,\yy) circle (2.2pt);
}
\node at (3.5,1) {$+$};\node at (7.5,1) {$+$};\node at (12,1) {$=$};
\end{tikzpicture}
\caption{The six rows $(x,y,(x+y)\bmod 3)$ with $x\in[2]$ and $y\in[3]$. Rows of each grid index $x$ from top to bottom, and columns index $y$ from left to right, starting at zero. A dot in $B_z$ marks a pair occurring with $z$. Each slice is a matching of size two, and $B_0+B_1+B_2=U$ since every pair occurs once.}
\label{fig:slices}
\end{figure}
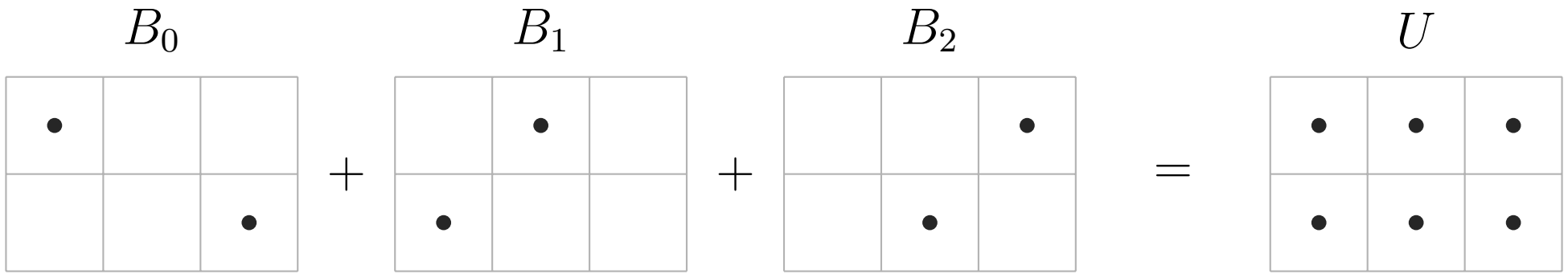

In Fig.~\ref{fig:slices}, $U$ represents the complete bipartite graph on two and three vertices. In general, both the graph and the slices are to be found. We seek a simple bipartite graph $G$ with degrees $\Delta_1$ on the first side and $\Delta_2$ on the second, together with $v_3$ spanning subgraphs satisfying condition~(i) of Theorem~\ref{thm:slices}. The subgraphs may repeat and must cover each edge of $G$ exactly $\lambda_{12}$ times.

\subsection{Compatible Cyclic Orbits}\label{sec:cyclic}

On $\Z_{v_1}\times\Z_{v_2}\times\Z_{v_3}$ consider the permutation
$(x_1,x_2,x_3)\mapsto(x_1+1,x_2+1,x_3+1)$, with addition in each cyclic group. A support is \emph{invariant} if this shift maps it onto itself.

For an invariant support, the slices in Theorem~\ref{thm:slices} satisfy $(B_{z+1})_{x+1,y+1}=(B_z)_{xy}$ with all indices taken cyclically. Thus $B_0$ determines all slices and is unchanged after $v_3$ shifts. We need only check~(i) for $B_0$. Both $\sum_z B_z$ and the indicator matrix $U$ of the union are constant on each orbit of $(x,y)\mapsto(x+1,y+1)$, so it suffices to check~(iii) at one pair per orbit. The shift cycles through all rows of $U$ and likewise through all columns, so the row sums are constant, as are the column sums. By~(i) and~(iii), $U$ has $N/\lambda_{12}=g_{12}$ ones, giving~(ii).

We now describe the orbits of triples. Recall that $M=\lcm(v_1,v_2,v_3)$, $d_{ij}=\gcd(v_i,v_j)$ and $d=\gcd(v_1,v_2,v_3)$. Each such orbit has length $M$. To label an orbit, choose a row in it and take integer representatives of its coordinates. Form the differences
\begin{equation}\label{eq:orbit-labels}
 (\alpha,\beta,\gamma)=(x_2-x_1,x_3-x_1,x_3-x_2),
\end{equation}
reduced modulo $d_{12},d_{13},d_{23}$, respectively. Each modulus divides both alphabet sizes involved, so the differences are independent of the representatives. They are constant along the orbit.
Let $\mathcal C$ be the subset of $\Z_{d_{12}}\times\Z_{d_{13}}\times\Z_{d_{23}}$ defined by
\begin{equation}\label{eq:compatible}
             \beta\equiv\alpha+\gamma\pmod d .
\end{equation}

\begin{lemma}[Orbit labels]\label{lem:orbitlabels}
The map~\eqref{eq:orbit-labels} from the set of simultaneous shift orbits to $\mathcal C$ is bijective, and
$|\mathcal C|=d_{12}d_{13}d_{23}/d=v_1v_2v_3/M$.
\end{lemma}
\begin{proof}
The differences in~\eqref{eq:orbit-labels} are unchanged by a simultaneous shift. Reducing all three differences modulo $d$ gives~\eqref{eq:compatible}, so the label belongs to $\mathcal C$.
Conversely, for $(\alpha,\beta,\gamma)\in\mathcal C$, fix integer representatives and choose an integer $w$ with
\begin{equation}\label{eq:CRT-w}
 w\equiv\beta\pmod{d_{13}},\qquad
 w\equiv\alpha+\gamma\pmod{d_{23}}.
\end{equation}
The generalized Chinese remainder theorem applies because the two right-hand sides agree modulo $\gcd(d_{13},d_{23})=d$. The orbit with this label is
\begin{equation}\label{eq:expanded-orbit}
 \{(t,t+\alpha,t+w): t\in[M]\},
\end{equation}
with the coordinates reduced modulo $v_1,v_2,v_3$, respectively. Indeed $w-\alpha\equiv\gamma\pmod{d_{23}}$. If two rows have the same label, the changes in their $i$th and $j$th coordinates agree modulo $d_{ij}$ for every pair $i,j$. The same theorem therefore gives a single shift realizing all three changes. This proves uniqueness, independently of the representatives.

For each of the $d_{12}d_{23}$ choices of $\alpha,\gamma$, exactly $d_{13}/d$ values of $\beta$ satisfy~\eqref{eq:compatible}. Alternatively, the $v_1v_2v_3$ rows split into orbits of size $M$, since a shift fixes a row precisely when all three $v_i$ divide it.
\end{proof}

\begin{theorem}[Cyclic seed criterion]\label{thm:cyclic}
Let $\profile$ be admissible with $K=N/M$ and $k_{ij}=g_{ij}/m_{ij}$ as in~\eqref{eq:normalized}. It has a realizing support invariant under the simultaneous shift if and only if $\mathcal C$ contains a
$K$-element subset whose three coordinate projections use
$k_{12},k_{13},k_{23}$ distinct values, respectively, each with
constant multiplicity in its projection.
\end{theorem}
\begin{proof}
An invariant support is a union of $K=N/M$ distinct orbits.
Each orbit uses every symbol in column $i$ exactly $M/v_i$ times.
In columns $i,j$ the pair repeats with period $m_{ij}=\lcm(v_i,v_j)$. The $m_{ij}$ distinct pairs are exactly those with the specified difference modulo $d_{ij}$, and each occurs $M/m_{ij}$ times per orbit. Thus $g_{ij}$ distinct pairs require $g_{ij}/m_{ij}=k_{ij}$ distinct differences. Each difference must occur among the labels exactly
\[
 \frac{N/g_{ij}}{M/m_{ij}}=\frac{K}{k_{ij}}
\]
times. Conversely, expanding the chosen labels by~\eqref{eq:expanded-orbit} gives $K$ disjoint orbits by Lemma~\ref{lem:orbitlabels}. The same counts give all the required multiplicities.
\end{proof}

For positive integers $a,b,c,K$, a \emph{balanced box} of size $K$ is a $K$-element subset of $[a]\times[b]\times[c]$ in which each element of $[a]$ occurs $K/a$ times in the first coordinate, each element of $[b]$ occurs $K/b$ times in the second, and each element of $[c]$ occurs $K/c$ times in the third.

\begin{lemma}[Balanced boxes]\label{lem:balanced}
For positive integers $a,b,c,K$, a balanced box of size $K$ in $[a]\times[b]\times[c]$ exists if and only if
\begin{equation}\label{eq:balancedcondition}
  \operatorname{lcm}(a,b,c)\mid K,\qquad K\le abc.
\end{equation}
\end{lemma}
\begin{proof}
The multiplicities in the three coordinates must be $K/a,K/b,K/c$, so $a,b,c$ divide $K$. Distinctness gives $K\le abc$. Conversely, simultaneous addition of one modulo $a,b,c$ partitions the box into orbits of length $\lcm(a,b,c)$. Each orbit uses every value equally often in its coordinate. Condition~\eqref{eq:balancedcondition} allows us to take the union of exactly $K/\lcm(a,b,c)$ such orbits.
\end{proof}

\Needspace{8\baselineskip}
\begin{corollary}\label{cor:coprime-cyclic}
Let $\profile$ be admissible, let $d=\gcd(v_1,v_2,v_3)$ and write
$K=N/M$ and $(a,b,c)=(k_{12},k_{13},k_{23})$ as in~\eqref{eq:normalized}.
If $d=1$, then $\profile$ has a realizing support invariant under the simultaneous shift if and only if~\eqref{eq:balancedcondition} holds.
For arbitrary $d$, condition~\eqref{eq:balancedcondition} is sufficient for such a support to exist whenever $a\le d_{12}/d$, $b\le d_{13}/d$ and $c\le d_{23}/d$.
\end{corollary}
\begin{proof}
If $d=1$, condition~\eqref{eq:compatible} is automatic. Relabeling the used values in each coordinate of the set in Theorem~\ref{thm:cyclic} gives a balanced box. Conversely, a balanced box embeds in the label space because $k_{ij}\le d_{ij}$ by admissibility. Lemma~\ref{lem:balanced} now gives the equivalence.

For arbitrary $d$, map each coordinate by $u\mapsto du\bmod d_{ij}$ from $[k_{ij}]$ to $\Z_{d_{ij}}$. The period is $d_{ij}/d$, so the assumed bounds give injectivity. All images are zero modulo $d$, hence satisfy~\eqref{eq:compatible}. Their multiplicities are unchanged, and Theorem~\ref{thm:cyclic} applies.
\end{proof}

For type B we have $d=1$, and $a,b,c$ divide $K$ by admissibility. Corollary~\ref{cor:coprime-cyclic} therefore shows that $K\le abc$ is both necessary and sufficient for an invariant realization.

\Needspace{5\baselineskip}
\begin{example}\label{ex:unequal-cyclic}
For $(v_1,v_2,v_3)=(4,6,9)$, we have $M=36$ and $(d_{12},d_{13},d_{23})=(2,1,3)$. Take the rows
\[
 (t\bmod4,\ (t+e)\bmod6,\ (t+2e)\bmod9),
 \qquad t\in[36],\quad e\in\{0,1\}.
\]
The two orbits have labels $(e,0,e)$. They use two, one and two distinct differences in the respective pair projections. Since $(m_{12},m_{13},m_{23})=(12,36,18)$, the pair levels are $2\cdot12$, $36$ and $2\cdot18$. The pair multiplicities are $3,2,2$, respectively, and the profile is $(4,6,9;24,36,36;72)$.
\end{example}
\begin{remark}\label{rem:cyclic-scope}
The four rows $(x,y,2x+y)$ with $x,y\in[2]$ realize $(2,2,4;4,4,4;4)$, since $(x,y)\mapsto2x+y$ is a bijection from $[2]^2$ onto $[4]$. An invariant support of size four would be a single orbit. On such an orbit $y-x$ is constant modulo two, so only two distinct first--second pairs occur. Thus this profile has no invariant realization.
\end{remark}

\subsection{Two Complete Pair Supports}\label{sec:two-complete}

When both pair supports involving column~3 are complete, \eqref{eq:sliceparameters} gives $s_1=v_1$ and $s_2=v_2$. Thus condition~(i) of Theorem~\ref{thm:slices} requires every slice to be a biregular graph with no isolated vertices. We construct each slice from disjoint pair orbits and choose the offsets so that every edge of $G$ occurs in exactly $\lambda_{12}$ slices, as required by~(iii).

\begin{theorem}\label{thm:two-complete}
Every admissible profile with $g_{13}=v_1v_3$ and $g_{23}=v_2v_3$ is realizable.
\end{theorem}
\begin{proof}
Put
\begin{equation}\label{eq:two-complete-parameters}
 m_{12}=\operatorname{lcm}(v_1,v_2),\quad a=g_{12}/m_{12},\quad r=N/(v_3m_{12}).
\end{equation}
Since $m_{12}\mid g_{12}$ and $v_3m_{12}=\operatorname{lcm}(g_{13},g_{23})$ divides $N$, both
$a$ and $r$ are positive integers.
For $z\in[v_3]$, $j\in[r]$, and $t\in[m_{12}]$ take the rows
\begin{equation}\label{eq:two-complete-construction}
       (t,\ t+((zr+j)\bmod a),\ z),
\end{equation}
reducing the first two entries modulo $v_1,v_2$, respectively.
Substituting $g_{13}=v_1v_3$ in $v_1N\le g_{12}g_{13}$ gives $N\le v_3g_{12}$, so $r\le a$. Combining this with $g_{12}\le v_1v_2$ and $g_{12}\mid N$ gives
\begin{equation}\label{eq:two-complete-bounds}
   1\le r\le a\le \gcd(v_1,v_2),\qquad a\mid v_3r.
\end{equation}
For fixed $z$, the $r$ consecutive integers $zr+j$ have distinct residues modulo $a$. These offsets lie in $[a]$, so they are distinct modulo $\gcd(v_1,v_2)$. As in~\eqref{eq:two-column-construction}, they give disjoint pair orbits of length $m_{12}$. Thus all rows are distinct. Each $z$ occurs $rm_{12}=N/v_3$ times, and each pair $(x_i,z)$ occurs $rm_{12}/v_i=N/g_{i3}$ times for $i=1,2$.

As $z,j$ vary, $zr+j$ runs through $[v_3r]$ once. Each offset occurs $v_3r/a$ times and contributes every pair in its orbit once per occurrence. This gives $am_{12}=g_{12}$ pairs, each with multiplicity $v_3r/a=N/g_{12}$.
\end{proof}

Thakor's quasi-uniform example~\cite[Prop.~3, eq.~(41)]{Thakor2024} has profile $(5,5,4;20,20,20;60)$. Here $g_{13}=g_{23}=5\cdot4$, so Theorem~\ref{thm:two-complete} applies with $m_{12}=5$, $a=4$ and $r=3$ in~\eqref{eq:two-complete-parameters}.

\begin{example}\label{ex:216}
The entropy vector in~\cite[eq.~(30)]{ThakorSaleem2022} is the coordinatewise logarithm of the profile
\begin{equation}\label{eq:216-profile}
                (9,9,6;54,54,54;216).
\end{equation}
Equation~\eqref{eq:two-complete-parameters} gives $m_{12}=9$, $a=6$, $r=4$.
An explicit realization consists of
\begin{equation}\label{eq:216construction}
       (t,(t+((4z+j)\bmod 6))\bmod 9,z)
\end{equation}
for $t\in[9]$, $z\in[6]$ and $j\in[4]$. For fixed $z$ the four offsets are distinct, and each gives a permutation of $[9]$. Thus the $216$ rows are distinct and every pair involving column~3 occurs four times. As $(z,j)$ varies, $4z+j$ runs once through $[24]$, so each of the six offsets occurs four times. Hence each supported first--second pair also occurs four times. The singleton multiplicities are $24,24,36$.
\end{example}

\begin{corollary}\label{cor:all-complete}
For alphabet sizes $\vv$, put $d=\gcd(v_1,v_2,v_3)$. If every pair support is complete, the possible numbers of distinct rows are exactly
\begin{equation}\label{eq:full-pair-N}
   N=\ell v_1v_2v_3/d,\qquad 1\le\ell\le d,\quad \ell\in\mathbb Z.
\end{equation}
\end{corollary}
\begin{proof}
For every prime, its largest exponent among the pair products is the sum of its two largest exponents among $v_1,v_2,v_3$. Thus the least common multiple of the pair products is $v_1v_2v_3/d$. It divides $N$, and $N\le v_1v_2v_3$ gives $\ell\le d$.

Conversely, retain the triples with $(x+y+z)\bmod d\in[\ell]$. For a fixed pair in columns $i,j$, exactly $\ell$ residue classes are allowed in column $k$, each with $v_k/d$ symbols. Every pair thus occurs $\ell v_k/d$ times, giving $N=\ell v_1v_2v_3/d$ rows. Summing over the $v_j$ choices in column $j$ gives $N/v_i$ occurrences of each symbol in column $i$.
\end{proof}

\subsection{Two Pairs That Determine the Row}\label{sec:pair-determines}

If each of the pairs of columns $(1,3)$ and $(2,3)$ determines the row, then $\lambda_{13}=\lambda_{23}=1$. By condition~(i) of Theorem~\ref{thm:slices}, each slice is therefore a matching of size $N/v_3$. Given a graph $G$ satisfying~(ii), replace each edge by $\lambda_{12}$ parallel edges. Condition~(iii) then requires a partition of these edges into $v_3$ such matchings.

\begin{theorem}\label{thm:pair-determines}
Every admissible profile with $g_{13}=g_{23}=N$ is realizable, with no further restriction on $g_{12}$.
\end{theorem}
\begin{proof}
The two-column construction~\eqref{eq:two-column-construction} gives $g_{12}$ pairs with $g_{12}/v_i$ neighbors per vertex in column $i=1,2$. Replace each pair by $N/g_{12}$ parallel edges. The resulting bipartite multigraph has $N$ edges and degrees $N/v_1$ and $N/v_2$. Its maximum degree $\Delta$ is at most $v_3$,
since $N\le v_i v_3$ for $i=1,2$.

We first obtain a proper edge coloring by the bipartite edge-coloring theorem (see, for example,~\cite[Cor.~3]{deWerra1971}). We give the matching argument since it is also used in Sections~\ref{sec:matrix-margins} and~\ref{sec:sym-mixed}. Add isolated vertices so that the two sides have equal size. The sums of the deficits $\Delta-\deg(x)$ on the two sides agree, since each side has degree sum $N$. Pairing these deficits by additional edges gives a $\Delta$-regular bipartite multigraph. In a regular bipartite multigraph of positive degree, counting edges from any vertex set on one side shows that its neighborhood is at least as large as the set. Hall's theorem gives a perfect matching. Removing it lowers every degree by one, so repetition decomposes the edges into $\Delta$ matchings. Discard the added edges and vertices, add empty matchings if necessary and assign the $v_3$ colors to these matchings.

The mean size of a color class is the integer $N/v_3$. Unless all classes have this size, choose one larger and one smaller. Apart from isolated vertices, their union consists of alternating paths and even cycles, including cycles of length two formed by parallel edges. Since cycles contribute equally to both classes, some path has one more edge of the larger class. Interchanging the two colors along this entire path preserves properness and reduces the sum of the absolute deviations from $N/v_3$ by two. Thus the procedure terminates with all classes of size $N/v_3$.

Record the endpoints and color of each edge as a row. Properness makes both projections onto columns $1,3$ and $2,3$ injective, even for parallel edges. The original degrees and edge multiplicities give the remaining singleton counts and the pair multiplicity $N/g_{12}$.
\end{proof}

When every pair determines the row, $g_{12}=g_{13}=g_{23}=N$. Substituting these equalities into~\eqref{eq:divisibility}--\eqref{eq:conditional} and applying Theorem~\ref{thm:pair-determines} gives the exact criterion
\begin{equation}\label{eq:pair-determines-conditions}
 v_i\mid N\quad(i=1,2,3),\qquad
 \max_i v_i\le N\le\min_{i<j}v_i v_j .
\end{equation}
\begin{proposition}\label{prop:row-label}
Every admissible profile with $v_i=N$ for some $i\in N_3$ is realizable.
\end{proposition}
\begin{proof}
Permute the columns so that $v_3=N$. For $i=1,2$, admissibility gives $N=v_3\le g_{i3}\le N$. Thus Theorem~\ref{thm:pair-determines} applies. In its construction one can assign a distinct third symbol to each of the $N$ edges.
\end{proof}

\Needspace{10\baselineskip}
\subsection{Two Conditional Independences}\label{sec:two-CI}

For a random row $(X_1,X_2,X_3)$ uniformly distributed on a realizing support, the equalities $v_i N=g_{12}g_{i3}$ for $i=1,2$ are equivalent to $I(X_2;X_3\mid X_1)=I(X_1;X_3\mid X_2)=0$. The double Markov property~\cite[Lemma~1]{KacedRomashchenko2013} gives a random variable determined by each of $X_1$ and $X_2$ separately, conditional on which $X_3$ is independent of $(X_1,X_2)$. Here the component of the pair $(X_1,X_2)$ in the pair support graph serves as this variable. Quasi-uniformity also prescribes how often each third symbol must occur across the components.

By~\eqref{eq:sliceparameters}, these equalities give $\lambda_{13}=\Delta_1$ and $\lambda_{23}=\Delta_2$. In Theorem~\ref{thm:slices}, condition~(iii) makes each slice a subgraph of $G$, while conditions~(i) and~(ii) imply that every nonisolated vertex has the same degree in the slice as in $G$. Consequently, a slice containing an edge must contain all adjacent edges and hence the entire connected component of that edge.

\Needspace{9\baselineskip}
\begin{theorem}\label{thm:two-CI}
Let $\profile$ be admissible and suppose $v_i N=g_{12}g_{i3}$ for $i=1,2$. Define the positive integers
\[
 d_{12}=\gcd(v_1,v_2),\quad a=\frac{g_{12}}{\lcm(v_1,v_2)},\quad
 s=\frac{N}{g_{12}},\quad w=\frac{d_{12}s}{v_3}.
\]
The profile is realizable if and only if there exist a positive integer $J$, integers $n_1,\ldots,n_J\ge a$ with sum $d_{12}$, and sets $S_1,\ldots,S_J\subseteq[v_3]$, with repetitions allowed, such that
\begin{equation}\label{eq:two-CI-parts}
 |S_j|=s\quad(1\le j\le J),\qquad \sum_{j:\,z\in S_j} n_j=w\quad(z\in[v_3]).
\end{equation}
\end{theorem}
\begin{proof}
By~\eqref{eq:divisibility}, $a$ and $s$ are positive integers. Put $u_i=v_i/d_{12}$ for $i=1,2$. The assumed equalities give $g_{i3}=v_i s$, so $u_iw=g_{i3}/v_3$ is integral for both $i$. The denominator of $w$ in lowest terms thus divides both $u_1$ and $u_2$. Since they are coprime, $w$ is an integer. Also, $v_i s=g_{i3}\le v_i v_3$ gives $s\le v_3$ and hence $w\le d_{12}$.

Suppose first that the profile is realizable. The support graph of columns $1,2$ has degrees $g_{12}/v_1=a u_2$ and $g_{12}/v_2=a u_1$. Each endpoint of an edge has $s$ third neighbors. All $s$ extensions of that edge belong to both neighbor sets, so these sets coincide and are constant throughout each component.

Index the components by $j=1,\ldots,J$. If component $j$ has $x$ and $y$ vertices on its two sides, counting its edges gives $x a u_2=y a u_1$. Coprimality yields $x=u_1 n_j$ and $y=u_2 n_j$ for an integer $n_j$. Since $y\ge a u_2$, we have $n_j\ge a$. Summing the first side sizes gives $\sum_j n_j=d_{12}$. Let $S_j$ be the common set of third neighbors in component $j$. Counting the first neighbors of a fixed $z$ gives
\[
 u_1\sum_{j:\,z\in S_j} n_j=g_{13}/v_3=u_1w,
\]
as required in~\eqref{eq:two-CI-parts}.

Conversely, partition the first and second alphabets into corresponding groups of sizes $u_1 n_j$ and $u_2 n_j$. For group $j$ start with two copies of $\Z_{n_j}$ and join each $x$ on the left to $x+t$ on the right for $t\in[a]$. These matchings are disjoint since $a\le n_j$. Replace each left and right vertex by $u_1$ and $u_2$ copies, respectively, and each edge by all pairs of its endpoint copies. Extend every resulting edge by all symbols of $S_j$.

There are $\sum_j a u_1u_2 n_j=g_{12}$ edges with $s$ extensions each, giving $N$ rows. For $i=1,2$, each symbol in column $i$ occurs $s a u_{3-i}=N/v_i$ times. By~\eqref{eq:two-CI-parts}, each $z$ has $u_iw=g_{i3}/v_3$ neighbors in column $i$, and each supported $i3$ pair occurs $a u_{3-i}=N/g_{i3}$ times. Thus every third symbol occurs $N/v_3$ times as well.
\end{proof}

\begin{corollary}\label{cor:two-CI-gcd}
Let $\profile$ be admissible with $v_i N=g_{12}g_{i3}$ for $i=1,2$.
Put $d_{12}=\gcd(v_1,v_2)$, $a=g_{12}/\lcm(v_1,v_2)$ and $w=d_{12}N/(v_3g_{12})$.
The condition $\gcd(d_{12},w)\ge a$ is sufficient for realizability. It is also necessary when $\min(w,d_{12}-w)\le 2a$.
\end{corollary}
\begin{proof}
We apply Theorem~\ref{thm:two-CI} with $s=N/g_{12}$. For $b=\gcd(d_{12},w)\ge a$ take $d_{12}/b$ parts of size $b$.
List the part indices in cyclic order $s$ times. For each $z\in[v_3]$ in turn, put $z$ into $S_j$ for each of the next $w/b$ indices $j$. These indices are distinct since $w/b\le d_{12}/b$. The identity $v_3w/b=d_{12}s/b$ shows that we use the entire list. Hence $|S_j|=s$ for every $j$, and the parts selected by each $z$ sum to $w$.

For necessity, suppose the profile is realizable and $\min(w,d_{12}-w)\le 2a$. If $w=d_{12}$, the gcd is $d_{12}\ge a$. Otherwise, when $w>2a$, replace every $S_j$ by its complement in $[v_3]$. This replaces $s$ by $v_3-s>0$ and $w$ by $d_{12}-w$ in the counting equations, preserving $\gcd(d_{12},w)$. We may therefore assume $0<w\le2a$.

Every part is selected by some third symbol because $s>0$. If $w<2a$, each symbol selects just one part, necessarily of size $w$. Thus $w\ge a$ and $w\mid d_{12}$. If $w=2a$, each symbol selects one part of size $2a$ or two of size $a$. Hence $a\mid d_{12}$ in this case, proving the claim.
\end{proof}

\begin{samepage}
\subsection{All Three Conditional Independences}\label{sec:all-CI}

The additional conditional independence $I(X_1;X_2\mid X_3)=0$ gives $v_3N=g_{13}g_{23}$, so $\lambda_{13}=s_2$ and $\lambda_{23}=s_1$ by~\eqref{eq:sliceparameters}. Hence condition~(i) of Theorem~\ref{thm:slices} forces each slice to be complete bipartite on its nonisolated vertices. By the argument in Section~\ref{sec:two-CI}, removing the isolated vertices from any slice therefore leaves exactly one connected component of $G$.

\Needspace{8\baselineskip}
\begin{theorem}\label{thm:blocks}
Let $\profile$ be admissible. Suppose that for all distinct $i,j,k\in N_3$,
\begin{equation}\label{eq:all-CI}
                     v_i N=g_{ij}g_{ik}.
\end{equation}
The profile is realizable if and only if the following number is an integer.
\begin{equation}\label{eq:block-parameters}
    t=\frac{v_1v_2}{g_{12}}=\frac{v_1v_3}{g_{13}}
      =\frac{v_2v_3}{g_{23}}.
\end{equation}
For $\{i,j,k\}=N_3$, let $r_i=N/g_{jk}$. Every realizing support is a disjoint union of $t$ Cartesian products, each with a factor of size $r_i$ in column $i$. For each $i$, these $t$ factors partition $[v_i]$.
\end{theorem}
\end{samepage}
\begin{proof}
For distinct $i,j,k$, equation~\eqref{eq:all-CI} gives
\[
 \frac{v_i v_j}{g_{ij}}=\frac{g_{ik}v_j}{N}
 =\frac{v_jv_k}{g_{jk}}.
\]
Thus the ratios in~\eqref{eq:block-parameters} agree. Since $r_i=N/g_{jk}$, we obtain $v_i=tr_i$, $g_{ij}=tr_ir_j$ and $N=tr_1r_2r_3$.

Suppose a realizing support exists. Use the component description in the proof of Theorem~\ref{thm:two-CI}. Here $s=N/g_{12}=r_3$ and
\[
 w=\frac{d_{12}r_3}{v_3}=\frac{d_{12}}t
   =\frac{g_{12}}{\lcm(v_1,v_2)}=a.
\]
In~\eqref{eq:two-CI-parts} each third symbol therefore selects exactly one component, of part size $a$. Every component is selected since $s>0$. Its two sides have sizes $v_1a/d_{12}=r_1$ and $v_2a/d_{12}=r_2$, and the degrees are $r_2$ and $r_1$, respectively. The component is complete bipartite, and all its edges extend by the same $r_3$ symbols. These third-neighbor sets partition $[v_3]$. There are $d_{12}/a=t$ components, proving integrality and the asserted decomposition.

Conversely, if $t$ is integral, take the rows
\begin{equation}\label{eq:blocks-construction}
 (jr_1+x_1,jr_2+x_2,jr_3+x_3),
 \qquad j\in[t],\quad x_i\in[r_i],
\end{equation}
Each column $i$ consists of $t$ disjoint groups of $r_i$ symbols. Each supported $ij$ pair has $r_k$ extensions, and each symbol in column $i$ occurs $r_jr_k$ times. These counts give the prescribed profile.
\end{proof}

\begin{example}\label{ex:noninteger}
Consider the profiles
\[
 (3,6,9;12,18,36;72),\quad (3,3,3;6,6,6;12)
\]
Both are admissible. In each, $g_{ij}=(2/3)v_iv_j$ for every pair and $N=(4/9)v_1v_2v_3$, so all three equalities in~\eqref{eq:all-CI} hold. By Theorem~\ref{thm:blocks}, a realizing support would have $v_1v_2/g_{12}=3/2$ blocks. Neither profile is realizable.
\end{example}

\subsection{Independent Products and Their Limitation}\label{sec:products}

Let $Q\subseteq X_1\times X_2\times X_3$ and $R\subseteq Y_1\times Y_2\times Y_3$ be quasi-uniform supports on the indicated finite alphabets. Their \emph{independent product} $Q\otimes R$ consists of the rows
\[
 ((x_1,y_1),(x_2,y_2),(x_3,y_3)),\qquad
 (x_1,x_2,x_3)\in Q,\quad (y_1,y_2,y_3)\in R.
\]
In the graph covering of Theorem~\ref{thm:slices}, the slice of $Q\otimes R$ at $(x_3,y_3)$ contains the edge from $(x_1,y_1)$ to $(x_2,y_2)$ precisely when $(x_1,x_2)$ is an edge of the slice at $x_3$ in $Q$ and $(y_1,y_2)$ is an edge of the slice at $y_3$ in $R$. Thus the union matrix $U$ and each slice matrix $B_{(x_3,y_3)}$ are Kronecker products of the corresponding matrices of the two factors. The numbers of nonisolated vertices and the degrees in~(i) and~(ii) multiply. The covering multiplicities in~(iii) also multiply, since the two slice indices can be chosen independently.

For $A\subseteq N_3$ let $g_A(Q)$ denote the level of $Q$ on $A$. A projected tuple of the product is specified by one projected tuple from each factor, and its multiplicity is the product of their multiplicities. Thus $Q\otimes R$ is quasi-uniform and
\begin{equation}\label{eq:productlevels}
 g_A(Q\otimes R)=g_A(Q)g_A(R).
\end{equation}
For the example in Section~\ref{sec:related}, take supports with profiles
\[
 (1,1,2;1,2,2;2),\quad (3,3,1;6,3,3;6),\quad (3,3,3;9,9,9;18).
\]
They exist by Proposition~\ref{prop:minimal}, Theorem~\ref{thm:Boffset} and Corollary~\ref{cor:all-complete}, respectively. Their product has all three pair levels equal to $54$ and $2\cdot6\cdot18=216$ rows, as in~\eqref{eq:216-profile}.

By~\eqref{eq:vi-factor}, the alphabet sizes $\vv$ are the coordinatewise product of the triples
\begin{equation}\label{eq:ABCfactor}
 \begin{gathered}
 (c_1,c_2,c_3),\quad (c_{12}c_{13},c_{12}c_{23},c_{13}c_{23}),\\
 (d,d,d).
 \end{gathered}
\end{equation}
By Lemma~\ref{lem:localgcd} these triples have types A, B and C, respectively. For this factorization, the least common multiples of the three alphabet sizes in the factors are $c_1c_2c_3$, $c_{12}c_{13}c_{23}$ and $d$. Their product is $M$. For the pair $ij$ the corresponding least common multiples are $c_ic_j$, $c_{12}c_{13}c_{23}$ and $d$. Thus the pairwise least common multiples multiply to $m_{ij}$. The type A normalized levels all equal one. If the type B and C supports have normalized pair levels $b_{ij},e_{ij}$ and multipliers $K_B,K_C$, respectively, their product with the type A support has
\begin{equation}\label{eq:product-normalized}
               k_{ij}=b_{ij}e_{ij},\qquad K=K_BK_C .
\end{equation}
Since $b_{ij}\mid K_B$ and $e_{ij}\mid K_C$, this particular factorization forces $k_{ij}\mid K$, whereas the
general condition requires only $k_{ij}\mid Kc_k$.

\begin{theorem}\label{thm:product-obstruction}
For integers $2\le s<m$ with $\gcd(s,m)=1$, the profile
$(s,m,m;sm,sm,sm;sm)$ is realizable but cannot arise from any finite independent
product in which each factor has type A, B or C.
\end{theorem}
\begin{proof}
Use the Latin rectangle
\begin{equation}\label{eq:truncated-Latin}
   Q=\{(x,y,(x+y)\bmod m):x\in[s],\ y\in[m]\}.
\end{equation}
Any two entries determine the third by modular addition or subtraction, since $[s]\subseteq[m]$. Each first symbol occurs $m$ times, and for each fixed first symbol both remaining columns run through $[m]$. This gives the stated profile.

Suppose this profile arose from a product as in the statement. In any type B or C factor, a prime dividing the first alphabet size also divides the size of at least one of the other two alphabets. It would then divide both $s$ and $m$, which are coprime. Thus the first alphabet in every such factor is a singleton. In a type A factor the support is Cartesian. Consequently every factor satisfies $N=v_1g_{23}$ for its own levels. By~\eqref{eq:productlevels} the same identity holds for the product, giving $sm=s^2m$, contrary to $s\ge2$.
\end{proof}
For $s=2$ and $m=3$, taking the first two rows of the addition table of $\Z_3$ gives the profile $(2,3,3;6,6,6;6)$ in Fig.~\ref{fig:slices}. Here $(k_{12},k_{13},k_{23})=(1,1,2)$ and $K=1$, so $k_{23}\nmid K$.

\Needspace{11\baselineskip}
\subsection{Disjoint Unions}\label{sec:disjoint-unions}

Suppose two quasi-uniform supports have disjoint alphabets in each column. The graph for their union is the disjoint union of the two graphs in Theorem~\ref{thm:slices}. Grouping the vertices by support makes $U$ block diagonal. Each third symbol belongs to just one support, so its slice matrix is zero outside the corresponding block. Thus conditions~(i)--(iii) hold for the union exactly when the seven parameters in~\eqref{eq:sliceparameters} agree across the two coverings. Equivalently, the singleton and pair multiplicities must agree. Indeed, the singleton multiplicities are $\Delta_1\lambda_{12}$, $\Delta_2\lambda_{12}$ and $s_1\lambda_{13}=s_2\lambda_{23}$, respectively, and the pair multiplicities are the $\lambda_{ij}$.

\begin{proposition}\label{prop:disjoint-union}
For $i=1,2$ let $Q_i$ be a three-column quasi-uniform support with $N_i$ distinct rows and levels $g_A^{(i)}=g_A(Q_i)$. Suppose the two alphabets in each column are disjoint. The union $Q_1\cup Q_2$ is quasi-uniform if and only if
\[
 \frac{N_1}{g_A^{(1)}}=\frac{N_2}{g_A^{(2)}}
 \qquad(\varnothing\ne A\subsetneq\{1,2,3\}).
\]
For each nonempty $A\subseteq N_3$, the levels satisfy $g_A(Q_1\cup Q_2)=g_A^{(1)}+g_A^{(2)}$.
\end{proposition}
\begin{proof}
For every nonempty $A$, the projections are disjoint since the alphabets are disjoint in each column. Their sizes therefore add. Every full row occurs once. In a nonempty proper projection, a tuple from $Q_i$ retains its multiplicity $N_i/g_A^{(i)}$ in the union. Uniformity holds precisely when these two multiplicities agree.
\end{proof}

\begin{example}\label{ex:boundary-gcd-not-necessary}
For fixed type C parameters $(a,b,c,K)$, each singleton multiplicity equals $K$ and the pair multiplicities are $K/a,K/b,K/c$, independently of $m$. Relabel the alphabets of any two realizing supports so that they are disjoint in each column. By Proposition~\ref{prop:disjoint-union} the union realizes the same parameters at the sum of the two alphabet sizes.

Take $(a,b,c,K)=(2,6,6,12)$. Here $d_{12}=m$ and $w=6$ in Corollary~\ref{cor:two-CI-gcd}. Since $\gcd(8,6)=2$ and $\gcd(9,6)=3$, both sizes satisfy its sufficient condition. Taking the disjoint union gives the profile \[(17,17,17;34,102,102;204).\] At size $17$ we have $\gcd(17,6)=1<2$. The necessity clause does not apply, since $\min(6,17-6)=6>2a$.
\end{example}

\section{Constructions and Realizability Criteria for Type B Profiles}
\label{sec:matching-factors}

For the admissible profiles~\eqref{eq:B} of Section~\ref{sec:B}, Theorem~\ref{thm:Boffset} gives a realization whenever $K\le abc$. For $K>abc$ and pairwise coprime $p,q,r$, Corollary~\ref{cor:coprime-cyclic} rules out supports invariant under the simultaneous cyclic shift. We therefore use Theorem~\ref{thm:slices} to construct coverings without this symmetry.

Section~\ref{sec:factor-methods} develops three constructions used here and in Sections~\ref{sec:kthree}--\ref{sec:max}. Section~\ref{sec:multiplier-two} proves Theorem~\ref{thm:main} for $K=2$. Section~\ref{sec:factors-two-three} treats all admissible multipliers for $p=2$, $q=3$ and $\gcd(r,6)=1$.

\subsection{Factor Addition, Matching Constructions, and Independent Products}\label{sec:factor-methods}

We allow the factors in~\eqref{eq:B} to have common divisors in this subsection, since such factors arise in intermediate constructions even when the given factors are pairwise coprime.

For fixed $p,q,a,b,c,K$, Table~\ref{tab:slice-special} shows that changing $r$ preserves the first alphabet, the numbers and degrees of nonisolated vertices in each slice, and the edge multiplicity. We can therefore combine two coverings by identifying their first vertex sets and keeping their second vertex sets disjoint.

\Needspace{8\baselineskip}
\begin{lemma}[Factor addition]\label{lem:factor-add}
Fix positive integers $p,q,r_1,r_2$ and $a,b,c,K$. If the profiles~\eqref{eq:B} with
factors $(p,q,r_1)$ and $(p,q,r_2)$ are realizable, so is the profile
with factors $(p,q,r_1+r_2)$. The same holds for addition in either
other factor.
\end{lemma}
\begin{proof}
Let $U_1,U_2$ be the union matrices in Theorem~\ref{thm:slices} for the two realizations. Identify the first alphabets of size $pq$ and use disjoint alphabets in each of columns~2 and~3. The new union matrix is $U=[\,U_1\ U_2\,]$. Extend each slice matrix by zero columns outside its own block. This preserves condition~(i). The row sums of $U$ are $ar_1+ar_2=a(r_1+r_2)$, and its column sums remain $aq$, as required by~(ii). The $q(r_1+r_2)$ slices cover each edge exactly $K/a$ times, giving~(iii).
Permuting columns proves the other two cases.
\end{proof}

Unless we specify other pair parameters, a triple of factors $(p,q,r)$ at multiplier $K$ denotes the profile~\eqref{eq:B} with $a=b=c=1$.

For factors $(t,m,m)$, Theorem~\ref{thm:slices} then asks for an $m$-regular bipartite graph on two sets of $tm$ vertices and $m^2$ slices covering each edge $K$ times. Each slice must have $t$ nonisolated vertices of degree $K$ on each side. We construct it as the union of $K$ edge-disjoint perfect matchings between these two sets of $t$ vertices.

\begin{lemma}[Repeated factors]\label{lem:matching}
Let $t,m,K$ be positive integers. The profile~\eqref{eq:B} with factors
$(t,m,m)$, $a=b=c=1$ and multiplier $K$ is realizable
whenever $m$ has a partition into positive integer parts satisfying
\[
 m=\ell_1+\cdots+\ell_s,\qquad K\le\ell_j\le t\quad(1\le j\le s).
\]
\end{lemma}
\begin{proof}
Take two copies of $\mathbb Z_m\times\mathbb Z_t$ as the first
two alphabets. For $i\in\mathbb Z_m$, $j\in N_s$ and
$h\in[\ell_j]$, form the matching
\[
 E_{i,j,h}=\{((i,x),(i+j-1,x+h)):x\in\mathbb Z_t\}.
\]
The additions in the two coordinates are modulo $m$ and $t$,
respectively. Give each $(i,j,h)$ a distinct third symbol whose
slice is the union of the $K$ matchings $E_{i,j,(h+u)\bmod\ell_j}$
for $u\in[K]$. Their indices are distinct since $K\le\ell_j$.
There are $m\sum_j\ell_j=m^2$ slices, each with $t$ vertices of degree $K$ on either side.
The two coordinate differences of an edge determine $j-1$ and $h$ since $s\le m$ and $\ell_j\le t$. Thus the matchings are edge-disjoint.
Each matching occurs in $K$ slices, one for each possible position in the cyclic list. For each $j$, every vertex belongs to $\ell_j$ matchings, giving degree $\sum_j\ell_j=m$ in their union.
Thus each pair support has size $tm^2$ and multiplicity $K$, with
singleton multiplicities $Km,Km,Kt$.
\end{proof}

We now combine the matching construction of Lemma~\ref{lem:matching} with factor addition to treat triples in which all three factors may be distinct.

\Needspace{6\baselineskip}
\begin{proposition}\label{prop:small-generators}
For an integer $k\ge2$ let $S_k$ consist of the integers greater than
$k$ of the form $ik+j(k+1)$ with $i,j$ nonnegative integers.
For every $(p,q,r)\in S_k^3$, the profile~\eqref{eq:B} with $a=b=c=1$ and $K=k$ is realizable.
\end{proposition}
\begin{proof}
The set $S_k$ is generated additively by
\[
 \mathcal D_k=\{k+1,2k,2k+1,3k\}.
\]
Indeed, two or more copies of $k$ can be grouped in twos and threes,
and a lone $k$ can be paired with a $k+1$.
By Lemma~\ref{lem:factor-add} it suffices to treat
$\mathcal D_k^3$. For $(t,m,m)$ in this set, partition $m$ into parts from $\{k,k+1\}$. Each part is at most $t$, so Lemma~\ref{lem:matching} applies.
If two factors are multiples of $k$, write the triple as $(t,ik,jk)$ up to permutation. Lemma~\ref{lem:matching} gives $(t,k,k)$ using one part of size $k$. Add $i$ copies along the second factor, then $j$ copies of $(t,ik,k)$ along the third.
The only remaining triples, up to permutation, are $(k+1,t,2k+1)$ with $t\in\{2k,3k\}$. Splitting the last factor as $k+(k+1)$ gives one triple with two multiples of $k$ and one with a repeated factor.
\end{proof}

\Needspace{10\baselineskip}
Corollary~\ref{cor:product-sums} uses the independent product of Section~\ref{sec:products} to combine two constructions. Theorem~\ref{thm:Boffset} supplies the prescribed pair parameters, and Proposition~\ref{prop:small-generators} allows us to increase the multiplier.

\begin{corollary}[A sufficient condition for $K>abc$]\label{cor:product-sums}
Let $p,q,r,a,b,c,K$ be positive integers satisfying~\eqref{eq:Bconditions} with $K>abc$. Put $L=\lcm(a,b,c)$ and $k=K/L$. The profile~\eqref{eq:B} is realizable if, for each $(x,d)\in\{(p,a),(q,b),(r,c)\}$, $x$ can be written as a sum, with repetitions allowed, of terms of the form
\[
 Pu,\qquad P\in\{d,\ldots,2d-1\},\qquad u\in\{k+1,2k,2k+1,3k\}.
\]
\end{corollary}
\begin{proof}
Since $L\mid K$ and $L\le abc<K$, $k$ is an integer at least two. Choose summands $Pu$, $Qv$ and $Rw$ from the decompositions of $p$, $q$ and $r$, respectively. Since $P\ge a$, $Q\ge b$ and $R\ge c$, Theorem~\ref{thm:Boffset} gives a realization for factors $(P,Q,R)$ with pair parameters $a,b,c$ and multiplier $L$. Since $u,v,w\in S_k$, Proposition~\ref{prop:small-generators} gives a realization for factors $(u,v,w)$ with pair parameters $1,1,1$ and multiplier $k$. By~\eqref{eq:productlevels}, their independent product has factors $(Pu,Qv,Rw)$, pair parameters $a,b,c$ and multiplier $Lk=K$.

Form this product for every choice of the three summands. For each fixed $Qv$ and $Rw$, apply Lemma~\ref{lem:factor-add} to add the summands of $p$. Repeating the operation for $q$ and then for $r$ gives the required realization.
\end{proof}

\subsection{Classification at Multiplier Two}\label{sec:multiplier-two}

For $K=2$, the only case outside the range of Theorem~\ref{thm:Boffset} is $a=b=c=1$. By Theorem~\ref{thm:slices} and Table~\ref{tab:slice-special}, each edge must then occur in two slices, and each slice must be $2$-regular on its $p$ nonisolated vertices on each side. When $p=2$, each slice is therefore a complete $2\times2$ rectangle. The construction below starts with such a covering for factors $(2,3,5)$.

\begin{theorem}\label{thm:all-k2}
For pairwise coprime $p,q,r$, every admissible profile~\eqref{eq:B} with $K=2$ is realizable.
\end{theorem}
\begin{proof}
If any pair parameter equals two, use Theorem~\ref{thm:Boffset}.
Otherwise $a=b=c=1$ and all factors are at least two.
By Proposition~\ref{prop:small-generators}, since $S_2$ contains every
integer at least three, only $(2,q,r)$ with $q,r$ odd and $3\le q<r$
remains up to permutation.

For $(2,3,5)$ take the following family $\mathcal F$ of triples
on $X=\{1,\ldots,6\}$, writing $ijk$ for $\{i,j,k\}$.
\[
 \begin{gathered}
 123,\ 124,\ 135,\ 146,\ 156,\\
 236,\ 245,\ 256,\ 345,\ 346 .
 \end{gathered}
\]
Each point occurs five times and each pair occurs twice. The incidence graph of $X$ and $\mathcal F$ therefore has degrees $5$ and $3$, respectively. For each $e\in\binom{X}{2}$, take the complete rectangle between the two points of $e$ and the two triples containing $e$. These $15$ slices cover each incidence $(x,F)$ twice, once for each pair $e\subset F$ containing $x$. By Theorem~\ref{thm:slices}, the $60$ rows $(x,F,e)$ with $x\in e\subset F$ realize the required profile.

Starting from this array, use Lemma~\ref{lem:factor-add} to add $(r-5)/2$ copies of $(2,3,2)$ along
the last factor and then $(q-3)/2$ copies of $(2,2,r)$ along the
middle factor. In each summand the repeated factor is two, so Lemma~\ref{lem:matching} applies with one part of size two.
\end{proof}

\Needspace{15\baselineskip}
\subsection{Classification for Factors Two and Three}\label{sec:factors-two-three}

We now fix $p=2$ and $q=3$, assume $\gcd(r,6)=1$ and allow $K$ to vary. For $K>abc$, both cases in Theorem~\ref{thm:two-three-family} lead to coverings by complete rectangles. The equality attained in~\eqref{eq:Bconditions} determines how we apply Theorem~\ref{thm:slices}. We index the slices by column~3 when $K=bcp$ and by column~2 when $K=acq$.

\begin{theorem}\label{thm:two-three-family}
Let $(p,q)=(2,3)$ and let $r$ be a positive integer coprime to six.
Let $a,b,c,K$ be positive integers satisfying~\eqref{eq:Bconditions}.
If $K\le abc$, the profile~\eqref{eq:B} is realizable.
If $K>abc$, the parameters have one of the two forms below, with $c$ or $d$ a positive integer. In each case the profile is realizable if and only if the indicated condition holds.
\[
 \begin{array}{c|l}
 (a,b,c,K)&\text{Condition}\\ \hline
 (1,1,c,2c)& r\ge5c\\
 (1,2,2d,6d)& r\ge10d,\ (r,d)\ne(13,1).
 \end{array}
\]
\end{theorem}
\begin{proof}
The case $K\le abc$ follows from Theorem~\ref{thm:Boffset}. Suppose $K>abc$.
Since $abc<K\le\min(2bc,3ac)$, we have $a=1$ and $b\le2$.
As $c\mid K$, either $b=1$ and $K=2c$, or $b=2$ and $K=3c$.
In the latter case $2\mid K$, so $c=2d$.
Write $X,Y,Z$ for the alphabets of sizes $6,2r,3r$, respectively.
In any realizing support, $g_{12}=6r$. Thus each $y\in Y$ has a set $B_y$ of three neighbors in $X$.
Each $x\in X$ lies in $r$ of the $2r$ triples $B_y$, counted by label $y$.

\emph{First form.}
For $(a,b,c,K)=(1,1,c,2c)$, each $z\in Z$ has two first neighbors and $2c$ second neighbors. Since $z$ occurs in $4c$ rows, its slice is a complete $2\times 2c$ rectangle. The $3r$ slices must cover each edge of the graph on $X$ and $Y$ exactly $N/g_{12}=2c$ times. Label $z$ by its pair $e\in\binom{X}{2}$ of first neighbors.
For a fixed $y$, the three pairs in $B_y$ occur equally often as labels
of adjacent third symbols. Indeed, their multiplicities have all
three pairwise sums equal to $2c$, so each multiplicity is $c$.
Let $w_e$ count the $y$ with $e\subset B_y$, and $m_e$ the $z$
labeled by $e$. Counting adjacent pairs $(y,z)$ with label $e$ gives $cw_e=2cm_e$. Each used label requires $2c$
distinct second symbols, so every positive $w_e$ is even and at least $2c$.

Conversely these conditions on an indexed family of triples of
point degree $r$ suffice. For each used pair $e$ make $m_e=w_e/2$
third symbols, hence $\sum_e m_e=3r$ in total. To the $w_e$ second
symbols $y$ with $e\subset B_y$, assign successive batches of $c$
third symbols cyclically from these $m_e$ symbols. Since $m_e\ge c$,
each batch has distinct symbols, and each symbol occurs $2c$ times.
For every assignment $(y,z)$ include $(x,y,z)$ for both $x\in e$.
The pair multiplicities are $2c,2c,2$ and the singleton multiplicities
are $2cr,6c,4c$, as required.

Suppose $r<5c$. In the graph of used pairs on $X$ each point has
at most four neighbors since $\sum_{e\ni x}w_e=2r$.
Deleting $x$ from the triples through it gives a loopless multigraph
on these neighbors. Its degrees are even and its edge count $r$ is odd.
Its cycle decomposition therefore contains an odd cycle, necessarily
a triangle. Thus every point lies in a four-clique of the graph of
used pairs. Two distinct four-cliques on six points meet in at least
two points. Meeting in two gives degree five at either shared point.
Meeting in three gives three shared points of degree four, none
adjacent to the sixth point, which then lies in no four-clique.
Both alternatives are impossible, yet a single four-clique cannot contain all six points.

For sufficiency suppose $r\ge5c$. For odd $c$ start with $c$ copies
of the ten triples $\mathcal F$ in the proof of Theorem~\ref{thm:all-k2}. For even $c$ use $c-2$ copies and the
following $22$ triples. Partition $X$ into ordered pairs
$A_i$, $i\in\mathbb Z_3$, marking their points zero and one.
Take twice each triple formed by $A_i$ and one point of $A_{i+1}$,
and once each formed by $A_i$ and one point of $A_{i-1}$.
Add the four triples choosing one point from each pair with even
sum of marks. Within a pair $A_i$ the two points occur together $2\cdot2+2=6$ times. A pair from distinct $A_i$ occurs $2+1$ times in the first two families and once more in the last four triples, giving point degree $(6+4\cdot4)/2=11$.
Thus each pair occurs an even number of times, at least $2c$, and the starting degree is $5c$ for odd $c$ and $5c+1$ for even $c$. Since $r$ is odd, we can reach $r$ by repeatedly adding two copies of a partition into two triples. This preserves the pair conditions.

\emph{Second form.}
For $(a,b,c,K)=(1,2,2d,6d)$, apply Theorem~\ref{thm:slices} after interchanging columns~2 and~3. Each $y\in Y$ occurs in $18d$ rows and has $6d$ third neighbors, so its slice is a complete $3\times 6d$ rectangle on $B_y$ and these $6d$ symbols. The $2r$ slices must cover each edge of the graph on $X$ and $Z$ exactly $N/g_{13}=3d$ times.
Each $z\in Z$ has a set $S_z$ of four first neighbors and has $4d$ second neighbors. The corresponding $4d$ triples $B_y$ lie in $S_z$. Each point of $S_z$ occurs in $N/g_{13}=3d$ of them, so it is omitted $d$ times. Thus each three-element subset of $S_z$ occurs $d$ times.

For $e\in\binom{X}{2}$, let $n_e$ count the $z$ with $S_z=X\setminus e$.
These edge weights give degree $r$ at each point since each point
occurs in $2r$ of the $3r$ four-element sets.
For $T\in\binom{X}{3}$, let $f_T$ count the $y$ with $B_y=T$.
Counting adjacent pairs $(y,z)$ with $B_y=T$ and dividing by $d$ gives
\[
 \sum_{e\in\binom{X\setminus T}{2}}n_e=6f_T.
\]
On either side of the partition $\{T,X\setminus T\}$ the degree sum $3r$ equals twice the internal weight plus the weight of the crossing edges. The two triangle weights are therefore equal, so $f_T=f_{X\setminus T}$. In particular, every triangle weight is divisible by six.
For disjoint pairs $ij=\{i,j\}$ and $kl=\{k,l\}$, adding the triangle sums on $ijk,ijl$
and subtracting those on $ikl,jkl$ gives
$2(n_{ij}-n_{kl})\equiv0\pmod 3$. Since any two intersecting pairs
have a common disjoint pair, all weights are congruent modulo three.
Their common residue is nonzero, since the five weights incident to a point sum to $r$ and $3\nmid r$. Thus $n_e>0$ for every $e$, so each triple $T$ lies in some $S_z$. Its $d$ occurrences at that $z$ correspond to distinct indices $y$, giving $f_T\ge d$.

For each of the ten unordered partitions $\pi=\{T,X\setminus T\}$,
write $f_\pi=f_T=f_{X\setminus T}$. Then $\sum_\pi f_\pi=r$.
Write $e\sim\pi$ when the points of $e$ lie in the same part.
In the sum of the weights of the four triangles through $e$, the edge $e$ is counted four times and each other edge incident to an endpoint of $e$ once. Thus
$4n_e+2(r-n_e)=6\sum_{\pi:e\sim\pi} f_\pi$, whence
\[
 n_e=3\sum_{\pi:e\sim\pi} f_\pi-r.
\]
Conversely, choose integers $f_\pi\ge d$ of sum $r$ for which these
$n_e$ are nonnegative. Each partition pairs a point with two others,
so the weighted degree is $r$. For a triple $T$, its own partition
keeps three of its pairs together and each other partition keeps one,
giving triangle weight $6f_T$. Create $f_T$ second symbols per triple $T$
and $n_e$ third symbols per set $X\setminus e$. For each $T$, assign
to the $6f_T$ third symbols $z$ with $T\subset S_z$ successive batches
of $d$ distinct second symbols for $T$, cycling through the $f_T$
choices so that each is assigned $6d$ times. For each assignment include the three rows indexed by the
points of the triple. This gives the asserted rectangles, with pair
multiplicities $6d,3d,3$ and singleton multiplicities $6dr,18d,12d$.

The ten bounds $f_\pi\ge d$ imply $r\ge10d$. Conversely, assume $r\ge10d$ and write $r=10D+s$ with $D\ge d$ and
$s\in\{1,3,5,7,9\}$. Start with $D$ copies of each partition and
add a multiset of $s$ partitions. Each pair lies together in four
of the ten partitions. If $\ell_e$ added partitions keep $e$ together,
then $n_e=2D-s+3\ell_e$. For $s\le2D$ any choices suffice. For $s=5,7,9$
one can ensure $\ell_e\ge1,2,3$, respectively, as follows.
For five partitions, distinguish one point and place the others
on a five-cycle. Use the distinguished point with each cyclic edge
as one triple. The distinguished point occurs with every other point. Any two cycle vertices are both outside some cyclic edge, so they occur together in its complementary triple.
For seven partitions, label the points by the six nonconstant
binary words of length three and omit the three coordinate partitions.
Distinct words agree in at most two positions, so at least two of the four partitions keeping a given pair together remain. For nine partitions omit any one, leaving at least three for each pair.

In each case $2D-s+3\ell_e\ge0$. Only $D=d=1$, $s=3$ remains, giving $(r,d)=(13,1)$. Here every solution would
have to add three partitions to one copy of each, with every pair
together at least once. Assign each point a vector in $\{-1,1\}^3$,
with opposite signs for the two parts of each partition. Each
coordinate is balanced and no two vectors are opposite. For each
of the four vectors of coordinate product one, subtract the multiplicity
of its opposite from its own multiplicity. With these signed multiplicities
as coefficients, the four vectors sum to zero. Their unweighted sum is
zero and any three are linearly independent over $\mathbb R$, so all four
coefficients coincide. As no opposite pair occurs, the six points
would number four times the absolute value of this integer, a
contradiction.
\end{proof}

\Needspace{6\baselineskip}
\begin{corollary}\label{thm:Bcomplete}
For factors $(2,3,5)$ and alphabet sizes $(6,10,15)$ precisely $50$
of the $52$ admissible profiles are realizable. The exceptions are
\[
 (a,b,c,K)=(1,1,2,4),\quad (1,2,2,6).
\]
\end{corollary}
\begin{proof}
For fixed $a\in\{1,2\}$ and $b\in\{1,2,3\}$, equation~\eqref{eq:Bconditions} gives the number of admissible profiles as
\[
 \sum_{c=1}^{5}
 \left\lfloor\frac{\min(5ab,3ac,2bc)}{\lcm(a,b,c)}\right\rfloor.
\]
The counts for $b=1,2,3$ are $7,8,7$ when $a=1$
and $7,14,9$ when $a=2$. Only the two displayed exceptions and
$(1,1,1,2)$ have $K>abc$. For $r=5$ the first form of Theorem~\ref{thm:two-three-family} requires $c\le1$ and the second requires $10d\le5$. Hence only $(1,1,1,2)$ of these three is realizable. The other $49$ profiles satisfy $K\le abc$ and are realizable by Theorem~\ref{thm:Boffset}.
\end{proof}

\section{Classification at Multiplier Three}\label{sec:kthree}
At $K=3$, each of $a,b,c$ divides three. Theorem~\ref{thm:Boffset} applies as soon as one equals three. Otherwise $a=b=c=1$ and~\eqref{eq:Bconditions} gives $p,q,r\ge3$. Order the factors as $p\le q\le r$ by permuting columns. By Theorem~\ref{thm:slices} and Table~\ref{tab:slice-special}, we seek a bipartite graph with $pq$ left vertices of degree $r$ and $pr$ right vertices of degree $q$, together with $qr$ slices covering each edge three times. Each slice must have $p$ nonisolated vertices of degree three on each side.

Section~\ref{sec:k3large} treats $p\ge4$ by factor addition (Lemma~\ref{lem:factor-add}). For $p=3$ the nonisolated vertices of each slice form a complete $3\times3$ rectangle. With pairwise coprime factors this leaves $q=4$, treated in Section~\ref{sec:qua-34}, and $q\ge5$, for which Section~\ref{sec:p3} gives constructions except at $(3,5,7)$. Section~\ref{sec:fivecover} excludes this case by classifying threefold rectangle coverings with right degree five. Section~\ref{sec:finish} completes the proof of Theorem~\ref{thm:main}, and Theorem~\ref{thm:formal} in Section~\ref{sec:kthree-general} extends the classification to arbitrary factors.

\subsection{Realizability When All Factors Are at Least Four}
\label{sec:k3large}

\begin{theorem}\label{thm:k3large}
For pairwise coprime integers $p,q,r\ge4$, the profile
\[
 (pq,pr,qr\,;\,pqr,pqr,pqr\,;\,3pqr)
\]
is realizable. 
\end{theorem}

\begin{proof}
We use factor addition to reduce the proof to three explicit arrays. The intermediate factors may have common divisors.

\subsubsection{Reduction to three arrays}

We apply Lemma~\ref{lem:factor-add} repeatedly. Consider the two sets of factors
\[
 A=\{4,5,7\},\qquad B=\{5,6,7\}.
\]
Every integer at least four except six is a sum of elements of $A$.
The sums of two elements include $8,9,10,11$, and one can repeatedly add
four. If one of the three factors is six, coprimality forces each of the
other two to be five, seven, or at least eleven. All three factors are then
sums of elements of $B$, since the sums of two elements include every
integer from ten to fourteen. Thus it suffices to treat $A^3$ and $B^3$.

For factors $(t,d,d)$ apply Lemma~\ref{lem:matching} with a single part if $d\le t$. If $d>t$, the partitions $6=3+3$ and $7=3+4$ leave only $(4,5,5)$ untreated.
The two triples with distinct factors are $(4,5,7)$ and $(5,6,7)$.

\subsubsection{Two constructions by pairing subgraphs}

For $(p,q)=(4,5)$ or $(5,6)$, take seven disjoint copies of $K_{p,q}$
on the second and third alphabets, with local labels in $[p]$ and
$[q]$. Cover each edge three times by simple bipartite subgraphs
with three or four vertices of positive degree per side, each of
degree three. In the table, a word $u/v$ gives the two ordered vertex
lists of one subgraph. For length three take the complete bipartite
graph. For length four delete the four edges between corresponding
positions from the complete bipartite graph.

\begin{center}\footnotesize
\begin{tabular}{@{}ccl@{}}
\toprule
$(p,q)$ & Type & Words \\
\midrule
$(4,5)$ & I & \texttt{012/012 013/123 023/024 123/034}\\
 & & \texttt{0123/1304 0123/2143}\\
 & II & \texttt{0123/0123 0123/1042 0123/3410}\\
 & & \texttt{0123/2304 0123/4231}\\
\midrule
$(5,6)$ & I & \texttt{012/012 023/034 034/015 124/045}\\
 & & \texttt{134/023 234/345}\\
 & & \texttt{0123/1243 0124/1235 0134/2145}\\
 & II & \texttt{012/012 012/345 0134/2453 0134/5234}\\
 & & \texttt{0234/3012 0234/3105 1234/4120 1234/5041}\\
\bottomrule
\end{tabular}
\end{center}

For each type the $p\times q$ binary matrices indicating the edges
of the listed subgraphs sum over the integers to three times the
all-ones matrix, by counting the occurrences of each edge.
For $(4,5)$ use five copies of type I followed by two of type II.
For $(5,6)$ use four copies of type I followed by three of type II.
For subgraphs with three or four vertices per side, the respective
counts per copy are $(4,2)$ and $(0,5)$ for the two types in the first case,
and $(6,3)$ and $(2,6)$ in the second. Thus there are $pq$ subgraphs of each size.

List the subgraphs with three vertices per side and those with four
separately, in the order of the copies and the table. For $i\in[pq]$, pair
entry $i$ of the first list with entry $(i+5)\bmod pq$ of the second.
These two entries belong to different copies. To see this, subtract the first-list index from the second-list index within each copy.
For $(4,5)$ only type I contributes to both lists. In type I copy $j\in[5]$ the lists start at $4j,2j$, so the difference lies between $-2j-3$ and $-2j+1$.
For $(5,6)$ the lists start at $6j,3j$ in type I copy $j\in[4]$ and at $24+2j,12+6j$ in type II copy $j\in[3]$.
The overall ranges are therefore $[-11,1]$ and $[-14,2]$, respectively. Neither contains a representative of $5$ modulo $pq$.

Assign first symbol $i$ to all edges of this pair of graphs. Each resulting
slice has seven nonisolated vertices of degree three per side.
The union of the seven copies of $K_{p,q}$ has degrees $q$ and $p$, and
each edge occurs three times. Theorem~\ref{thm:slices}, with slices indexed by column~1, gives the required profiles.

\subsubsection{\texorpdfstring{A short certificate for $(4,5,5)$}{A short certificate for (4,5,5)}}

Here a third symbol specifies a slice on the first and second alphabets.
We construct two disjoint components, with eight and twelve vertices
per side. Each support graph is $5$-regular, and each slice
has four vertices of degree three per side, all others isolated.
Every edge of the support graph will occur in exactly three slices.

In the first component label both sides by $(u,i)\in[2]\times[4]$.
For each $u\in[2]$ take two copies of the slice joining $(u,i)$ to $(u,j)$
whenever $i\ne j$. For each $S\in\binom{[4]}{2}$ take a further slice
joining $(u,i)$ to $(v,j)$ for $i,j\in S$ and either $u=v$ or $i=j$.
There are ten slices. When $u=v$ and $i\ne j$, the edge occurs twice
in the first family and once in the second. For $i=j$ it occurs in
the three slices with $i\in S$.
Thus the support consists of two diagonal complete bipartite graphs
and one matching in each off-diagonal rectangle.

In the second component let $\sigma$ be the permutation of $[12]$
that adds one cyclically within each of $0,\ldots,5$ and $6,\ldots,11$.
For each row of the table take the complete bipartite graph on the
lists $U,V$ minus the matching in corresponding positions. Apply
$\sigma^j$ to both lists for $j\in[s]$ to obtain the slices.
\begin{center}
\begin{tabular}{@{}ccc@{}}
\toprule
$U$ & $V$ & $s$\\
\midrule
$(0,2,8,10)$ & $(8,6,4,2)$ & 6\\
$(0,2,9,11)$ & $(11,9,2,0)$ & 6\\
$(0,3,7,10)$ & $(1,4,6,9)$ & 3\\
\bottomrule
\end{tabular}
\end{center}
The last graph is invariant under $\sigma^3$, so the family of fifteen
slices is invariant under $\sigma$. The neighbor sets of left vertices
$0$ and $6$ are, respectively,
\[
 \{0,2,4,6,9\},\qquad \{0,3,6,8,10\},
\]
with each incident edge occurring in three slices.
Translation proves the edge multiplicities and the left degrees.
It also gives right degree five in each orbit, since the two displayed
sets together contain five entries from each orbit, counted with repetition.
Assigning distinct third symbols to the $10+15$ slices gives the required support for $(4,5,5)$.
\end{proof}

\subsubsection{Removing the coprimality assumption}
\label{sec:formal456}

\begin{corollary}\label{cor:all-k3-large}
For arbitrary integers $p,q,r\ge4$, the profile~\eqref{eq:B} with $a=b=c=1$ and $K=3$ is realizable.
\end{corollary}

\begin{proof}
Every integer at least four is a sum of elements of $\{4,5,6,7\}$ by repeatedly subtracting four until the remainder is in this set.
By Lemma~\ref{lem:factor-add} it suffices to consider triples from this set. The proof of Theorem~\ref{thm:k3large} covers all but the triples containing both four and six. Of these, $(4,4,6)$ and $(4,6,6)$ follow from Lemma~\ref{lem:matching} using one part of size four and two parts of size three, respectively.
This leaves $(4,5,6)$ and $(4,6,7)$.

For $(4,5,6)$ take two disjoint copies of a component on ten
first symbols, twelve second symbols and fifteen third symbols.
In each component use local labels starting at zero.
On both sides cyclically permute $0,\ldots,4$ and $5,\ldots,9$ by one step,
fixing labels $10,11$ on the second side.
For each pair $(U,V)$ below, take the complete bipartite graph between
the lists with the matching in corresponding positions deleted.
Use all five simultaneous translates as distinct slices.
\[
\begin{array}{cc}
U&V\\ \hline
(0,1,2,6)&(1,5,0,10)\\
(0,1,3,8)&(6,8,0,11)\\
(5,6,7,8)&(6,2,0,5)
\end{array}
\]
The neighbors of first symbols $0$ and $5$ are respectively
$\{0,4,5,8,10,11\}$ and $\{0,2,4,5,8,9\}$, each with multiplicity
three. Translation gives degree six at each first symbol. Together the two neighbor lists contain five entries in each orbit of length five and one entry for each fixed symbol. Translating the lists five times therefore gives degree five at every second symbol.
Each slice has four vertices of degree three per side, so the two copies give the required array.

Finally, Lemma~\ref{lem:matching} gives supports for $(4,3,3)$ and $(4,6,4)$ up to permutation. Use Lemma~\ref{lem:factor-add} to combine two copies of the support for $(4,3,3)$ along the second factor to obtain a support for $(4,6,3)$. Combine this support with the one for $(4,6,4)$ along the third factor to obtain a support for $(4,6,7)$.
\end{proof}

\subsection{Classification for Factors Three and Four}
\label{sec:qua-34}

With factors $(3,4,r)$ and $K=3$, each second symbol has four first neighbors. We use these four-element sets as blocks on the first alphabet.

\Needspace{7\baselineskip}
\begin{theorem}\label{thm:qua-34}
For a positive integer $r$, there is a quasi-uniform array with profile
\[
 (12,3r,4r;12r,12r,12r;36r)
\]
if and only if $r=3h+10u$ for some nonnegative integers $h,u$. In particular, among integers $r>4$ coprime to $12$, the excluded values are exactly $5,7,11,17$.
\end{theorem}

\begin{proof}
Let $X$ be the first alphabet, of size twelve. An array with this profile exists if and only if there is a multiset of four-element blocks on $X$ in which every point has degree $r$ and every triple has degree divisible by three. The degree of a subset counts the labeled blocks containing it, including repetitions.

In a realizing support, let $B_y$ be the set of four first-column neighbors of each second symbol $y$. Each point belongs to $r$ such blocks. Write $A_z$ for the triple of first neighbors of each third symbol $z$. Its slice is a complete $3\times3$ rectangle. The four third symbols adjacent to $y$ give four triples $A_z\subseteq B_y$. Each point of $B_y$ appears in exactly three of them, since each used pair has three extensions. Consequently every point is omitted once, and the four triples are distinct. A fixed triple $A$ thus occurs in $3|\{z:A_z=A\}|$ blocks.

Conversely, the point degrees give $3r$ labeled blocks. For each triple $A$, split the labels of the blocks containing $A$ into groups of three. Give each group a new third symbol $z$, and include all rows $(x,y,z)$ with $x\in A$ and $y$ in the group. There are $4\cdot3r/3=4r$ third symbols. Every used pair involving a third symbol has three extensions. Every pair $(x,y)$ with $x\in B_y$ has three extensions since exactly three triples in $B_y$ contain $x$. The singleton multiplicities are $3r,12,9$, respectively, proving the equivalence.

For sufficiency, partition $X$ into three sets of size four and take three copies of each set. This gives point degree three and all triple degrees divisible by three. Alternatively, partition $X$ into two sets of size six and take all four-subsets of either set. Each point then has degree $\binom{5}{3}=10$, and each occurring triple has degree three. Taking $h$ copies of the first multiset and $u$ copies of the second gives the required blocks.

For necessity, let $u\in\{0,1,2\}$ be the least nonnegative residue of $r$ modulo three. It suffices to show $r\ge10u$, since then $h=(r-10u)/3$ is a nonnegative integer. Since $10u\le20$, only $r<20$ needs consideration.

Fix a point and delete it from the $r$ blocks containing it. The resulting multiset of $r$ triangles has every pair degree divisible by three. Its simple support graph, whose edges are the occurring pairs, has at most $r$ edges, since the sum of the pair degrees is $3r$ and each positive degree is at least three. The graph admits a proper coloring with at most six colors. Indeed, in any coloring with the minimum number of colors each pair of distinct colors must be joined by an edge, since otherwise the two classes could be merged. Seven colors would require at least $\binom72=21$ edges.

Use the palette $[6]$, allowing unused colors. Each triangle receives three distinct colors. The degree of a color pair is the sum of the pair degrees between those color classes and hence is divisible by three. Each color degree is also divisible by three since twice that degree is the sum of the incident pair degrees. Let $w:\binom{[6]}{3}\to\mathbb Z_{\ge0}$ count color triples with multiplicity. Write $d_i,d_{ij}$ for the degrees of color $i$ and pair $\{i,j\}$. For $A\in\binom{[6]}{3}$ and $B=[6]\setminus A$, inclusion--exclusion gives
\[
 w(B)=r-\sum_{i\in A} d_i+\sum_{\{i,j\}\subseteq A}d_{ij}-w(A).
\]
Thus $w(A)+w(B)\equiv r\pmod3$, so each complementary pair contributes at least $u$. Summing over the ten unordered complementary pairs gives $r\ge10u$.

Finally, for $r>4$ coprime to $12$, residue one modulo three requires $r\ge10$, and residue two requires $r\ge20$. The excluded values are precisely those stated.
\end{proof}

\subsection{A Pattern Criterion and Constructions for Factors \texorpdfstring{$(3,q,r)$}{(3,q,r)}}
\label{sec:p3}
Throughout this subsection $p=3$, $q,r\ge3$ are integers, $a=b=c=1$ and $K=3$.
We denote the alphabets by $X,Y,Z$ in column order.

\Needspace{9\baselineskip}
\begin{samepage}
\subsubsection{A pattern criterion allowing repetitions}
\begin{lemma}\label{lem:patterns}
Let $q,r\ge3$ be integers and let $X,Y,Z$ be alphabets of sizes $3q,3r,qr$, respectively. The profile
\[
       (3q,3r,qr;3qr,3qr,3qr;9qr)
\]
is realizable if and only if each $y\in Y$ can be assigned a \emph{pattern} $P_y$, that is, a multiset of $q$ three-element subsets of $X$, so that the following conditions hold.
\begin{enumerate}
\item The union $B_y$ of its triples has size $q$. Each point of $B_y$ occurs three times in $P_y$.
\item For each $x\in X$, exactly $r$ indices $y\in Y$ satisfy $x\in B_y$.
\item For each three-element subset $T$ of $X$, there is a nonnegative integer $w_T$ such that $T$ occurs $3w_T$ times across all the multisets $P_y$, counting repetitions, and at most $w_T$ times in any one $P_y$.
\end{enumerate}
\end{lemma}
\end{samepage}
\begin{proof}
Each third symbol occurs in nine rows with three first and three second neighbors, so these rows form a complete $3\times3$ rectangle. For each $y$, record the first-neighbor triple of each adjacent third symbol. There are $q$ such symbols, and the $q$ first neighbors of $y$ occur three times each. Each $x\in X$ has $r$ second neighbors. If $w_T$ third symbols have first-neighbor triple $T$, each contributes one occurrence at each of three distinct indices $y$, giving $3w_T$ occurrences in total and at most $w_T$ at any fixed $y$.

Conversely, order $Y$ arbitrarily. For each $T$ with $w_T>0$, list its $3w_T$ occurrences in that order, keeping copies at the same $y$ consecutive. For occurrence $j\in[3w_T]$ at $y$, use third symbol $z=(T,j\bmod w_T)$ and include all rows $(x,y,z)$ with $x\in T$. By condition 3 the copies at one $y$ occupy at most $w_T$ consecutive positions and thus have distinct residues modulo $w_T$. Each third symbol thus has three distinct second neighbors and gives a complete rectangle. The $3r$ patterns have $3rq$ entries in total, giving $\sum_T w_T=qr$ third symbols. By conditions 1 and 2, the $3qr$ supported first--second pairs occur three times each and the singleton multiplicities are $3r,3q,9$.
\end{proof}

For $q=4$ each point of $B_y$ is omitted once from the four triples of $P_y$, so the pattern consists of all triples of $B_y$. Condition~3 then reduces to the divisibility of each triple degree by three, as in the proof of Theorem~\ref{thm:qua-34}. For $q\ge5$, different patterns can have the same union $B_y$, and a pattern may contain repeated triples.

\Needspace{8\baselineskip}
\begin{theorem}\label{thm:patterns-realization}
Let $q,r$ be integers with $5\le q<r$ such that $3,q,r$ are pairwise coprime. If $(q,r)\ne(5,7)$, then the profile
\[
 (3q,3r,qr;\,3qr,3qr,3qr;\,9qr)
\]
is realizable.
\end{theorem}
\begin{proof}
We first use Lemma~\ref{lem:patterns} to construct arrays for $(3,5,8)$, $(3,7,8)$ and $(3,5,10)$. Together with the array for $(3,4,10)$ from Theorem~\ref{thm:qua-34}, these arrays yield all the required realizations by factor addition. The intermediate factors may have common divisors.

\begin{table}[!htbp]
\centering
\caption{Triples for the factors $(3,7,8)$. Each word represents a triple of first symbols. Entries with fewer than seven triples are combined across columns to form complete patterns.}\label{tab:378}
\footnotesize
\setlength{\tabcolsep}{8pt}
\begin{tabular}{@{}rlll@{}}
\toprule
$y$ & \multicolumn{1}{c}{A} & \multicolumn{1}{c}{B} & \multicolumn{1}{c}{C}\\
\midrule
0 & \texttt{012 015 015 234 256 346 346} & \texttt{012 016 036 136 245 245 345} & \texttt{034 034 056 125 125 126 346} \\
1 & \texttt{015 025 056 123 124 346 346} & \texttt{012 013 013 345 247 257 457} & \texttt{034 035 124 125 017 237 457} \\
2 & \texttt{012 015 015 234 256 346 346} & \texttt{013 013 013 245 247 257 457} & \texttt{035 035 056 124 124 126 346} \\
3 & \texttt{015 025 078 128 167 268 567} & \texttt{012 016 036 136 245 245 345} & \texttt{035 035 124 124 017 237 457} \\
4 & \texttt{123 124 256 345 167 567 347} & \texttt{012 013 023 123} & \texttt{034 035 056 124 125 126 346} \\
5 & \texttt{025 056 234 345 268 048 368} & \texttt{012 013 023 123} & \texttt{034 034 125 125 017 237 457} \\
6 & \texttt{124 128 167 268 347 347 368} & \texttt{012 013 023 123} & \texttt{034 034 034} \\
7 & \texttt{012 123 078 128 347 347 048} & \texttt{013 016 036 136} & \texttt{125 125 125} \\
8 & \texttt{056 345 078 567 347 048 368} & \texttt{245 247 257 457} & \texttt{035 035 035} \\
9 & \texttt{015 015 015} & \multicolumn{1}{c}{--} & \texttt{124 124 124} \\
\bottomrule
\end{tabular}
\end{table}

\subsubsection{\texorpdfstring{The array with factors $(3,5,8)$}{The array with factors (3,5,8)}}
Here $|X|=15$ and $|Y|=24$. Partition $X$ into $U=\mathbb Z_5$, two pairs $D_1,D_2$ and a six-element set $W$. Let $F$ consist of the five translates of $\{0,1,2\}$ in $U$. Start with two patterns equal to $F$. For each $i=1,2$ and $T\in F$, take a pattern consisting of two copies of $T$ and the three triples $D_i\cup\{x\}$ with $x\in T$. Each $T$ now occurs $2+2\cdot2=6$ times, and each $D_i\cup\{x\}$ occurs three times since $x$ belongs to three members of $F$. Points of $U$ belong to $2+2\cdot3=8$ patterns each, while points in either pair belong to five.

Identify $W$ with a disjoint copy of $\mathbb Z_5\cup\{\infty\}$ and take the triples
\[
  \{i,i+1,\infty\},\qquad \{i,i+1,i+3\},\qquad i\in\mathbb Z_5 .
\]
Each point occurs five times and each pair twice. For each $w\in W$ take the five triples avoiding $w$ as one pattern. Every other point has degree three in this pattern, and each listed triple occurs in three patterns. Finally divide $D_1\cup D_2\cup W$ into two five-element sets. On each, repeat a relabeled copy of $F$ as a pattern three times. Each point outside $U$ now lies in $5+3=8$ patterns. Each triple repeated twice in a pattern has at least six occurrences in total. Every other used triple occurs at least three times, and adding three identical patterns preserves divisibility by three. Thus all $2+10+6+6=24$ patterns satisfy Lemma~\ref{lem:patterns}.

\subsubsection{\texorpdfstring{The array with factors $(3,7,8)$}{The array with factors (3,7,8)}}
Use disjoint sets of first and second labels for columns A, B and C of Table~\ref{tab:378}, numbering each set from zero. The entry at $y$ lists triples of first labels, with $015$ denoting $\{0,1,5\}$, for example. Column B has no entry at $y=9$. Entries of length seven are already patterns. We combine the shorter entries in pairs.

In each column the numbers of entries containing each first label, in label order, are as follows. Parenthesized superscripts indicate repetition.
\[
 A:(8^{(7)},5,5),\qquad B:(8^{(4)},5,5,3,3),\qquad C:(8^{(6)},3,3).
\]
Within each entry, every first label used occurs three times. In each column the total multiplicity of each triple is divisible by three, and no entry contains more than one third of that total. Identify the labels in corresponding positions below, with $A(7,8)$ denoting labels $7,8$ of system A.
\begin{center}\small
\begin{tabular}{lll}
\toprule
Alphabet & Local labels & Identify with \\
\midrule
$X$ & $A(7,8)$ & $B(6,7)$ \\
$X$ & $B(4,5)$ & $C(6,7)$ \\
$Y$ & $B(4)$ & $A(9)$ \\
$Y$ & $B(5,6,7,8)$ & $C(6,7,8,9)$ \\
\bottomrule
\end{tabular}
\end{center}
After the identifications in $X$, the two entries combined at each identified second label have disjoint sets of first labels. Indeed, the entry at $A(9)$ avoids $7,8$ in A, and the entries at $C(6)$ through $C(9)$ avoid $6,7$ in C. Each combined pattern thus contains seven points of degree three. Each identified first label occurs in $5+3=8$ patterns. There are $9+8+8-4=21$ first labels and $10+9+10-5=24$ patterns. Applying the cyclic assignment of Lemma~\ref{lem:patterns} separately in the three systems, with disjoint third labels, gives $22+16+18=56$ third symbols and $9\cdot56=504$ distinct rows.

\subsubsection{\texorpdfstring{The array with factors $(3,5,10)$}{The array with factors (3,5,10)}}
On $\mathbb Z_{15}$, write $\mathtt{a}=10$, $\mathtt{b}=11$ and take the patterns
\[
 \texttt{015 01a 056 16a 56a},\quad
 \texttt{015 056 06b 15b 16b}.
\]
Taking all $15$ translates of each gives the required $30$ patterns. Each has five points of degree three, so each point lies in ten patterns. Under translation, the orbits represented by $015,01\mathtt{a},04\mathtt{a},05\mathtt{a}$ contain $3,3,3,1$ initial triple occurrences and have sizes $15,15,15,5$. Each occurrence in an orbit of size $15$ contributes once to each triple of that orbit. The single occurrence in the orbit of size five contributes $15/5=3$ times to each of its triples. Thus each used triple occurs three times, at most once in any pattern.

\subsubsection{Reduction to these arrays}
By Lemma~\ref{lem:factor-add}, either $q$ or $r$ may be increased by three, since $(3,t,3)$ is available for every integer $t\ge3$ by Lemma~\ref{lem:matching}. Permuting columns gives $(3,8,7)$ from $(3,7,8)$. Since neither $q$ nor $r$ is divisible by three, the following table lists the possible residue pairs and the corresponding starting pairs $(q_0,r_0)$.
\begin{center}\footnotesize
\begin{tabular}{@{}ccl@{}}
\toprule
$(q,r)\bmod3$ & $(q_0,r_0)$ & Condition \\
\midrule
$(2,2)$ & $(5,8)$ & Always \\
$(1,1)$ & $(4,10)$ & Always, by Theorem~\ref{thm:qua-34} \\
$(1,2)$ & $(7,8)$ & Always \\
$(2,1)$ & $(8,7)$ & $q\ge8$ \\
$(2,1)$ & $(5,10)$ & $q=5$ and $r\ge10$ \\
\bottomrule
\end{tabular}
\end{center}
In each applicable row, $q-q_0$ and $r-r_0$ are nonnegative multiples of three. For the residue pair $(2,1)$ with $q=5$, the only possible value of $r$ below ten is seven. This is precisely the case excluded by hypothesis.
\end{proof}

\subsection{Threefold Rectangle Coverings With Right Degree Five}\label{sec:fivecover}

Theorem~\ref{thm:patterns-realization} leaves open the case $(3,5,7)$. By Theorem~\ref{thm:slices} and Table~\ref{tab:slice-special}, this case requires a bipartite graph with $15$ left vertices of degree $7$ and $21$ right vertices of degree $5$. Each edge must lie in three of the $35$ slices, all copies of $K_{3,3}$. We classify such coverings for arbitrary left size and degree with right degree five.

\begin{theorem}\label{thm:fivecover}
Let $v,r$ be positive integers. There is a simple bipartite graph with
$v$ left vertices of degree $r$ and right vertices of degree $5$, admitting
a multiset of copies of $K_{3,3}$ that covers every edge exactly three
times, if and only if
\[
  v\ge5,\quad r\ge3,\quad 15\mid vr,\quad
  r\notin\{4,7\},\quad
  (r=5\ \Longrightarrow\ 6\mid v).
\]
When $r=5$ every such graph is a disjoint union of copies of $K_{6,6}$
with one perfect matching removed from each copy.
\end{theorem}

\begin{proof}
Write $X,Y$ for the left and right vertex sets. Call each copy of
$K_{3,3}$ a rectangle and give distinct labels in $Z$ to the copies,
including repetitions. There are $vr$ edges counted once and $3vr$ counted with multiplicity. Hence $|Y|=vr/5$ and $|Z|=3vr/9=vr/3$, so $15\mid vr$. Simplicity gives $v\ge5$ and every vertex occurs in a rectangle, so $r\ge3$.
Each left vertex belongs to $r$ rectangles and each right vertex to five, since each incident rectangle contributes three edge occurrences.
Thus the triples $(x,y,z)$ for edges $xy$ of rectangle $z$ constitute a quasi-uniform array with profile
\[
   (v,vr/5,vr/3;vr,vr,vr;3vr).
\]
Conversely, for this profile the nine rows at any fixed $z$ occupy three
symbols on each side and so form a complete rectangle.

Let $T_z\subseteq X$ be the three left vertices of rectangle $z$.
For each $y\in Y$, the five rectangles containing $y$ give a pattern
$P_y$, a multiset of five triples $T_z$ on five vertices, each vertex occurring three
times. No triple occurs more than twice in $P_y$, since three copies
would exhaust the degrees of its vertices and leave only two vertices
for the remaining triples. Over all patterns $P_y$ the total multiplicity
of $T\in\binom{X}{3}$ is $3w_T$, where $w_T$ counts rectangles with
$T_z=T$. The multiplicity of $T$ in one pattern is at most $w_T$ since each
rectangle has three distinct right vertices.

\medskip
\noindent\emph{Local enumeration for $r\in\{4,5,7\}$.}
Form the simple graph $H$ on $X$ by joining distinct vertices in a common pattern.
Every pair in a pattern lies together in one of its triples because
their two sets of three positions in a list of length five intersect.
Hence adjacent vertices share at least three patterns, one for each
right vertex of a common rectangle.

Fix $x\in X$. The $r$ patterns through $x$ each contain four other vertices. Each neighbor is counted at least three times, giving $4\le d=\deg_H(x)\le\lfloor4r/3\rfloor$.
On these $d$ neighbors form the loopless multigraph $L_x$ with the $r$
edges $T_z\setminus\{x\}$ for $x\in T_z$. An edge arising from a triple $T$ has multiplicity $w_T$. Since all $3w_T$ occurrences of $T$ are in the $r$ patterns through $x$, each with at most two copies, $w_T\le\lfloor2r/3\rfloor$.

Each pattern through $x$ gives three edges of $L_x$ spanning four vertices by
deleting $x$ from the triples containing it. Every other point in the pattern shares a triple with $x$, so all four occur. The three edges form a submultiset of $L_x$ because no triple $T$ occurs more than $w_T$ times in one pattern. They determine the entire pattern. A vertex $u$ of degree $d_u$ in the three edges
must be omitted by exactly $d_u-1$ of the other two triples on the
four vertices. These omissions specify both triples because
$\sum_u(d_u-1)=2$. Summing the $r$ three-edge multisets gives
$3L_x$, with every edge multiplicity in $L_x$ tripled.

The enumeration in \texttt{verify\_35r.py} runs over $4\le d\le\lfloor4r/3\rfloor$ and nonincreasing sequences of $d$ positive degrees summing to $2r$. No degree exceeds the number $r$ of edges. For each sequence, fill the upper triangle of a symmetric $d\times d$ matrix with zero diagonal, using nonnegative integers at most $\lfloor2r/3\rfloor$ and imposing the prescribed row sums.
The following restrictions preserve at least one labeling of each multigraph. Take the
lexicographically greatest upper triangle in row order among labelings
with the prescribed ordered degrees. For consecutive vertices of equal
degree the two column vectors restricted to earlier rows must be
lexicographically nonincreasing. If they tie, the two row tails after
the second vertex must also be lexicographically nonincreasing.
Otherwise interchanging the vertices increases the upper triangle.
These adjacent comparisons are the only symmetry restrictions.

For each matrix, list the three-edge submultisets of $L_x$ spanning four vertices in a fixed order. A decomposition consists of $r$ choices from this list, with repetitions allowed, summing to $3L_x$.
Start with demand $3L_x$. Select an edge of positive demand. Branch over the choices containing it that fit the remaining demand, subtract the chosen multiset, and forbid all earlier choices containing that edge. The chosen multiset itself may be used again.
Every possible completion has a first choice in the list containing the selected edge, and the branch for that choice retains the rest of the completion. Repeating this step therefore enumerates every decomposition.
For each triple $T$ drawn from $x$ and its neighbors in $H$,
let $c_T,b_T$ be the sum and maximum of its multiplicities across
the $r$ patterns. For $u=x$ and each of its neighbors test
\[
   \sum_{T\ni u}\max\{\lceil c_T/3\rceil,b_T\}\le r .
\]
Each summand is at most $w_T$ and the sum of $w_T$ over all triples
containing $u$ is $r$, so this test is necessary.

\medskip
\noindent\emph{Agreement across an edge.}
For an ordered adjacent pair $(x,u)$ of $H$ and a finite multiset $P$
of triples of $X$, let $C_{xu}(P)$ be the multiset of
\[
  (\mathbf{1}_{x\in T},\mathbf{1}_{u\in T},\text{multiplicity of }T\text{ in }P)
\]
over the distinct triples $T$ of $P$. Let $\mathcal P_{xu}$ be the multiset
of patterns containing both $x$ and $u$. Adding multisets by adding
multiplicities, define the ordered pair
\[
  s_{xu}=\left(
     \{C_{xu}(P):P\in\mathcal P_{xu}\}_{\rm mult},
     C_{xu}\left(\sum_{P\in\mathcal P_{xu}}P\right)
  \right).
\]
The record at $x$ is the multiset of $(s_{xu},s_{ux})$ over its
$\deg_H(x)$ neighbors $u$. Both entries are computable from the
patterns at $x$. Since $u$ sees the same shared patterns, its
record must contain $(s_{ux},s_{xu})$.

Starting with the distinct records, simultaneously discard any record having an entry whose reverse is absent from all current records. Repeat until stable. The records of an actual cover survive every round by induction, since each entry has its reverse at the opposite endpoint.
The table counts matrices, decompositions, decompositions passing the test, and distinct records initially and after each deletion round. The first three counts may include isomorphic repetitions.
\[
\begin{array}{c|rrr|l}
 r &\text{Matrices}&\text{Lists}&\text{Passing}&
 \text{Records}\\ \hline
 4&12&3&0&0\\
 5&48&62&3&2,1\\
 7&670&36\,826&16\,876&102,22,6,2
\end{array}
\]

For $r=4$ no record survives, proving impossibility. For $r=5$ the surviving record gives $\deg_H(x)=5$.
If a neighbor $u$ of $x$ were adjacent to a vertex outside the closed neighborhood of $x$, then $u$ would share at least three patterns with that vertex and at least three with $x$. The two sets of patterns are disjoint, contradicting $r=5$.
Thus the closed neighborhood of $x$ is a component on six vertices, complete since every degree is five.
Its six left vertices have $30$ incident edges, and each corresponding right vertex has all five neighbors in this component. There are therefore six right vertices, and the missing edges form a perfect matching.

For $r=7$ the two surviving records give degrees six and eight in $H$.
For every entry its reverse occurs in exactly one of the two records.
The first multiset in $s_{xu}$ has cardinality $|\mathcal P_{xu}|$.
The resulting entries are shown as pairs
$(\deg_H(u),|\mathcal P_{xu}|)$, with exponents indicating multiplicity.
\[
\begin{array}{c|l}
 \deg_H(x)& \text{Entries for its neighbors}\\ \hline
 6 &(6,5)^2,\ (6,6)^2,\ (8,3)^2\\
 8 &(6,3)^7,\ (8,7)
\end{array}
\]
Let $A,B\subseteq X$ be the sets of vertices of degrees six and eight,
respectively. Each vertex in $B$ has a unique neighbor in $B$, present in
all seven of its patterns. Thus the $B$-vertices occur in fixed pairs.
Each $A$-vertex has two $B$-neighbors, so these form one such pair. The three patterns it shares with either neighbor contain both, leaving four patterns entirely within $A$.
Each of the four patterns contains that vertex and all four of its $A$-neighbors. These five vertices form a clique, and each already has its full degree in $H[A]$. Hence $H[A]$ is a disjoint union of copies of $K_5$. Adjacent $A$-vertices share at least
five patterns, so they share a pattern meeting $B$ and have the same
pair of $B$-neighbors. The seven $A$-neighbors of any $B$-vertex must
therefore form a union of five-element components, a contradiction.

\medskip
\noindent\emph{Constructions.}
One may take disjoint unions for fixed $r$, or identify the left sides
and keep the right sides disjoint to add degrees for fixed $v$.

For $r=5$ and $v=6$, use the ten triples $\mathcal F$ in the proof of Theorem~\ref{thm:all-k2}. Each pair occurs twice and each vertex five times. For each triple take
the rectangle between that triple and its complement in a second copy
of the six vertices. Every off-diagonal pair occurs $5-2=3$ times.
Disjoint unions handle $6\mid v$.

If $3\mid r$, take the list $0,1,\ldots,v-1$ repeated $r/3$ times and
cut it into consecutive five-element blocks. This is possible since
$15\mid vr$ and $v\ge5$. For each block create three right vertices
adjacent to its five members. Use its five cyclic triples of consecutive
elements, each paired with all three new right vertices, as rectangles.
Each edge is covered three times.

If $5\mid r$, $3\nmid r$ and $r\ge10$, then $3\mid v$. For $r=10$ partition $X$
into groups of three in a cyclic order. Apply the six-vertex construction
to each group together with its successor, using new right vertices each
time. With two groups use the same six left vertices twice. Each left vertex
has degree ten and each right vertex has degree five. Since every multiple of five at least ten is a
nonnegative combination of $10$ and $15$, addition completes this case.

Finally, if neither $3$ nor $5$ divides $r$, then $15\mid v$ and $r\ge8$.
For $v=15$ use the $(3,5,8)$ construction in the proof of Theorem~\ref{thm:patterns-realization} for degree eight. Degrees nine
and ten were handled above. Starting with left degree eight, nine or ten,
we can increase the degree by three at each step by applying the degree-three
construction on the same left vertices with fresh right vertices. This gives
every $r\ge8$ for $v=15$. Disjoint unions give all positive multiples of
fifteen for $v$. This proves sufficiency.
\end{proof}

\Needspace{12\baselineskip}
\subsection{Completion of the Proof of Theorem~\ref{thm:main}}
\label{sec:finish}
\begin{proof}
Theorems~\ref{thm:Boffset} and~\ref{thm:all-k2} settle $K=1,2$, respectively. For $K=3$, Theorem~\ref{thm:Boffset} applies if a pair parameter equals three. Otherwise $a=b=c=1$ and, by~\eqref{eq:Bconditions} and pairwise coprimality, we may assume $3\le p<q<r$.
Theorem~\ref{thm:k3large} covers $p\ge4$. For $p=3$, Theorem~\ref{thm:qua-34} excludes exactly $r=5,7,11,17$ when $q=4$, and Theorem~\ref{thm:patterns-realization} covers all cases with $q\ge5$ except $(3,5,7)$.

Theorem~\ref{thm:fivecover} excludes $(3,5,7)$ by taking $v=15$ and $r=7$. Section~\ref{sec:verify-negative} gives an independent check of the local enumeration and a shorter contradiction for $v=15$.
\end{proof}

\subsection{Classification Without the Coprimality Assumption}\label{sec:kthree-general}

We now drop the pairwise coprimality assumption in Theorem~\ref{thm:main} for $K=3$. As in Section~\ref{sec:B}, we use the parameterization~\eqref{eq:B}, so $N=3pqr$ even when $pqr$ differs from $\lcm(pq,pr,qr)$.

\begin{samepage}
\begin{theorem}[Multiplier three without a coprimality assumption]\label{thm:formal}
Let $p,q,r,a,b,c$ be positive integers satisfying~\eqref{eq:Bconditions} with $K=3$. The factors $p,q,r$ need not be pairwise coprime. The profile~\eqref{eq:B} is unrealizable if and only if $a=b=c=1$ and, up to a permutation of the columns, $(p,q,r)$ is one of the following triples.
\[
 \begin{gathered}
 (3,4,r)\quad\text{for }r\in\{4,5,7,8,11,14,17\},\\
 (3,5,5),\qquad (3,5,7).
 \end{gathered}
\]
\end{theorem}
\end{samepage}
\begin{proof}
If $abc>1$, apply Theorem~\ref{thm:Boffset}. Otherwise $a=b=c=1$, and we may order the factors as $3\le p\le q\le r$ by~\eqref{eq:Bconditions}.
For $p\ge4$, Corollary~\ref{cor:all-k3-large} gives realizability without a coprimality assumption. If $p=q=3$, use Lemma~\ref{lem:matching} with a single part of size three.

It remains to consider $p=3<q$. For $q=4$, Theorem~\ref{thm:qua-34} requires $r=3h+10u$ with $h,u\ge0$ integers. For $r\ge4$ this holds automatically for multiples of three. In residue classes one and two modulo three it holds precisely when $r\ge10$ and $r\ge20$, respectively, giving the seven listed exclusions.
For $q=5$ the profile is equivalent to the rectangle cover in Theorem~\ref{thm:fivecover} with $v=15$. Since $r\ge5$ and $6\nmid15$, exactly $r=5,7$ are excluded.

Suppose $q\ge6$. If $3\mid q$, add $q/3$ copies of $(3,3,r)$ along the second factor. If $3\mid r$, add $r/3$ copies of $(3,q,3)$ along the third. If neither is divisible by three, then $q,r\ge7$. The starting pairs in the proof of Theorem~\ref{thm:patterns-realization} depend only on the residues and lower bounds for $q,r$. They still apply for $q\le r$, except when $q=r=7$, since the starting pair $(4,10)$ for residues $(1,1)$ requires $r\ge10$.
\subsubsection{\texorpdfstring{The case $(3,7,7)$}{The case (3,7,7)}}
We construct two disjoint $7$-regular bipartite graphs whose edges
are each covered three times by copies of $K_{3,3}$. For each group
$G$ below take two copies of $G$ as the vertex classes.
Interpret the group operations additively in $\mathbb Z_9$, so $x^{-1}y$ means $y-x$ there.
Label the even permutations in $A_4$ by $0,\ldots,11$ in lexicographic
order of their image tuples on $[4]$, with $(gh)(i)=g(h(i))$.
Each word lists a subset of $G$, with $\mathtt{a}$ denoting $10$.
\[
\begin{array}{c|ccccc|c}
G&H&U_1&V_1&U_2&V_2&S\\ \hline
\mathbb Z_9 &036&024&013&024&017&0135678\\
A_4         &012&016&146&013&246&012346\mathtt{a}
\end{array}
\]
Use $(gH)\times(gH)$ once per left coset of the subgroup $H\le G$ and
$(gU_i)\times(gV_i)$ once for every $g\in G$ and $i\in\{1,2\}$.
The covering multiplicity of $(x,y)\in G^2$ depends only on $d=x^{-1}y$.
Directly from the table it is
\[
  \mathbf{1}_{d\in H}
  +\sum_{i=1}^2 |\{(u,w)\in U_i\times V_i:u^{-1}w=d\}|
  =3\mathbf{1}_{d\in S}.
\]
Indeed $x$ and $y$ lie in the same left coset of $H$ exactly when $x^{-1}y\in H$. For the other rectangles, each pair $(u,w)$ with $u^{-1}w=x^{-1}y$ determines a unique translate $g=xu^{-1}=yw^{-1}$.
The supported pairs satisfy $y=xd$ for $d\in S$, giving degree seven on both sides. For each $G$ there are $|G|/3+2|G|$ rectangles, counted with multiplicity.
The disjoint union has $21$ vertices per side and $21+28=49$ rectangles.
Giving each rectangle a distinct third symbol yields the profile
$(21,21,49;147,147,147;441)$.
\end{proof}

\section{A Linear Bound on the Smallest Factor}\label{sec:linear}

Theorem~\ref{thm:main} settles realizability for type~B profiles with $K\le3$. For $K\ge4$, we prove Theorem~\ref{thm:linear-iiib}, which guarantees realizability when $\min\{p,q,r\}\ge3K-1$. Since Theorem~\ref{thm:Boffset} covers $K\le abc$, it suffices to consider $K>abc$.

By Theorem~\ref{thm:slices} and Table~\ref{tab:slice-special}, each slice must have $bp$ nonisolated left vertices of degree $K/b$ and $cp$ nonisolated right vertices of degree $K/c$. Thus $b$ such vertices on the left and $c$ on the right contribute the same degree sum $K$. We partition each side into classes and use a single integer matrix to prescribe the numbers of nonisolated vertices in each class, in units of $b$ on the left and $c$ on the right.

Section~\ref{sec:matrix-margins} constructs the matrices and Section~\ref{sec:matrix-cover} converts them into coverings. Allowing factors with common divisors lets us combine these coverings by factor addition in Section~\ref{sec:linear-proof}. A tighter entry bound improves the result for certain pair parameters in Section~\ref{sec:linear-special}.

\Needspace{9\baselineskip}
\subsection{Integer Matrices With Prescribed Row and Column Sums}\label{sec:matrix-margins}

\begin{lemma}\label{lem:positive-margin}
Let $\ell,m,n$ be positive integers with $m,n\ge 3\ell$.
There is an $m\times n$ integer matrix with each row sum $n$, each column
sum $m$, and every entry either zero or in $[\ell,3\ell-1]$. If $m,n\ge5\ell$,
the upper bound may be reduced to $2\ell$.
\end{lemma}
\begin{proof}
By transposition assume $m\le n$. We first fill the last $n-m$ columns and then correct the row sums in the remaining $m$ columns.
Write $m=t\ell+s$ with quotient $t\ge3$
and $0\le s<\ell$, and put $d=n-m$. For $i=0,\ldots,m$, set
\[
 f_i=\left\lfloor\frac{itd}{m}\right\rfloor,
 \qquad e_i=id-\left\lfloor\frac{m f_i}{t}\right\rfloor.
\]
Then $e_0=e_m=0$ and
\[
 0\le e_i=\left\lceil\frac{itd-mf_i}{t}\right\rceil
 \le\left\lceil\frac{m-1}{t}\right\rceil\le \ell+s.
\]

First construct the last $d$ columns, omitting this step when $d=0$.
For each $j\in N_{td}$ take a piece of weight
\[
 w_j=\left\lfloor\frac{jm}{t}\right\rfloor-
     \left\lfloor\frac{(j-1)m}{t}\right\rfloor.
\]
The weights are periodic with period $t$ and sum to $m$ in each period. Each is $\lfloor m/t\rfloor$ or $\lceil m/t\rceil$, hence lies between $\ell$ and $\ell+s$. Assign pieces $f_{i-1}+1,\dots,f_i$
to row $i\in N_m$. To distribute them among the extra columns, form a bipartite
multigraph with an edge for each piece between its row and its residue
class modulo $t$. Each residue class has degree $d$, and each row has
degree at most $\lceil td/m\rceil\le d$. The matching argument in the proof of Theorem~\ref{thm:pair-determines} gives a proper edge coloring with $d$ colors.
Place each piece in its row and the extra column given by its color.
Proper coloring prevents two pieces from occupying the same entry.
Each extra column has sum $m$, since it receives one piece from each residue class.
In row $i$ the sum of these entries is
\[
 \sum_{j=f_{i-1}+1}^{f_i} w_j
 =\left\lfloor\frac{mf_i}{t}\right\rfloor-
   \left\lfloor\frac{mf_{i-1}}{t}\right\rfloor
 =d-e_i+e_{i-1}.
\]
For $d=0$ this contribution is zero and all $e_i$ vanish.

Index the first $m$ columns by $N_m=\{1,\ldots,m\}$. Read row indices and
subscripts cyclically in $N_m$, using $e_0=e_m$. In column $i\in N_m$,
put $\ell+e_i$ in row $i$, put $2\ell+s-e_i$ in row $i+1$,
and put $\ell$ in each of rows $i+2,\dots,i+t-2$.
The last list is empty if $t=3$. The $t-1$ specified rows are distinct since $t\le m$.
Each column has sum $t\ell+s=m$. In row $i$, columns $i$ and $i-1$ contribute
$\ell+e_i$ and $2\ell+s-e_{i-1}$, and $t-3$ other columns each contribute $\ell$.
Thus the row sum is $(m+e_i-e_{i-1})+(d-e_i+e_{i-1})=n$. Set all unspecified
entries to zero. Every positive entry is at most $2\ell+s\le3\ell-1$
and at least $\ell$.

If $t\ge5$, leave the extra columns unchanged and modify the first $m$ columns.
Put $u_i=\min\{e_i,\ell\}$ and $u_i^{\prime}=e_i-u_i\le s$.
In column $i$ put the following entries in rows $i$ through $i+3$, still reading subscripts cyclically.
\[
 \ell+u_i,\qquad 2\ell-u_i,\qquad
 \ell+u'_{i+2},\qquad \ell+s-u'_{i+2}.
\]
Put $\ell$ in each of the next $t-5$ rows and zero elsewhere.
The column sum is $5\ell+s+(t-5)\ell=m$.
In row $i$ the first pair of entries comes from columns $i,i-1$ and sums to
$3\ell+u_i-u_{i-1}$. The second pair comes from columns $i-2,i-3$ and sums to
$2\ell+s+u'_i-u'_{i-1}$. Including the $t-5$ remaining entries gives
$m+e_i-e_{i-1}$ as before.
All nonzero entries are now in $[\ell,2\ell]$.
\end{proof}

\Needspace{14\baselineskip}
\subsection{A Matrix Construction for Realizing Type B Profiles}\label{sec:matrix-cover}

Write $p=Pm$ with $P\ge a$. On each side of the graph, arrange the $p$ classes in $m$ groups of $P$ classes each. A left class has $q$ vertices and a right class has $r$. Index the $qr$ slices by $(j,z)\in N_q\times\Z_r$. Let $F=(F_{ij})$ be an $m\times q$ matrix of nonnegative integers. In slice $(j,z)$, each left class of group $i$ is to have $bF_{ij}$ nonisolated vertices and each right class of that group $cF_{ij}$. This requires $bF_{ij}\le q$ and $cF_{ij}\le r$. A lower bound on positive entries supplies enough distinct offsets to avoid repeated rows.

\begin{proposition}\label{prop:cloned-margin}
Let $K,P,m,q,r$ be positive integers and $a,b,c$ positive divisors of $K$
with $P\ge a$. Put $\ell=\lceil K/(abc)\rceil$. Suppose there is an
$m\times q$ nonnegative integer matrix $F=(F_{ij})$ with row sums $q$,
column sums $m$ and every nonzero entry satisfying
\[
 \ell\le F_{ij}\le\min\{q/b,r/c\}.
\]
Then the profile~\eqref{eq:B} with factors $(Pm,q,r)$ and
parameters $(a,b,c,K)$ is realizable.
\end{proposition}
\begin{proof}
First, the profile is admissible. Choose any positive entry $F_{ij}$. The upper bounds give $b\le q$ and $c\le r$, and the column sum gives $aF_{ij}\le am\le p$. Hence $K\le abcF_{ij}\le\min\{abr,acq,bcp\}$, as required in~\eqref{eq:Bconditions}.

Use the three alphabets
\[
 N_m\times\mathbb Z_P\times N_q,\qquad
 N_m\times\mathbb Z_P\times\mathbb Z_r,\qquad
 N_q\times\mathbb Z_r.
\]
In each of the first two alphabets the first coordinate indexes the group and the second indexes the class. Within each group, join every vertex of left class $s\in\Z_P$ to every vertex of right class $y\in\Z_P$ whenever $y-s\in\{0,\ldots,a-1\}$. These are all the edges of the union graph. Its left and right degrees are $ar$ and $aq$, as required by Theorem~\ref{thm:slices}(ii).

Choose an $a\times b$ nonnegative integer matrix $D=(D_{uv})$ with row
sums $K/a$, column sums $K/b$, and entries at most $\lceil K/(ab)\rceil$.
Write $K=hab+z$ with integer quotient $h$ and $0\le z<ab$. Since $a\mid K$ and $b\mid K$, both divide $z$. Start with all entries $h$. In each row, increase by one the entries in the next $z/a$ columns
in the cyclic sequence $1,2,\ldots,b,1,\ldots$, continuing where the
preceding row ended. Since $z/a<b$, the columns in one row are distinct. Each column receives $z/b$ increments in total.

For each $i\in N_m$, choose maps $j_{iv}\colon N_q\to N_q$, $v\in N_b$,
such that $j_{i1}(x),\ldots,j_{ib}(x)$ are distinct for each $x\in N_q$
and $j_{iv}(x)=j$ has $F_{ij}$ solutions for each $v\in N_b$, $j\in N_q$.
For fixed $i$, list $bF_{ij}$ consecutive copies of each $j$ in turn. Since $\sum_j F_{ij}=q$, assigning the $bq$ copies cyclically to $x=1,\dots,q$ gives each $x$ exactly $b$ copies. No $x$ receives the same $j$ twice because $bF_{ij}\le q$. For each $j$, split its copies into $F_{ij}$ blocks of size $b$.
Join each $x$ to the blocks containing its assigned copies. There are $q$ blocks,
and this bipartite graph is $b$-regular. As in the proof of Lemma~\ref{lem:positive-margin},
decompose it into $b$ perfect matchings. In matching $v$ let $j_{iv}(x)$ be the
index $j$ of the block matched to $x$. Each of the $F_{ij}$ blocks for $j$
is used once in that matching, as required.

For each first symbol $\xi=(i,s,x)$ and each $(u,v)\in N_a\times N_b$, put
$y=s+u-1$ in $\mathbb Z_P$ and $j=j_{iv}(x)$. List $D_{uv}$ copies of $(\xi,y,j)$.
For fixed $i,y,j$ with $F_{ij}>0$, the number of copies over all $s,x$ is
\[
 \sum_{u=1}^a\sum_{v=1}^b F_{ij}D_{uv}=KF_{ij},
\]
because each $u$ determines one $s$, and for each $v$ there are
$F_{ij}$ choices of $x$. For fixed $\xi$, the value $y$ determines $u$ since $P\ge a$,
and $j$ determines $v$ by distinctness of the $j_{iv}(x)$. Keep the copies of each
$(\xi,y,j)$ consecutive and assign offsets $0,\dots,cF_{ij}-1$ cyclically
to the list for $i,y,j$. Each offset occurs $K/c$ times, and copies of the
same triple receive distinct offsets since
\[
 D_{uv}\le\left\lceil\frac K{ab}\right\rceil
 \le c\ell\le cF_{ij}\le r.
\]
For every copy with offset $\delta\in\Z_r$, include the $r$ rows
\[
 \bigl(\xi,(i,y,w),(j,w+\delta)\bigr),
 \qquad w\in\mathbb Z_r.
\]
A row determines $\xi,y,j,w$ and $\delta$, hence the copy that produced it.

We verify the slice conditions in Theorem~\ref{thm:slices}. Fix $(j,z)$. In each left class $s$ of group $i$, the $b$ maps $j_{iv}$ select disjoint sets of $F_{ij}$ values of $x$ with $j_{iv}(x)=j$. For each selected $x$, the index $v$ is unique and every copy determines $w=z-\delta$. The corresponding column sum of $D$ gives degree $\sum_u D_{uv}=K/b$. In each right class $y$ of the same group, the $cF_{ij}$ offsets give distinct values $w=z-\delta$, each of degree $K/c$. Since $\sum_i F_{ij}=m$, the slice has $Pbm=bp$ nonisolated left vertices and $Pcm=cp$ nonisolated right vertices. This proves~(i).

Finally, each edge of the union fixes $\xi,y,w$ and hence $u$. Its extensions are counted by the row sum $\sum_v D_{uv}=K/a$. The rows are distinct, so the edge lies in exactly $K/a$ slices, proving~(iii). Theorem~\ref{thm:slices} now gives the required realization.
\end{proof}

For $K\le abc$, Proposition~\ref{prop:cloned-margin} also gives the realizability assertion of Theorem~\ref{thm:Boffset}. Indeed, $\ell=1$, so we may take $P=p$, $m=1$ and $F$ to be the $1\times q$ matrix of ones. Its entries satisfy the upper bounds because $b\le q$ and $c\le r$.

\Needspace{10\baselineskip}
\subsection{A Linear Bound for Arbitrary Pair Parameters}\label{sec:linear-proof}

\begin{proof}[Proof of Theorem~\ref{thm:linear-iiib}]\phantomsection\label{proof:linear-iiib}
In view of Theorem~\ref{thm:Boffset}, we may assume $K>abc$. Permute columns to arrange $a\le b\le c$, permuting the corresponding factors $p,q,r$ as well. Put $\ell=\lceil K/(abc)\rceil\ge2$.
First let $a=b=c=1$. We may take $r$ to be the smallest factor.
At most one factor equals $3K-1$ by pairwise coprimality, so $p,q\ge3K$. The matrix in
Lemma~\ref{lem:positive-margin} with $m=p,n=q$ has positive entries
in $[K,3K-1]$, so Proposition~\ref{prop:cloned-margin} applies with $P=1$.

For $c\ge2$, we have $\ell\le K/c\le K/2$, hence $p,q\ge3\ell$.
Also $q/b,r/c\ge3\ell-1$ since $K/b,K/c$ are integers at least $\ell$.
Thus Lemma~\ref{lem:positive-margin} and
Proposition~\ref{prop:cloned-margin} apply whenever $p=Pm$ with
$P\ge a$ and $m\ge3\ell$. This settles $a=1$ by taking $P=1$.

For $a\ge2$ we show that it suffices to have
\[
 p\ge3\ell(2a+1)+a(a-1).
\]
Indeed, after subtracting $3\ell(2a+1)$ write the remainder as
$Aa+B$, $0\le B<a$. Then $A\ge a-1\ge B$ and
$Aa+B=(A-B)a+B(a+1)$. Thus
\[
 p=au+(a+1)v,\qquad u=3\ell+A-B,\qquad v=3\ell+B.
\]
Both $u,v$ are at least $3\ell$. Apply the matrix construction with
$(P,m)=(a,u)$ and $(a+1,v)$, then add along the first factor by
Lemma~\ref{lem:factor-add}. This step allows summands with common divisors.

To verify the bound, observe $K\ge(\ell-1)a^3+1$.
For $a\ge3$, the inequality
$3((\ell-1)a^3+1)-1\ge3\ell(2a+1)+a(a-1)$ holds at $\ell=2$
because $3a^3-a^2-11a-4\ge0$, and the difference increases with $\ell$.
For $a=2$ and $\ell\ge3$ the difference is $9\ell-24\ge0$.
For $a=2$ and $\ell=2$ the required bound on $p$ is $32$,
automatic for $K\ge11$. The only remaining possibility is $K=10$
because $K>abc\ge8$ and $2\mid K$. Since $2\le a\le b\le c$ and $abc<10$, necessarily $a=b=c=2$.
We may choose any factor at least $32$ as $p$. If none exists,
the three pairwise coprime factors are distinct and hence must be $29,30,31$. Choose $p=30$ and apply
Proposition~\ref{prop:cloned-margin} with $P=2$ and $m=15\ge3\ell$.
\end{proof}

\Needspace{13\baselineskip}
\subsection{Improved Bounds for Special Pair Parameters}\label{sec:linear-special}

When $a=1$, we can take $P=1$ in Proposition~\ref{prop:cloned-margin}. For $c\ge2$, the second part of Lemma~\ref{lem:positive-margin} then gives smaller sufficient thresholds without a coprimality assumption.

\begin{samepage}
\begin{corollary}\label{cor:nonunit-iiib}
Let $p,q,r$ be positive integers, not necessarily pairwise coprime. For an admissible profile~\eqref{eq:B} with $K\ge4$, $a=1$, $1\le b\le c$ and $c\ge2$, put
$\ell=\lceil K/(bc)\rceil$. A sufficient condition for realizability is
\[
 p\ge5\ell,\qquad q\ge\max\{5\ell,2b\ell\},\qquad r\ge2c\ell .
\]
In particular, $\min\{p,q,r\}\ge2K$ suffices except possibly for
$(b,c)=(1,2)$, where $\min\{p,q,r\}\ge5K/2$ suffices.
\end{corollary}
\end{samepage}
\begin{proof}
Take $P=1$, $m=p$ in Proposition~\ref{prop:cloned-margin}. Since $p,q\ge5\ell$,
Lemma~\ref{lem:positive-margin} gives the required matrix with positive entries
at most $2\ell\le\min\{q/b,r/c\}$.
As $K/b$ and $K/c$ are integers at least $\ell$, both $b\ell$ and $c\ell$
are at most $K$. If $c\ge3$, then $5\ell\le5K/3$.
If $b=c=2$, then $K$ is even, so $5\lceil K/4\rceil\le5(K+2)/4\le2K$ for $K\ge4$.
If $b=1,c=2$, then $5\ell=5K/2$.
\end{proof}

\section{A Bound on the Largest Factor}\label{sec:max}

Theorem~\ref{thm:linear-iiib} requires all three factors to be large. To prove Theorem~\ref{thm:max-all} we let just the largest factor, say $r$, grow. For fixed $p,q,a,b,c,K$, the alphabet of size $pq$ stays fixed. Applying Theorem~\ref{thm:slices} in the order $(2,3,1)$ thus gives a fixed number of slices, even as the graph they cover grows.

Section~\ref{sec:max-patterns} records the slices containing each edge as a label and the labels at each vertex as a pattern. Sections~\ref{sec:max-exchanges} and~\ref{sec:max-small} balance the label counts on the two sides using signed integer combinations of patterns. Section~\ref{sec:max-realizations} converts these combinations into simple graphs for all sufficiently large $r$. We then use factor addition to make the threshold independent of $p,q$ in Section~\ref{sec:max-finish} and give an explicit bound in Section~\ref{sec:max-explicit}.

\Needspace{9\baselineskip}
\subsection{Edge Labels and Local Patterns}\label{sec:max-patterns}

By Theorem~\ref{thm:Boffset}, it suffices to treat $K>abc$. Write $X,Y,Z$ for the alphabets in the original column order, with sizes $v=pq$, $pr$ and $qr$, respectively. Put $h=K/c$. The elementary conditions~\eqref{eq:divisibility}--\eqref{eq:conditional}, in the form~\eqref{eq:Bconditions}, give $aq,bp\ge h>ab$. Hence $p>a$ and $q>b$.

In a realizing support $Q$, the pair support graph on $Y$ and $Z$ has degrees $cq$ and $cp$. Each edge $yz$ belongs to exactly $h$ slices. Label it by the set
\[
 T_{yz}=\{x\in X:(x,y,z)\in Q\}
\]
of their indices. Conversely, the slice indexed by $x$ consists of the edges whose labels contain $x$. By Theorem~\ref{thm:slices}, this slice must have $ar$ nonisolated vertices of degree $K/a$ on the $Y$ side and $br$ of degree $K/b$ on the $Z$ side.

Let $\mathcal T=\binom{X}{h}$ be the set of possible labels. A \emph{pattern} with parameters $(n,m,D)$ is a multiset of $m$ members of $\mathcal T$ whose union has size $n$ and in which each point of the union occurs $D$ times. For a pattern $P$, let $S(P)\subseteq X$ be this union, called its \emph{support}, and let $\boldsymbol\mu(P)\in\mathbb Z_{\ge0}^{\mathcal T}$ record the multiplicity of each label. The degree of a vector $\mathbf z\in\mathbb Z^{\mathcal T}$ at $x\in X$ is $\sum_{T\ni x}z_T$. Thus the degree vector of $\boldsymbol\mu(P)$ is $D\mathbf 1_{S(P)}$, where $\mathbf 1_{S(P)}\in\mathbb Z^X$ is the support indicator.

The labels incident with a vertex form its pattern. For instance, at $y\in Y$ the support is the set of $aq$ first symbols occurring with $y$, and each occurs in $K/a$ incident labels. For $W\in\{Y,Z\}$, exactly $rA_W$ vertices on side $W$ have a pattern whose support contains any given $x$.
\[
\begin{array}{c|cccc}
 W&\text{support size }n_W&\text{label count }m_W&\text{point degree }D_W&A_W\\ \hline
 Y&aq&cq&K/a&a\\
 Z&bp&cp&K/b&b
\end{array}
\]

To include the scaling problem in Section~\ref{sec:scale}, we now allow $X$ to be any set of size $v$ and $h,n_W,m_W,D_W,A_W$ to be any positive integers satisfying
\[
 h\le n_W\le v,\qquad n_WD_W=m_Wh\quad(W=Y,Z),\qquad A_YD_Y=A_ZD_Z.
\]
A pattern exists on any prescribed $n_W$-set. List $D_W$ consecutive copies of each point and distribute the list cyclically among $m_W$ initially empty labels. Each label receives $h$ points since $n_WD_W=m_Wh$. They are distinct since a block of $D_W\le m_W$ identical points visits each label at most once.

Let $\mathcal P_W$ be the finite set of patterns for side $W$. For each integer $t$, the \emph{pattern equations} at scale $t$ for the coefficients $f_W\colon\mathcal P_W\to\mathbb Z$ are
\begin{equation}\label{eq:pattern-balance}
\begin{aligned}
 \sum_{P\in\mathcal P_Y} f_Y(P)\boldsymbol\mu(P)
   &=\sum_{P\in\mathcal P_Z} f_Z(P)\boldsymbol\mu(P),\\
 \sum_{P\in\mathcal P_W} f_W(P)\mathbf 1_{S(P)}
   &=tA_W\mathbf 1\qquad(W=Y,Z),
\end{aligned}
\end{equation}
where $\mathbf 1$ is the all-ones vector in $\mathbb Z^X$. The first equation balances the occurrences of each label at the two ends of the edges. The second prescribes the number of nonisolated vertices on each side of every slice. For the parameters of~\eqref{eq:B}, the desired scale is $t=r$ and the coefficients count vertices. We first allow negative coefficients and seek a \emph{signed solution} at $t=1$. Such a solution need not give an array at that scale.

\Needspace{8\baselineskip}
\begin{lemma}[Indicators of sets of fixed size]\label{lem:fixed-indicators}
Let $X$ have size $v$ and let $1\le n<v$. A vector in $\mathbb Z^X$ is an integer linear combination of indicators of $n$-subsets of $X$ if and only if its coordinate sum is divisible by $n$.
\end{lemma}
\begin{proof}
Every such indicator has coordinate sum $n$. Conversely, take a multiple of one indicator to obtain the required sum. The residual vector has sum zero and can be obtained by unit transfers, adding one at one point and subtracting one at another. For a transfer between two points, choose $n-1$ other points, possible since $n<v$. Adjoining one or the other of the two points gives two $n$-sets whose indicators differ by the desired transfer.
\end{proof}

\Needspace{11\baselineskip}
\subsection{Signed Solutions by Exchanges}\label{sec:max-exchanges}

Lemma~\ref{lem:fixed-indicators} allows us to prescribe support counts separately on the two sides. To balance the label counts as well, we replace patterns by others on the same support.

An integer vector on the $h$-subsets of $X$ with zero degree at each point is an integral \emph{null $1$-design}. For $h\ge2$, the Graver--Jurkat generators~\cite{GraverJurkat1973}, described in~\cite[Th.~1]{GrahamLiLi1980}, are four-term exchanges in this case. Our application requires each exchange to be a sum of differences of patterns with prescribed parameters $(n,m,D)$, with the same support in each difference. This additional requirement keeps the second line of~\eqref{eq:pattern-balance} unchanged. We give the complete argument below.

\Needspace{8\baselineskip}
\begin{lemma}[Exchanges on a common support]\label{lem:label-exchanges}
Let $h,n,m,D$ be positive integers with $h+2\le n<v$ and $nD=mh$. The vectors in $\mathbb Z^{\mathcal T}$ of degree zero at every point of $X$ are exactly the integer linear combinations of
\[
 \boldsymbol\mu(P)-\boldsymbol\mu(P'),\qquad S(P)=S(P'),
\]
where $P,P'$ are patterns with parameters $(n,m,D)$.
\end{lemma}
\begin{proof}
Each displayed difference has degree zero at every point. Let $G$ be the subgroup generated by these differences. For $h=1$ the only vector of degree zero at every point is zero. Assume $h\ge2$.
Let $\mathbf e_T$ be the unit vector at $T\in\mathcal T$. For distinct
$i,j\in X$ and any $(h-1)$-subset $A$ of $X\setminus\{i,j\}$, put
\[
 \Delta_A(i,j)=\mathbf e_{A\cup\{i\}}-\mathbf e_{A\cup\{j\}}.
\]
For $(h-1)$-sets $A,B$ avoiding $i,j$, the two pairs of labels
\[
 (A\cup\{i\},B\cup\{j\}),\qquad (A\cup\{j\},B\cup\{i\})
\]
have the same point degrees. If both pairs can be completed to patterns
by adding the same $m-2$ labels on a common support, their difference
$\Delta_A(i,j)-\Delta_B(i,j)$ belongs to $G$.

First suppose $D=1$. Then $n=mh\ge2h$. For disjoint $A,B$, the two pairs partition the same $2h$ points. Extend their union to an $n$-set and partition the remaining $n-2h$ points into $h$-sets to complete both pairs. If $A,B$ differ by one exchange, there are $v-h-2\ge h-1$ points outside $A\cup B\cup\{i,j\}$. Choosing an $(h-1)$-set $C$ there and applying the disjoint case to $A,C$ and $C,B$ gives the desired difference in two steps.

Now suppose $D\ge2$. Since $n>h$, we have $m>D$.
If $m-D\ge2$ and $A,B$ differ by one exchange, their union with
$\{i,j\}$ has size $h+2$. Enlarge this union to an $n$-set. Subtract
the common point degrees from $D$ at each point of that set.
The residual degrees are nonnegative because $D\ge2$, are at most
$D\le m-2$, and sum to $h(m-2)$. Distribute the residual copies cyclically among $m-2$ labels, keeping
copies of each point consecutive as in Section~\ref{sec:max-patterns}.
This gives the required common completion.

If $m-D=1$, write $t=n-h\ge2$. From $nD=mh$ we obtain $h=Dt$.
The same completion argument works for $A,B$ with $|A\cap B|=h-t$,
since the union of the labels then has size $n$, and every point of the
support already has degree at least one. Consequently each residual
degree is at most $D-1=m-2$. To relate two sets $A,B$ differing by one
exchange, form an $(h-1)$-set $C$ from $h-t$ points of $A\cap B$ and $t-1$
further points outside $A\cup B\cup\{i,j\}$. There are $h-2\ge h-t$
common points and $v-(h+2)\ge t-1$ outside points.
Then $|A\cap C|=|B\cap C|=h-t$, so the two differences through $C$
sum to $\Delta_A(i,j)-\Delta_B(i,j)$.

Any two $(h-1)$-sets avoiding $i,j$ are connected by single exchanges,
replacing one point at a time. Thus modulo $G$ the class
$\Delta(i,j)$ of $\Delta_A(i,j)$ is independent of $A$.
Since $v\ge h+3$, for distinct $i,j,k\in X$ we can choose a common $A$ avoiding all three, giving
$\Delta(i,j)+\Delta(j,k)=\Delta(i,k)$.

Now let $\mathbf z$ have degree zero at every point. Summing the degrees gives $h\sum_T z_T=0$. Pairing positive and negative entries, with repetitions, expresses $\mathbf z$ as a sum of differences $\mathbf e_T-\mathbf e_{T'}$. Replace one point at a time to pass from $T'$ to $T$. The difference then telescopes into single exchanges.

Fix $o\in X$ and put $\Delta(o,o)=0$. Since $\Delta(j,i)=-\Delta(i,j)$, each exchange class $\Delta(i,j)$ equals $\Delta(i,o)-\Delta(j,o)$. Each exchange adds one to the degree at $i$ and subtracts one at $j$. Thus the class of $\mathbf z$ modulo $G$ is
\[
 \sum_{i\in X}\left(\sum_{T\ni i}z_T\right)\Delta(i,o)=0.
\]
Hence $\mathbf z\in G$, as required.
\end{proof}

\Needspace{9\baselineskip}
\begin{proposition}[Signed solutions by exchanges]\label{prop:signed-exchanges}
For the general parameters of Section~\ref{sec:max-patterns}, suppose $n_W\mid A_Wv$ on both sides and $h+2\le n_W<v$ on at least one side. Then~\eqref{eq:pattern-balance} has a signed solution at $t=1$.
\end{proposition}
\begin{proof}
For each side with $n_W<v$, Lemma~\ref{lem:fixed-indicators} expresses $A_W\mathbf 1$ as an integer combination of support indicators. If $n_W=v$, take $A_W$ copies of $X$. Choose a pattern on each support. The two total label multiplicity vectors have degrees $A_YD_Y=A_ZD_Z$ at each point. Their difference therefore has degree zero at every point. On the side with $h+2\le n_W<v$, Lemma~\ref{lem:label-exchanges} lets us cancel this difference by adding and subtracting pairs of patterns on identical supports. This preserves all support counts.
\end{proof}

For the parameters of~\eqref{eq:B}, we have $aq\mid av$ and $bp\mid bv$, and both support sizes are less than $v$. Thus Proposition~\ref{prop:signed-exchanges} applies whenever $\max\{aq,bp\}\ge h+2$, even if $p,q$ have a common divisor.

\Needspace{12\baselineskip}
\subsection{Signed Solutions for the Two Smallest Support Sizes}\label{sec:max-small}

It remains to consider $aq,bp\in\{h,h+1\}$. If $\gcd(p,q)=1$, equality $aq=bp$ would imply $p\mid a$, contradicting $p>a$. Thus the two sizes are $h$ and $h+1$. On either side the support now determines the pattern. We balance the label multiplicities by congruences.

\begin{proposition}[Signed solutions for support sizes $h$ and $h+1$]\label{prop:signed-small}
Let $p,q,K$ be positive integers and let $a,b,c$ be positive divisors of $K$. Let $h=K/c$ and suppose $h>ab$. If $\{aq,bp\}=\{h,h+1\}$, then~\eqref{eq:pattern-balance} with the parameters of~\eqref{eq:B} has a signed solution at $t=1$.
\end{proposition}
\begin{proof}
Interchange the two sides and the pairs $(p,a),(q,b)$ if necessary to arrange $aq=h$ and $bp=h+1$.
The $Y$ pattern on an $h$-set consists of $cq$ identical labels.
Since $b\mid K=ch$ and $b\mid h+1$, we have $b\mid c$.
On each $(h+1)$-set $B$, each of the $cp$ labels omits one point. Each point is omitted $cp-K/b=c/b$ times. Thus the $Z$ pattern consists of all $h$-subsets of $B$ with multiplicity $c/b$.

We claim there exist integers $f_B$, indexed by the $(h+1)$-subsets $B$
of $X$, such that $\sum_{B\ni x} f_B=b$ for $x\in X$ and
$bq\mid\sum_{B\supset T} f_B$ for $T\in\mathcal T$.
Given such integers, use $f_B$ as the coefficient of the $Z$ pattern on $B$, and
$\big(\sum_{B\supset T}f_B\big)/(bq)$ as the coefficient of the $Y$ pattern on $T$.
Both sides then give $T$ multiplicity $(c/b)\sum_{B\supset T}f_B$.
The common point degrees are $b(K/b)=K$, forcing the sum of the $Y$ support indicators to equal
$a\mathbf 1$.

To obtain these integers, first solve the following congruences modulo $bq$.
The last congruence will let us correct the point degrees without disturbing the label counts modulo $bq$.
\[
 \sum_{B\ni x}f_B\equiv b,\qquad
 \sum_{B\supset T}f_B\equiv0,\qquad
 \sum_B f_B\equiv q .
\]
Here $\gcd(b,q)=1$ since $q\mid h$ and $b\mid h+1$. For each prime $\ell$ dividing $bq$, let $\ell^e$ be its highest power dividing $bq$ and put $L=h+\ell^e$. Thus $\ell^e$ divides exactly one of $q,b$. We have
$L\le v$ since $v-h=(p-a)q\ge q>b$. For each $L$-set $S\subseteq X$, put
$f_B^{S}=\mathbf 1_{\{B\subseteq S\}}$. These coefficients satisfy the second congruence modulo $\ell^e$, since each $h$-set is covered zero or $L-h=\ell^e$ times. Every linear combination of these coefficient vectors retains this property.

If $\ell^e\mid q$, each point of $S$ has degree $\binom{L-1}{h}$, a unit
modulo $\ell^e$ since $\ell^e\mid h$. Indeed, in $\mathbb F_\ell[U]$ the coefficient
of $U^h$ in $(1+U)^{L-1}=(1+U)^h(1+U)^{\ell^e-1}$ is one, as the first
factor is a polynomial in $U^{\ell^e}$. For $L<v$, choose $L$-sets $S,S'$ differing by a single exchange. Dividing $f^S-f^{S'}$ by this unit modulo $\ell^e$ transfers one unit of degree from the point of $S'\setminus S$ to that of $S\setminus S'$. Such transfers generate every vector of coordinate sum zero modulo $\ell^e$, including $b\mathbf 1$ since $\ell^e\mid q\mid v$. For $L=v$, scale $f^X$ to get the same degree vector. The third congruence follows by summing
the point degrees, since $bv=(h+1)q$ and $h+1$ is a unit modulo $\ell^e$.

If $\ell^e\mid b$, then $\ell^e\mid h+1$. Since $L=(h+1)+(\ell^e-1)$,
the same coefficient calculation gives $\binom L{h+1}\equiv1\pmod\ell$.
Thus the number of chosen sets is a unit modulo $\ell^e$.
Each degree on $S$ is $\binom{L-1}{h}=(h+1)\binom L{h+1}/L$, hence zero
modulo $\ell^e$ since $\ell^e\mid h+1$ and $L$ is a unit. Scaling to make
the total coefficient $q$ now gives all three congruences.

Apply the Chinese remainder theorem to the coefficients. For their
current degree vector $\mathbf d\in\mathbb Z^X$, $(b\mathbf 1-\mathbf d)/(bq)$ is integral
and has coordinate sum $(h+1)(q-\sum_B f_B)/(bq)$, a multiple of $h+1$ by the last congruence.
Since $h+1=bp<v$, Lemma~\ref{lem:fixed-indicators} expresses this correction vector as $\sum_B k_B\mathbf 1_B$ for integers $k_B$. Replacing $f_B$ by $f_B+bqk_B$ makes every point degree exactly $b$ and preserves the required divisibility for every $T$.
\end{proof}

\Needspace{12\baselineskip}
\subsection{From Signed Solutions to Realizations}\label{sec:max-realizations}

Two steps remain. We first make the coefficients nonnegative by adding copies of a positive solution. We then match occurrences of each label and remove parallel edges by switching. We allow a signed solution at any positive scale $d$ for use in Section~\ref{sec:scale}.

\begin{lemma}[Nonnegative solutions at large scales]\label{lem:positive-patterns}
For the parameters of Section~\ref{sec:max-patterns}, the pattern equations~\eqref{eq:pattern-balance} have a strictly positive integer solution at some computable scale $t_0>0$. Suppose they have a signed solution at a positive integer scale $d$. For every integer $B\ge0$, at all sufficiently large positive multiples $t$ of $d$ they have a nonnegative integer solution in which the common multiplicity of every label exceeds $B$. A threshold is computable from the parameters, $B$ and the signed solution.
\end{lemma}
\begin{proof}
On each side take every pattern once. By symmetry under permutations of $X$, each point lies in the same positive number of supports on that side, say $d_Y$ and $d_Z$, respectively. Repeat the two lists $A_Yd_Z$ and $A_Zd_Y$ times, respectively. With $t_0=d_Yd_Z$, the resulting support counts are $t_0A_Y$ and $t_0A_Z$ at each point. Symmetry also makes the multiplicities of all labels equal on each side. These multiplicities agree across the two sides because the point degrees are $t_0A_YD_Y=t_0A_ZD_Z$. This gives a strictly positive solution, and every label occurs.

Repeat this solution if needed to make its scale divisible by $d$, and denote the resulting scale again by $t_0$. For $d\mid t$, write
\[
 t=u t_0+jd,\qquad u\ge0,\qquad 0\le j<t_0/d.
\]
Add $u$ copies of the positive solution to $j$ copies of the signed solution at scale $d$. For each of the finitely many $j$, all coefficients are nonnegative and every label multiplicity exceeds $B$ once $u$ is sufficiently large. These are finitely many linear inequalities in $u$ with positive leading coefficients, giving a computable threshold.
\end{proof}

Viewing labels as edge colors relates the next step to the realization of colored biregular graphs. A switch of two edges of the same color also appears in the fixed-degree case of Benedikt, Kostylev, and Tan~\cite{Benedikt2024}. Here we use a bound on the total number of occurrences of each label. This form lets us apply the preceding lemma with a bound independent of the number of patterns.

\Needspace{9\baselineskip}
\begin{lemma}[Matching and switching]\label{lem:pattern-switching}
Let $Y$ and $Z$ be finite disjoint sets of vertices. At each vertex of $Y$ prescribe a multiset of $m_Y$ labels and at each vertex of $Z$ a multiset of $m_Z$ labels, where $m_Y,m_Z$ are positive integers. If every label used occurs equally often on the two sides and its common multiplicity exceeds $2m_Ym_Z$, there is a simple bipartite graph on $Y,Z$ in which the labels on the edges incident with each vertex form its prescribed multiset.
\end{lemma}
\begin{proof}
For each label $T$, match its occurrences on the two sides arbitrarily to form edges labeled $T$. The resulting bipartite multigraph has degrees $m_Y$ and $m_Z$.
If $yz$ is a repeated edge, choose one copy with label $T$.
There is an edge $y'z'$ with the same label such that $y'$ is not
adjacent to $z$ and $z'$ is not adjacent to $y$. Indeed, at most $m_Ym_Z$
edges meet the neighbors of $z$ in $Y$ and at most $m_Ym_Z$
meet the neighbors of $y$ in $Z$. Replace the two chosen
edges by $yz'$ and $y'z$ with the same label. This preserves every
prescribed multiset and strictly decreases the number of edges in excess of the
number of distinct adjacent pairs. Iteration gives a simple graph.
\end{proof}

\Needspace{10\baselineskip}
\begin{proposition}[Realizability for fixed $p$ and $q$]\label{prop:fixed-pq}
Let $p,q,K$ be positive integers and $a,b,c$ positive divisors of $K$. Suppose $h=K/c>ab$ and $aq,bp\ge h$. If both $aq$ and $bp$ are at most $h+1$, assume also that $\gcd(p,q)=1$. Then the profile~\eqref{eq:B} is realizable for every sufficiently large integer $r$, with a computable threshold. No coprimality condition on $r$ is needed.
\end{proposition}
\begin{proof}
If $\max\{aq,bp\}\ge h+2$, Proposition~\ref{prop:signed-exchanges} gives a signed solution at scale one. Otherwise coprimality excludes $aq=bp$ as in Section~\ref{sec:max-small}, so Proposition~\ref{prop:signed-small} gives such a solution. By Lemma~\ref{lem:positive-patterns} with $d=1$ and $B=2c^2pq$, for all sufficiently large $r$ we have a nonnegative solution at $t=r$ in which every label occurs more than $2m_Ym_Z=2c^2pq$ times on each side.

Give each pattern copy a distinct vertex on its side. Summing the support counts in~\eqref{eq:pattern-balance} over $X$ gives $arv/(aq)=pr$ vertices in $Y$ and $brv/(bp)=qr$ in $Z$. Lemma~\ref{lem:pattern-switching} realizes their patterns on a simple bipartite graph of degrees $cq$ and $cp$.

For $x\in X$, take the slice of edges whose labels contain $x$. By the support counts, it has $ar$ nonisolated vertices on the $Y$ side and $br$ on the $Z$ side. Their degrees are $K/a$ and $K/b$, respectively, by the pattern parameters. Each edge lies in exactly $h=K/c$ slices. For sufficiently large $r$, conditions~\eqref{eq:Bconditions} hold since $aq,bp\ge h>ab$ and we may require $r\ge\max\{c,\lceil K/(ab)\rceil\}$. Theorem~\ref{thm:slices} in the order $(2,3,1)$ now gives the realization, with rows $(x,y,z)$ for $x\in T_{yz}$.
\end{proof}

\Needspace{9\baselineskip}
\subsection{Completion of the Proof of Theorem~\ref{thm:max-all}}\label{sec:max-finish}

\begin{proof}\phantomsection\label{proof:max-all}
Permute the columns so that $r$ is the largest factor. Theorem~\ref{thm:Boffset} covers $K\le abc$. For $K>abc$, Proposition~\ref{prop:fixed-pq} gives a threshold for each fixed $p,q,a,b,c,K$. To make the threshold independent of $p$ and $q$, we decompose these two factors before applying the proposition.

Put $h=K/c$, $P_0=\lceil(h+2)/b\rceil$ and $Q_0=\lceil(h+2)/a\rceil$.
If $p\ge P_0$, write it as a sum of integers in $[P_0,2P_0-1]$,
which is possible by taking copies of $P_0$ and adding the remainder
to one copy. Otherwise retain $p$ unchanged. Treat $q$ similarly
using $Q_0$. For every resulting pair of summands the two support sizes
are still at least $h$. If either factor was split, one support size
is at least $h+2$, so no coprimality is needed. If both sizes lie in
$\{h,h+1\}$, the original pair was retained and coprimality holds.

For each ordered triple of divisors $a,b,c$ of $K$ with $abc<K$, it thus suffices to consider
$1\le p<2P_0$ and $1\le q<2Q_0$ with $bp,aq\ge h$,
requiring $\gcd(p,q)=1$ when both support sizes are at most $h+1$.
Take $R(K)$ to be the maximum of the thresholds in Proposition~\ref{prop:fixed-pq} for these finitely many choices. For $r\ge R(K)$ construct the arrays for all pairs of summands.
For each summand of $q$, combine the arrays over all summands of $p$ by Lemma~\ref{lem:factor-add}. Applying the lemma again over the summands of $q$ gives the prescribed profile.
\end{proof}

For fixed $K\ge2$, every unrealizable admissible type~B profile has $p,q,r<R(K)$. Since $a,b,c$ are divisors of $K$, only finitely many exceptions are possible.

\Needspace{10\baselineskip}
\subsection{An Explicit Bound on the Largest Factor}\label{sec:max-explicit}

We bound the coefficients in Propositions~\ref{prop:signed-exchanges} and~\ref{prop:signed-small} to give an explicit choice of $R(K)$ in Theorem~\ref{thm:max-all}.

\begin{corollary}\label{cor:explicit-max}
For each integer $K\ge2$, every admissible profile~\eqref{eq:B} with multiplier $K$ and pairwise coprime factors $p,q,r$ is realizable if
\[
 \max\{p,q,r\}\ge (16K^2)^{20K+25}.
\]
\end{corollary}
\begin{proof}
Write $H=16K^2$. By Theorem~\ref{thm:Boffset}, we may suppose $K>abc$. After the factor decompositions in Section~\ref{sec:max-finish},
$p,q\le 2K+3\le4K$, $v\le H$, and each support size and label count
is at most $4K$. Indeed $q\le2\lceil(h+2)/a\rceil-1$, so
$aq\le2h+2+a\le4K$ and $cq\le2c(h+2)\le4K$ since $c\le K/2$.
The estimates for $p$ are identical.

We first bound the sum of the absolute values of the coefficients used in Lemma~\ref{lem:fixed-indicators}.
For an integer vector $\mathbf d\in\mathbb Z^X$ with coordinate sum divisible by $n<v$,
write $\|\mathbf d\|_1=\sum_{x\in X}|d_x|$.
Subtracting $(\sum_x d_x)/n$ times any one $n$-set indicator leaves
a zero-sum vector of norm at most $2\|\mathbf d\|_1$.
At most $\|\mathbf d\|_1$ unit transfers are needed, each using two indicators.
Thus at most $3\|\mathbf d\|_1$ signed terms suffice.

In Proposition~\ref{prop:signed-exchanges} the two initial lists use at most $3(a+b)v\le6H^2$ terms.
Each pattern has at most $4K\le H$ labels, so the difference of the total
multiplicity vectors has norm at most $6H^3$. Its coordinate sum is zero.
Pairing positive and negative entries gives at most $3H^3$ differences of
unit vectors, each reducible to at most $h\le H$ single exchanges.
To count the pattern terms per exchange, fix a representative of each $\Delta(i,o)$ in Lemma~\ref{lem:label-exchanges}. For $i,j\ne o$, first change the auxiliary set of $\Delta_A(i,j)$ to a set $B$ avoiding $i,j,o$. Split the result as $\Delta_B(i,o)-\Delta_B(j,o)$ and change each term to its fixed representative. Each of these three changes uses at most $h-1$ single replacements. Each replacement costs at most four pattern terms, including any intermediate step through $C$. An exchange involving $o$ requires only one such change, up to sign. Thus each exchange costs at most $12H$ pattern terms. The fixed representatives cancel because the original difference has degree zero at every point. The total is at most
$6H^2+36H^5\le H^6$.

In Proposition~\ref{prop:signed-small} choose residues in $[0,bq-1]$. The coefficient
norm is at most $bq v^{h+1}\le H^{K+2}$ since $b\le K$, $q\le4K$
and $bq\le H$. The initial degree vector $\mathbf d$ has norm at most $(h+1)bqv^{h+1}$. Applying the indicator bound to $(b\mathbf 1-\mathbf d)/(bq)$ and multiplying the coefficients by $bq$ adds at most $3(bv+(h+1)bqv^{h+1})$ to the norm.
The coefficient norm on the $Z$ side is therefore at most $H^{K+4}$.
Each $(h+1)$-set contains $h+1$ distinct $h$-subsets, so the norm on the $Y$ side
is at most $(h+1)/(bq)\le H$ times this bound.
Thus in both cases a signed solution has total norm at most $H^{K+6}$.

To bound the scale $r_0$ used for symmetrization, modify the construction of Lemma~\ref{lem:positive-patterns}. It suffices to symmetrize the patterns with nonzero signed coefficient. On each side take as many copies
of each pattern as the absolute value of its coefficient, and for each
copy include all relabelings by injections of its support into $X$.
Each side has at most $H^{K+6}H^{4K}=H^{5K+6}$ copies. Let $d_Y,d_Z$ denote the constant
positive counts of patterns containing each point, with repetitions. Repeat the lists $a d_Z$ and $b d_Y$ times, respectively, obtaining a nonnegative solution at scale $r_0=d_Y d_Z\le H^{10K+12}$. By symmetry every label has the same positive multiplicity on both sides. The coefficient of each pattern is at least the absolute value of its signed coefficient, since the identity relabeling was included.

Write $r=u r_0+j$ with $0\le j<r_0$. When $u\ge j$, combining $u$ copies of this nonnegative solution with $j$ copies of the signed solution leaves at least $u-j$ copies of the nonnegative solution.
If $u\ge r_0+2c^2pq$, each common label multiplicity thus exceeds
$2c^2pq$, as required by Lemma~\ref{lem:pattern-switching}. Since $c^2pq\le H^2$, it suffices that
$r\ge r_0(r_0+2c^2pq)$. The right side is at most $2H^{20K+24}\le H^{20K+25}$. The stated bound also ensures $r\ge\max\{c,\lceil K/(ab)\rceil\}$, so the construction in Proposition~\ref{prop:fixed-pq} applies to every pair of summands.
\end{proof}

\section{Scaling Two Alphabets}\label{sec:scale}

Replacing $r$ by $tr$ in~\eqref{eq:B} multiplies every nonempty level except $v_1=pq$ by $t$. We study the same operation for arbitrary admissible profiles. The local patterns again stay fixed, but the least positive scale admitting a signed solution can now exceed one. We show that this scale determines realizability for all sufficiently large $t$. It equals one for type~B and can be any positive integer even when the original alphabets have equal size.

\Needspace{10\baselineskip}
\subsection{Scaling and the Graph-Covering Criterion}\label{sec:scale-graph}

Let $\profile=(v_1,v_2,v_3;g_{12},g_{13},g_{23};N)\in\Theta_3(\vv)$ be an admissible profile. For each positive integer $t$, define
\[
 \profile^{(t)}=(v_1,tv_2,tv_3;tg_{12},tg_{13},tg_{23};tN).
\]
The scaled profile satisfies the elementary conditions~\eqref{eq:divisibility}--\eqref{eq:conditional}. The divisibilities persist, and in each size inequality the right side gains at least as many factors of $t$ as the left.

Use disjoint copies of $[v_1]$, $[tv_2]$ and $[tv_3]$ for $X,Y,Z$, respectively. Since $X$ is fixed, apply Theorem~\ref{thm:slices} in the column order $(2,3,1)$. We seek a bipartite graph on $Y$ and $Z$ covered by $v_1$ slices indexed by $x\in X$. Each edge $yz$ belongs to exactly $h=tN/(tg_{23})=N/g_{23}$ slices. As in Section~\ref{sec:max-patterns}, label the edge by the $h$-subset of $X$ indexing these slices.

At a vertex on side $W\in\{Y,Z\}$, the incident labels form a pattern with support size $n_W$, label count $m_W$ and point degree $D_W$. Thus the vertex has degree $m_W$ in the union graph and degree $D_W$ in each of the $n_W$ slices in which it is nonisolated. Write $tA_W$ for the number of nonisolated vertices on side $W$ in each slice. The parameters are
\[
\begin{array}{c|cccc}
 W&n_W&m_W&D_W&A_W\\ \hline
 Y&g_{12}/v_2&g_{23}/v_2&N/g_{12}&g_{12}/v_1\\
 Z&g_{13}/v_3&g_{23}/v_3&N/g_{13}&g_{13}/v_1
\end{array}
\]
For example, a vertex $y$ has $tg_{12}/(tv_2)=g_{12}/v_2$ first neighbors, while each $x$ has $tg_{12}/v_1=tA_Y$ second neighbors. Thus scaling increases the vertex counts and the numbers of nonisolated vertices per slice in proportion to $t$, while the possible patterns on each side remain unchanged.

On each side $n_WD_W=m_Wh$, and $h\le n_W\le v_1$ follows from~\eqref{eq:conditional} and~\eqref{eq:pairbounds}. Also $A_YD_Y=A_ZD_Z=N/v_1$. Hence the hypotheses on the general parameters in Section~\ref{sec:max-patterns} hold.

\emph{Relation to colored biregular graphs.}
Regard each $h$-subset $T$ of $X$ as an edge color. On each side, group the vertices according to their pattern $P$. Every vertex of that class must have degree $\mu_T(P)$ in color $T$, where $\mu_T(P)$ denotes the $T$-coordinate of $\boldsymbol\mu(P)$. The theorem of Kopczy\'nski and Tan~\cite{KopczynskiTan2015} gives an effective formula in Presburger arithmetic for the possible class sizes of such a simple colored bipartite graph. Empty classes can be omitted by considering the finitely many choices of classes present. Impose the side sizes $tv_2,tv_3$ and the linear support counts in the second line of~\eqref{eq:pattern-balance}. Quantifying over the class sizes leaves a formula in $t$ alone. Thus effective eventual periodicity also follows from the characterization of Presburger-definable sets as semilinear sets~\cite{GinsburgSpanier1966}.

There is a simpler reason to expect a divisibility criterion. Two realizations can be combined by keeping $X$ fixed and taking disjoint copies of the other two alphabets. This adds their scales. Any nonempty additive subset of the positive integers contains all sufficiently large multiples of its greatest common divisor. Indeed, modulo its least element, the residues form a subgroup, and adding the least element to one representative of each residue fills all sufficiently large integers in those classes. Theorem~\ref{thm:scale} identifies this greatest common divisor directly from the signed pattern equations and constructs realizations beyond a computable threshold.

\Needspace{9\baselineskip}
\subsection{An Eventual Divisibility Criterion}\label{sec:scale-criterion}

Let $s=|\mathcal P_Y|+|\mathcal P_Z|$ and let $\mathbf f\in\mathbb Z^s$ list the pattern coefficients on the two sides. Write the pattern equations~\eqref{eq:pattern-balance} as
\[
 L\mathbf f=t\mathbf b.
\]
Both $L$ and $\mathbf b$ are independent of $t$. The integer matrix $L$ has $\binom{v_1}{h}+2v_1$ rows and $s$ columns. For a $Y$-pattern $P$ and a $Z$-pattern $P'$, the corresponding columns of $L$ and the vector $\mathbf b$ are, respectively,
\[
 \begin{pmatrix}\boldsymbol\mu(P)\\ \mathbf 1_{S(P)}\\ \mathbf 0\end{pmatrix},
 \qquad
 \begin{pmatrix}-\boldsymbol\mu(P')\\ \mathbf 0\\ \mathbf 1_{S(P')}\end{pmatrix},
 \qquad
 \mathbf b=\begin{pmatrix}\mathbf 0\\ A_Y\mathbf 1\\ A_Z\mathbf 1\end{pmatrix}.
\]
The first block balances the label counts. The other two prescribe the numbers of nonisolated vertices in each slice.

Define $\delta(\profile)$ to be the least positive integer $t$ for which $L\mathbf f=t\mathbf b$ has a signed integer solution. Such a $t$ exists by Lemma~\ref{lem:positive-patterns}. Since signed solutions can be added and subtracted, the set of integer scales admitting a signed solution is a subgroup of $\mathbb Z$. Thus
\[
 \{t\in\mathbb Z:L\mathbf f=t\mathbf b\text{ for some }\mathbf f\in\mathbb Z^s\}
 =\delta(\profile)\mathbb Z.
\]

A positive integer $e$ is an \emph{eventual period} of realizability for $\profile$ if, for all sufficiently large $t$, the profile $\profile^{(t)}$ is realizable if and only if $\profile^{(t+e)}$ is realizable.

\Needspace{10\baselineskip}
\begin{theorem}[Eventual divisibility criterion]\label{thm:scale}
Let $\profile\in\Theta_3(\vv)$. For every positive integer $t$,
\[
 \profile^{(t)}\text{ realizable}\quad\Longrightarrow\quad \delta(\profile)\mid t.
\]
Conversely, $\profile^{(t)}$ is realizable for all sufficiently large positive multiples $t$ of $\delta(\profile)$. The least eventual period is $\delta(\profile)$. Both $\delta(\profile)$ and the finite set of its positive multiples for which realizability fails are computable.
\end{theorem}
\begin{proof}
If $\profile^{(t)}$ is realizable, counting the vertices with each pattern gives a nonnegative integer solution of $L\mathbf f=t\mathbf b$. Hence $\delta(\profile)\mid t$.

To compute $\delta(\profile)$, put $\widehat L=[L\mid-\mathbf b]$ and compute a Smith normal form $U\widehat L V$ with $U,V$ unimodular~\cite{Stanley2016}. The columns of $V$ corresponding to zero columns of $U\widehat L V$ form an integer basis of $\ker \widehat L\cap\mathbb Z^{s+1}$. Their last coordinates generate the subgroup of signed scales. Their greatest common divisor is therefore $\delta(\profile)$, and a B\'ezout combination of the columns gives a vector $(\mathbf f_*,\delta(\profile))$ in the kernel.

Apply Lemma~\ref{lem:positive-patterns} with $d=\delta(\profile)$ and $B=2m_Ym_Z$. For every sufficiently large positive multiple $t$ of $d$, there is a nonnegative integer solution in which each common label multiplicity exceeds $B$. Summing the support counts gives $tv_1A_Y/n_Y=tv_2$ pattern copies on the $Y$ side and $tv_1A_Z/n_Z=tv_3$ on the $Z$ side. Assign one copy to each vertex. Lemma~\ref{lem:pattern-switching} gives a simple bipartite graph with these patterns. Let the slice at $x$ consist of the edges whose labels contain $x$. On side $W$, its $tA_W$ nonisolated vertices have degree $D_W$ by the pattern equations and the definition of a pattern. The union graph has degree $m_W$ on side $W$, and every edge lies in $h$ slices. These are conditions~(i)--(iii) of Theorem~\ref{thm:slices} in the order $(2,3,1)$, proving realizability.

The threshold in Lemma~\ref{lem:positive-patterns} is computable. For each smaller positive multiple of $d$, one can test realizability by enumerating the subsets of $X\times Y\times Z$ of size $tN$. Finally, $d$ is an eventual period by the equivalence just proved. If $e$ is any eventual period, take a sufficiently large multiple $t$ of $d$. Then $\profile^{(t+e)}$ is realizable, so $d\mid t+e$ and hence $d\mid e$. This proves minimality.
\end{proof}

\Needspace{9\baselineskip}
\subsection{Profiles With Eventual Period One}\label{sec:scale-one}

By Theorem~\ref{thm:scale}, $\profile^{(t)}$ is realizable for all sufficiently large $t$ if and only if $\delta(\profile)=1$. The exchange argument of Section~\ref{sec:max-exchanges} gives a sufficient condition.

\begin{corollary}\label{cor:scale-exchanges}
Let $\profile\in\Theta_3(\vv)$. If at least one of $g_{12}/v_2$ and $g_{13}/v_3$ lies in the interval $[N/g_{23}+2,v_1)$, then $\delta(\profile)=1$.
\end{corollary}
\begin{proof}
In the notation of Section~\ref{sec:scale-graph}, $n_Y\mid A_Yv_1$ and $n_Z\mid A_Zv_1$ since $A_Yv_1=n_Yv_2$ and $A_Zv_1=n_Zv_3$. By hypothesis, $h+2\le n_W<v_1$ on at least one side. Proposition~\ref{prop:signed-exchanges} gives a signed solution of~\eqref{eq:pattern-balance} at $t=1$, so $\delta(\profile)=1$.
\end{proof}

\Needspace{9\baselineskip}
\begin{corollary}[Type B profiles]\label{cor:scale-type-b}
Every admissible type~B profile $\profile$ has $\delta(\profile)=1$.
\end{corollary}
\begin{proof}
Write $\profile$ as in~\eqref{eq:B} with pairwise coprime factors $p,q,r$. Scaling replaces $r$ by $tr$ and leaves $p,q,a,b,c,K$ unchanged. If $K\le abc$, Theorem~\ref{thm:Boffset} gives a realization for every $t\ge1$. If $K>abc$, then~\eqref{eq:Bconditions} gives $aq,bp\ge K/c>ab$. Since $\gcd(p,q)=1$, Proposition~\ref{prop:fixed-pq} applies for every sufficiently large $tr$, even when $tr$ has a common divisor with $p$ or $q$. In both cases $\profile^{(t)}$ is realizable for all sufficiently large $t$. Theorem~\ref{thm:scale} gives $\delta(\profile)=1$.
\end{proof}

\Needspace{10\baselineskip}
\begin{example}[Period one with an exception at scale one]\label{ex:scale-357}
Take $(p,q,r)=(3,5,7)$, $a=b=c=1$ and $K=3$. The admissible profile
\[
 \profile=(15,21,35;\,105,105,105;\,315)
\]
is unrealizable by Theorem~\ref{thm:main}. Yet $\delta(\profile)=1$ by Corollary~\ref{cor:scale-type-b}. Corollary~\ref{cor:scale-exchanges} also applies since $h=3$ and $n_Y=5=h+2<v_1$. In fact,
\[
 \profile^{(t)}=(15,21t,35t;\,105t,105t,105t;\,315t)
\]
has factors $(3,5,7t)$ in~\eqref{eq:B}. Theorem~\ref{thm:formal} shows that it is realizable for every $t\ge2$. Thus $t=1$ is the only exception.
\end{example}

\Needspace{12\baselineskip}
\subsection{Realization of Arbitrary Eventual Periods}\label{sec:scale-periods}

In Proposition~\ref{prop:signed-small} the support sizes $h$ and $h+1$ forced the pattern on each support. The same rigidity in the next family forces a divisibility condition on the scale itself.

\begin{proposition}[Prescribed least eventual periods]\label{prop:period}
For an integer $v\ge3$, set $u=v-2$ and $w=v-1$. The profile $\profile=(v,v,v;vu,vw,vw;vuw)$ is admissible. For every positive integer $t$,
\[
 \profile^{(t)}=(v,vt,vt;vut,vwt,vwt;vuwt)
 \quad\text{is realizable if and only if}\quad w\mid 2t.
\]
Consequently, $\delta(\profile)=w/\gcd(w,2)$, and every positive integer occurs as the least eventual period of an admissible profile.
\end{proposition}
\begin{proof}
We first verify the elementary conditions~\eqref{eq:divisibility}--\eqref{eq:conditional} at $t=1$. The pair levels $vu,vw,vw$ are multiples of $v$ and divisors of $vuw$. The size bounds follow from $1\le u<w<v$. In~\eqref{eq:conditional} the first two inequalities hold with equality and the third reduces to $uw\le w^2$.

Suppose $\profile^{(t)}$ is realizable. In the notation of Section~\ref{sec:scale-graph}, $h=n_Y=u$ and $n_Z=w=h+1$. On alphabets $X,Y,Z$ of sizes $v,vt,vt$, each $y\in Y$ has $u$
neighbors in $X$ and $w$ in $Z$. Each incident edge $yz$ has $u$
extensions, hence the same $u$-set as label. Each $z\in Z$ has $w$ neighbors in $X$ and $w$ in $Y$. Each of its $w$ labels omits one of its neighbors in $X$. Each supported pair $xz$ occurs $u=w-1$ times, so each neighbor is omitted once. Each $x\in X$ has $wt$ third neighbors,
so exactly $t$ third symbols omit $x$ from their supports.
For each $u$-set $T\subseteq X$, the complement $X\setminus T$ has two points.
A third symbol contributes one occurrence of $T$ exactly when the point
missing from its support is one of these two. Thus $T$ labels $2t$ edges.
Since each $y$ contributes $w$ identical labels, $w\mid2t$.

Conversely, suppose $w\mid2t$. For each $x\in X$ take $t$ third symbols
with support $X\setminus\{x\}$. At each third symbol list all $u$-subsets
of its support once. Partition the $2t$ occurrences of each $u$-set into
groups of $w$ and give each group a distinct second symbol. A group
contains $w$ distinct third symbols since each list has no repetitions.
There are $\binom v2(2t/w)=vt$ second symbols. Each first symbol lies in
$\binom{v-1}{2}(2t/w)=ut$ second supports and $wt$ third supports.
Join each second symbol to the $w$ third symbols in its group and label these edges by the group's common $u$-set. The resulting graph is simple and $w$-regular. In the slice at $x$, its $ut$ nonisolated second symbols have degree $w$ and its $wt$ nonisolated third symbols have degree $u$. Every edge lies in $u$ slices, so Theorem~\ref{thm:slices} gives the claimed realization.

Since $w\mid 2t$ is equivalent to $w/\gcd(w,2)\mid t$, Theorem~\ref{thm:scale} gives $\delta(\profile)=w/\gcd(w,2)$. Given any positive integer $d$, choose $v=2d+1$. Then $w=2d$, and $\profile^{(t)}$ is realizable exactly for the positive multiples of $d$, with no exceptions.
\end{proof}

\Needspace{12\baselineskip}
\section{Equal Alphabets and Conditional Independence}\label{sec:equal}

We specialize Theorem~\ref{thm:slices} to admissible type~C profiles $(m,m,m;ma,mb,mc;mK)$ with $1\le a\le b\le c\le m$. As shown in Table~\ref{tab:slice-special}, the pair support graph for columns $1,2$ is $a$-regular on two sets of $m$ vertices. Each of the $m$ slices has $b$ nonisolated vertices of degree $K/b$ on the left and $c$ of degree $K/c$ on the right. Each edge belongs to $K/a$ slices. For fixed $a,b,c,K$, disjoint unions of such coverings show that the realizable sizes $m$ are closed under addition (Proposition~\ref{prop:disjoint-union}).

Sections~\ref{sec:equal-direct} and~\ref{sec:equal-arithmetic} give constructions for several families of profiles. For $b=c=d$ and $K=ad$, the two conditional independences reduce the covering problem to the partition criterion of Theorem~\ref{thm:qua-parts}. We use this criterion to determine $\mathcal M(a,d)$ for $d<4a$, prove eventual realizability for $d\ge4a$ and bound the cutoff at $d=4a$ (Theorem~\ref{thm:qua-eventual}). Section~\ref{sec:equal-a2} returns to general type~C profiles with $a=2$.

\subsection{Direct Constructions for Equal Alphabets}\label{sec:equal-direct}
Index the slices here by the first symbol $x$. In a support invariant under the simultaneous cyclic shift, the slice at $x$ is the translate by $(x,x)$ of the slice at zero. Thus the cyclic criterion of Theorem~\ref{thm:cyclic} reduces to counting differences. For a set of offsets $D\subseteq\Z_m^2$, define
\begin{equation}\label{eq:Cseed}
 Q=\{(x,x+u,x+v):x\in\Z_m,\ (u,v)\in D\}.
\end{equation}
The support $Q$ realizes~\eqref{eq:C} precisely when $|D|=K$ and the following counts hold as $(u,v)$ ranges over $D$. The first offset $u$ takes $a$ values, each $K/a$ times, and $v$ takes $b$ values, each $K/b$ times. The difference $v-u$ takes $c$ values, each $K/c$ times. Indeed, translating a single offset $(u,v)$ covers the perfect matching $\{(y,y+v-u):y\in\Z_m\}$ once in columns $2,3$, and similarly for the other two projections.

\Needspace{9\baselineskip}
\begin{proposition}\label{prop:Cfamilies}
The admissible profile $(m,m,m;ma,mb,mc;mK)$ with $a\le b\le c$ is realizable in each case below.
\begin{enumerate}[nosep,label=\textup{(\roman*)}]
\item $a=1$.
\item $a=b=c=s$, $s\mid m$ and $K=s\ell$ for an integer $1\le\ell\le s$.
\item $a=b=c=K=s$ for any integer $1\le s\le m$.
\item $m\ge3$, $a=b=c=m-1$ and $K=(m-1)(m-2)$.
\end{enumerate}
\end{proposition}

\begin{proof}
For (i), $b,c\mid K$ and $K\le b\le c$ imply $b=c=K$. Take
\begin{equation}\label{eq:Cdeterministic}
 Q=\{(x,x,x+t):x\in\Z_m,\ t\in[K]\}.
\end{equation}
Each symbol occurs $K$ times. Each supported pair in columns $1,2$ occurs $K$ times, and each supported pair in columns $1,3$ or $2,3$ occurs once.

For (ii), take the rows
\begin{equation}\label{eq:Clayers}
 (us+x,us+y,us+((x+y+t)\bmod s)),
\end{equation}
where $u\in[m/s]$, $x,y\in[s]$ and $t\in[\ell]$.
Within each of the $m/s$ blocks, the $\ell$ Latin squares indexed by $t$ give disjoint sets of triples.
Every supported pair has exactly $\ell$ extensions, and every symbol
occurs $s\ell$ times. Distinctness follows because $t$ is recovered from a
row modulo $s$.

For (iii), the case $s=m$ follows from the Latin square $(x,y)\mapsto x+y$ on $\Z_m$. For odd $m$ and any $s\le m$, take
\[
 D=\{(j,2j):j\in[s]\}\subseteq\Z_m^2.
\]
The residues $u$ and $v-u$ both equal $j$, and $v=2j$ is distinct for distinct $j$ since $m$ is odd.
For even $m=2r$ and $s<m$, define $\phi:[m-1]\to\Z_m$ by
\begin{equation}\label{eq:partial-permutation}
 \phi(j)=\begin{cases}2j,&0\le j<r,\\2j+1\pmod m,&r\le j\le m-2.
 \end{cases}
\end{equation}
The first interval gives the even residues and the second gives distinct odd residues. The differences $\phi(j)-j$ are $j$ on the first interval and $j+1$ on the second. Thus they run through $\Z_m\setminus\{r\}$ without repetition. Restricting to $j\in[s]$ gives the required offsets $(j,\phi(j))$ in~\eqref{eq:Cseed}.

For (iv), take all ordered triples of pairwise distinct symbols in $[m]$. Every ordered pair of different symbols has exactly
$m-2$ possible third symbols, and each singleton has
$(m-1)(m-2)$ extensions.
\end{proof}

Parts~(ii) and~(iv) of Proposition~\ref{prop:Cfamilies} give symmetric profiles with pair multiplicity $d-1$ on alphabets of sizes $d$ and $d+1$, respectively, for $d\ge2$. They are precisely the two generators in Theorem~\ref{thm:symmetric-near}(i) for $k=1$ and $d\ge4$. Section~\ref{sec:sym-cutoff} uses both sizes to prove Theorem~\ref{thm:all-symmetric}.

\subsection{An Arithmetic Sufficient Condition for Realizability}\label{sec:equal-arithmetic}
We now allow the three pair parameters to differ. In the following construction, the pair support graph for columns $1,2$ is a disjoint union of $m/a$ copies of $K_{a,a}$. Two coordinates shared by the first and second symbols determine the copy. We select the $K/a$ slices covering each edge by restricting the possible residues of a sum. This also gives the other two pair multiplicities in Theorem~\ref{thm:slices}.

\begin{theorem}\label{thm:equal-arithmetic}
Let $m,a,b,c,K$ be positive integers with $1\le a\le b\le c\le m$. Set
\[
 L=\operatorname{lcm}(a,b,c),\qquad G=\gcd(ab,ac,bc).
\]
The profile $(m,m,m;ma,mb,mc;mK)$ is realizable if
\[
                  L\mid m,\qquad L\mid G,\qquad
                  K\in\{L,2L,\ldots,G\}.
\]
\end{theorem}
\begin{proof}
For a prime with exponents $i\le j\le k$ in $a,b,c$ after sorting, the exponents in $G$ and $L$ are $i+j$ and $k$, respectively. Hence $GL=abc$. Put $q=G/L$ and $t=K/L$. Both are integers and $1\le t\le q$. Let the seven parameters below range independently over the sets $[h]$, where $h$ is the indicated size.
\[
\setlength{\arraycolsep}{2.5pt}\begin{array}{c|ccccccc}
\text{Parameter}&w&u_1&u_2&u_3&v_{12}&v_{13}&v_{23}\\ \hline
\text{Size}&m/L&G/c&G/b&G/a&L/a&L/b&L/c
\end{array}
\]
Retain the tuples with $(u_1+u_2+u_3)\bmod q<t$.
Form the three entries of a row by
\[
\begin{aligned}
 x_1&=(w,u_1,v_{12},v_{13}),\\
 x_2&=(w,u_2,v_{12},v_{23}),\\
 x_3&=(w,u_3,v_{13},v_{23}).
\end{aligned}
\]
The first alphabet has size $(m/L)(G/c)(L/a)(L/b)=m$ since $GL=abc$, and similarly for the others. The three entries together specify all seven parameters, so distinct tuples give distinct rows. The product of the range sizes is $mG$. For fixed values of the other parameters, $u_3$ runs through $G/a=q(L/a)$ consecutive integers. Exactly $t$ values per block of $q$ survive, giving $mG(t/q)=mK$ rows.

The pairs $(x_1,x_2)$ must agree in $w,v_{12}$. There are $(m/L)(L/a)=m/a$ choices of these shared coordinates, each leaving $(G/c)(L/b)=a$ first symbols and $(G/b)(L/c)=a$ second symbols. For any such pair, only $u_3$ is unspecified.
Exactly $tL/a=K/a$ choices survive. The other two pair multiplicities
are $K/b$ and $K/c$ by the same argument. Thus each first symbol occurs in $a(K/a)=K$ rows. The other singleton counts follow cyclically.
\end{proof}

Suppose $a,b,c$ are powers of a common prime. Then $L=c$ and $G=ab$. Admissibility gives $c\le K\le ab$, hence $c\mid ab$. Thus whenever $c\mid m$, Theorem~\ref{thm:equal-arithmetic} applies to every admissible $K$.

In general $K$ need not divide $G$. For instance, $(a,b,c)=(3,6,6)$ gives $L=6$ and $G=18$. The admissible multiplier $K=12$ belongs to $\{6,12,18\}$, so the construction applies at every positive multiple of six.

\Needspace{9\baselineskip}
\subsection{Reduction to Integer Partitions and Proof of Theorem~\ref{thm:qua-parts}}\label{sec:qua-boundary}

Set $b=c=d$ and $K=ad$, as in the definition of $\mathcal M(a,d)$ in Section~\ref{sec:C}. With the third symbol indexing the slices, the $d$ nonisolated vertices on each side of a slice have their full degree $a$. The slice therefore consists of whole components of the pair support graph for columns $1,2$, as in Theorem~\ref{thm:two-CI}. We now encode the covering by the sizes of these components. This requires both the incidence counts in~\eqref{eq:qua-parts} and the capacity constraint in~\eqref{eq:qua-parts-cap}, which bounds how many components of any given size can occur together in one slice.

\begin{proof}[Proof of Theorem~\ref{thm:qua-parts}]\phantomsection\label{proof:qua-parts}
In an $a$-regular bipartite graph, each component has the same number $i$ of vertices on each side. Simplicity gives $i\ge a$, and containment in a slice gives $i\le d$. The component sizes in a slice thus form a partition $\lambda$ of $d$ into parts of size at least $a$.

Let $n_i$ count components with $i$ vertices on each side and let $z_\lambda$ count slices with partition $\lambda$. There are $m$ slices, and each component belongs to exactly $K/a=d$ of them. Counting incidences of slices with components of size $i$ gives $\sum_\lambda z_\lambda\lambda_i=d n_i$, proving~\eqref{eq:qua-parts}. A slice cannot contain more than $n_i$ such components, which gives~\eqref{eq:qua-parts-cap}.

Conversely, multiplying the second equality of~\eqref{eq:qua-parts} by $i$ and summing gives $\sum_i i n_i=m$. Split each of the first two alphabets into matched groups, with $n_i$ groups of size $i$ on each side. Within each matched pair use an $a$-regular simple bipartite graph, for example the edges $(x,(x+t)\bmod i)$ for $x\in[i]$ and $t\in[a]$. We will assign each such graph as a unit, so connectivity is unnecessary.

Give $z_\lambda$ third symbols the partition $\lambda$. Fix $i$ with $n_i>0$. List the $n_i$ matched groups of size $i$ in cyclic order and repeat the list $d$ times. In a fixed order of the third symbols, give a symbol assigned partition $\lambda$ the next $\lambda_i$ groups from this list. Equation~\eqref{eq:qua-parts} exhausts the list exactly. Condition~\eqref{eq:qua-parts-cap} prevents a group from being assigned twice to one symbol. Do this independently for each $i$. For each third symbol, include all edges of its assigned graphs as rows with that symbol. Each assigned graph occurs at $d$ distinct third symbols, so every edge has $d$ extensions. A supported pair involving the third column has $a$ extensions by regularity. Thus each first or second symbol occurs $ad$ times, and each third symbol occurs $\sum_i ai\lambda_i=ad$ times.
\end{proof}

The sufficient condition in Corollary~\ref{cor:two-CI-gcd} has a simple partition interpretation. If $m\ge d$ and $s=\gcd(m,d)\ge a$, use $m$ copies of the partition with $d/s$ parts of size $s$. Take $n_s=m/s$ and all other $n_i=0$. Since $m/s\ge d/s$, the capacity condition~\eqref{eq:qua-parts-cap} holds, and~\eqref{eq:qua-parts} gives $m\in\mathcal M(a,d)$. In particular, $d\in\mathcal M(a,d)$, and Proposition~\ref{prop:disjoint-union} shows that $\mathcal M(a,d)$ is closed under addition.

\subsection{\texorpdfstring{Exact Characterization for $d<4a$}{Exact Characterization for d < 4a}}\label{sec:qua-short}
Each component contributes at least $a$ vertices on each side of a slice. When $d<4a$, a slice can therefore contain at most three components. This restriction lets us solve the partition conditions~\eqref{eq:qua-parts}--\eqref{eq:qua-parts-cap} explicitly.

\Needspace{9\baselineskip}
\begin{theorem}\label{thm:qua-short}
For integers $1\le a\le d<4a$, $\mathcal M(a,d)$ consists of the positive sums, with repetition allowed, of the following generators.
\[
\begin{array}{c|l}
\text{Generators} & \text{When included} \\ \hline
 d& \text{always}\\
 3d/2 & 2\mid d\ \text{and}\ d\ge 2a\\
 4d/3,\ 5d/3 & 3\mid d\ \text{and}\ d\ge 3a
\end{array}
\]
\end{theorem}

\begin{proof}
Each listed generator has greatest common divisor with $d$ at least $a$, so the equal-part construction gives a realizing support for it. Taking disjoint unions as in Proposition~\ref{prop:disjoint-union} realizes every positive sum. Conversely, take a solution of Theorem~\ref{thm:qua-parts}. Each partition has at most three parts. The singleton $(d)$ occurs a multiple of $d$ times by~\eqref{eq:qua-parts}. For an unequal pair $(i,d-i)$ with $i<d/2$, the larger part cannot occur in a triple because every part of a triple is at most $d-2a<d/2$. The larger part can occur only in this pair, so its count is a multiple of $d$ as well.

Let $z$ count the equal pairs $(d/2,d/2)$, taking $z=0$ if unavailable. The part $d/2$ occurs nowhere else. Thus $d\mid 2z$, and if $z>0$ then $2z/d\ge2$ by~\eqref{eq:qua-parts-cap}. If $2z/d$ is even, $z$ is a multiple of $d$. Otherwise $d$ is even and $2z/d\ge3$, so $z-3d/2$ is a nonnegative multiple of $d$.

Let $y$ count the triples. The counts of singletons and unequal pairs are multiples of $d$, so $m-z\equiv y\pmod d$. Summing all part counts and using $d\mid 2z$ also gives $d\mid 3y$. If $m-z>0$, choose a part $i$ appearing outside the equal pairs. Then $n_i>0$ and $i$ occurs only among these $m-z$ partitions, at most $n_i$ times in each by~\eqref{eq:qua-parts-cap}, and $d n_i$ times overall. Thus $m-z\ge d$. If $3\nmid d$ or $d<3a$, then $m-z$ is a multiple of $d$. Otherwise it is a multiple of $d/3$ and, when positive, is at least $d$. Every integer at least three is a sum of $3,4,5$, as is seen by successively subtracting $3$ until reaching one of them. Scaling by $d/3$ gives the stated generators.
\end{proof}

\Needspace{8\baselineskip}
\begin{corollary}[Complementation of slices]\label{cor:qua-complement}
Let $1\le a\le d<m$ be integers. If $m-d<a$, then $m\notin\mathcal M(a,d)$. If $m-d\ge a$, then
\[
 m\in\mathcal M(a,d)\quad\Longleftrightarrow\quad m\in\mathcal M(a,m-d).
\]
Consequently, for $m\ge d$ there is an exact test for membership in $\mathcal M(a,d)$ whenever $\min\{d,m-d\}<4a$.
\end{corollary}

\begin{proof}
Given a realizing support, replace each slice by its edge complement in the first--second pair support graph. The new slice consists of the components omitted by the original slice, so it has $m-d$ nonisolated vertices on each side, all of degree $a$. Each edge lies in $m-d$ new slices. Since $m>d$, these slices still cover the graph. If $m-d<a$, no such nonempty slice can exist. Otherwise Theorem~\ref{thm:slices} gives $m\in\mathcal M(a,m-d)$, and complementing again proves the converse.

For $m=d$ the partition $(d)$ suffices. For $m>d$ apply Theorem~\ref{thm:qua-short} directly if $d<4a$ or after complementation if $a\le m-d<4a$.
\end{proof}

For $2a<\min\{d,m-d\}<4a$, realizability can hold even when $\gcd(m,d)<a$. Example~\ref{ex:boundary-gcd-not-necessary} gives $(a,d,m)=(2,6,17)$.

\Needspace{8\baselineskip}
\begin{example}[The cutoff for $a=2$ and $d=8$]\label{ex:qua-28}
At the boundary $d=4a$, we have
\[
 \mathcal M(2,8)=\{8,10,12,14\}\cup\{m\in\Z:m\ge16\}.
\]
Indeed, every even $m\ge8$ satisfies $\gcd(m,8)\ge2$. For $m=9,11,13,15$, the complementary values $m-8$ are $1,3,5,7$, respectively. Corollary~\ref{cor:qua-complement} rules out $m=9$ directly. For each of $3,5,7$, the only generator in Theorem~\ref{thm:qua-short} is the number itself, and it does not divide the corresponding $m$. Complementation thus excludes the other three sizes.

For any odd $m\ge17$, take
\[
 \begin{gathered}
 z_{(2,2,2,2)}=m-12,\qquad z_{(2,3,3)}=12,\\
 n_2=(m-9)/2,\qquad n_3=3,
 \end{gathered}
\]
with all other counts zero. The part counts are $4(m-12)+12=8n_2$ and $2\cdot12=8n_3$. Since $n_2\ge4$ and $n_3=3$, both partitions satisfy~\eqref{eq:qua-parts-cap}. Theorem~\ref{thm:qua-parts} gives the required realizations. Hence $C(2,8)=16$.
\end{example}

\subsection{\texorpdfstring{Eventual Realizability for $d\ge4a$}{Eventual Realizability for d \unichar{8805} 4a}}\label{sec:qua-large}
When $d\ge4a$, a slice can contain four or more components, as in Example~\ref{ex:qua-28}. We construct partition counts satisfying~\eqref{eq:qua-parts}--\eqref{eq:qua-parts-cap} for every sufficiently large $m$. Binary addition bounds the number of distinct partitions used.

For a positive integer $s$, let $L_2(s)$ count the additions needed to obtain $s$ from $1$ by the binary method, counting each doubling as one addition. Each binary digit after the leading one requires a doubling, and each subsequent one also requires adding one. Thus $L_2(s)=\lfloor\log_2 s\rfloor+w(s)-1$, where $w(s)$ is the number of ones in the binary expansion of $s$. Set $L_2(0)=0$.

\Needspace{8\baselineskip}
\begin{theorem}\label{thm:qua-large}
Let $a,d$ be positive integers with $d\ge4a$ and write $d=qa+t$ with $0\le t<a$. Put
\[
 S=3+2L_2(a)+2L_2(t),\qquad M=(2d-1)S.
\]
Every integer $m\ge M$ belongs to $\mathcal M(a,d)$.
\end{theorem}

\begin{proof}
In $\mathbb Z^{d-a+1}$ with coordinates indexed by $i=a,\ldots,d$, let $e_i$ be the unit vector at index $i$. Represent $\lambda\in\mathcal P(a,d)$ by its multiplicity vector $\sum_i\lambda_i e_i$. We first allow signed coefficients. We seek an integer combination of at most $S$ distinct partition vectors with coefficient sum one. If every coordinate of the resulting vector is divisible by $d$, we can prescribe the total number of slices modulo $d$.

For each binary addition $i+j=k$ used to reach $a$ or $t$, use the difference of the two partitions
\[
 (a+i,a+j,d-2a-k)\quad\text{and}\quad(a,a+k,d-2a-k).
\]
These are valid since $k\le a$ and $d\ge4a$. Also use the difference of $(a,a,d-2a)$ and $(2a,d-2a)$. For vectors write $\equiv$ for equality modulo the integer span of all these differences, and set $v=e_{a+1}-e_a$. The difference for $i+j=k$ gives $e_{a+k}\equiv e_{a+i}+e_{a+j}-e_a$. Starting with $k=0,1$ and applying this relation along the additions gives
\[
 e_{a+k}\equiv e_a+k v\qquad(k=a,t),
\]
including $t=0$, which requires no additions. The extra difference gives $e_{2a}\equiv 2e_a$, hence $e_a\equiv a v$. The multiplicity vector $P$ of the partition with $q-1$ parts $a$ and one part $a+t$ satisfies
\[
 P=(q-1)e_a+e_{a+t}\equiv q e_a+t v\equiv d v.
\]
Subtracting the corresponding integer combination of differences from $P$ gives $d v$. Each difference uses one partition with coefficient $1$ and one with coefficient $-1$. Hence the resulting partition coefficients sum to one. The number of distinct partitions used is at most $1+2+2L_2(a)+2L_2(t)$.

Now take $m\ge M$ and multiply the coefficients by $m$. Replace each coefficient divisible by $d$ by zero and each remaining coefficient by $d+r$, where $1\le r<d$ is its residue modulo $d$. The sum $m_0$ of the new counts is at most $(2d-1)S$ and satisfies $m_0\equiv m\pmod d$. Since $m-m_0$ is a nonnegative multiple of $d$, add $m-m_0$ copies of $(d)$. The vector of part counts is still congruent to $mdv$ modulo $d$, so~\eqref{eq:qua-parts} defines integers $n_i$. For each partition with $z_\lambda>0$ we have $d n_i\ge z_\lambda\lambda_i\ge d\lambda_i$, proving~\eqref{eq:qua-parts-cap}. Theorem~\ref{thm:qua-parts} completes the construction.
\end{proof}

\Needspace{6\baselineskip}
\begin{proof}[Proof of Theorem~\ref{thm:qua-eventual}\textup{(i)}]\phantomsection\label{proof:qua-eventual}
For $a=1$, the construction with equal parts of size $\gcd(m,d)$ applies to every $m\ge d$. Suppose $a\ge2$. For $d\ge4a$, Theorem~\ref{thm:qua-large} gives the assertion.

For $d<4a$, all generators in Theorem~\ref{thm:qua-short} are multiples of $d/\gcd(d,6)$. If every sufficiently large integer belongs to $\mathcal M(a,d)$, then $d\mid6$. For $d=2,3$ only $d$ is available. For $d=6$ and $a\ge3$, every available generator is divisible by three. This leaves $(a,d)=(2,6)$. Its generators $6,8,9,10$ give every integer from $14$ to $19$ and hence, by addition of $6$, every integer at least $14$.
\end{proof}

For fixed $a,d$ with $d\ge4a$, Theorem~\ref{thm:qua-large} reduces the computation of $\mathcal M(a,d)$ to testing $d\le m<M$ by Theorem~\ref{thm:qua-parts}. Equivalently, one may record the least realizable $m$ in each residue class modulo $d$. It suffices to search through $M+d-1$, since adding $d$ preserves realizability.

\subsection{\texorpdfstring{Sharp Order of the Realizability Cutoff at $d=4a$}{Sharp Order of the Realizability Cutoff at d = 4a}}\label{sec:qua-cutoff}
At $d=4a$, Theorem~\ref{thm:qua-large} gives an upper bound of order $a\log a$ for $C(a,4a)$. To obtain a matching lower bound, we use the incidence equations~\eqref{eq:qua-parts} to bound a determinant from below and the capacity condition~\eqref{eq:qua-parts-cap} to bound it from above.

\begin{theorem}\label{thm:qua-det}
Let $a,d$ be positive integers with $d\ge4a$, and let $q=\lfloor d/a\rfloor$. If $m\in\mathcal M(a,d)$, then
\[
   m\ \ge\ 2a\log_q\!\left(\frac{d}{\gcd(d,m)}\right).
\]
\end{theorem}

\begin{proof}
Take a solution of Theorem~\ref{thm:qua-parts}. Form the $p\times t$ integer matrix $U=(\lambda_i)_{i,\lambda}$, indexing rows by the $p$ sizes with $n_i>0$ and columns by the $t$ partitions with $z_\lambda>0$. With $n=(n_i)_i\in\mathbb Z^p$, $z=(z_\lambda)_\lambda\in\mathbb Z^t$ and the all-ones column $\mathbf 1\in\mathbb Z^t$, we have $Uz=dn$ and $\mathbf 1^{\mathsf T}z=m$. Weighting the rows of $U$ by $i/d$ and summing gives $\mathbf 1^{\mathsf T}$, since omitted sizes have zero multiplicity in each retained partition. Choose a nonsingular $r\times r$ submatrix $B$ with row set $I$, where $r=\operatorname{rank}_{\mathbb Q}U$. The rows of $U$ indexed by $I$ form a basis of its rational row space. To express $\mathbf 1^{\mathsf T}$ in this basis, it suffices to solve for its coefficients on the $r$ columns used in $B$, since $B$ is nonsingular. By Cramer's rule their denominators divide $|\det B|$. Thus $|\det B|\mathbf 1^{\mathsf T}$ is an integer combination of the selected rows. Multiplication by $z$ yields
\[
  d\mid m |\det B|,\qquad
  \frac{d}{\gcd(d,m)}\mid |\det B|.
\]

Divide each row of $B$ indexed by $i$ by $n_i$. Every entry now lies in $[0,1]$ by~\eqref{eq:qua-parts-cap}. Each column has at most $q$ nonzero entries because every part has size at least $a$. Thus each scaled column in $\mathbb R^r$ has norm at most $\sqrt q$. Hadamard's inequality gives
\[
 |\det B|\le q^{r/2}\prod_{i\in I} n_i
 \le q^{\frac12\sum_{i\in I} n_i}
 \le q^{m/(2a)}.
\]
Here $n_i\le2^{n_i-1}\le q^{(n_i-1)/2}$ since $q\ge4$, and $\sum_i i n_i=m$. Since $B$ is nonsingular, $|\det B|\ge d/\gcd(d,m)$. Taking logarithms gives the claim.
\end{proof}

\Needspace{6\baselineskip}
\begin{proof}[Proof of Theorem~\ref{thm:qua-eventual}\textup{(ii)}]\phantomsection\label{proof:qua-cutoff}
Set $d=4a$ and take the largest integer $m\equiv1\pmod d$ strictly below $2a\log_4 d$. Then $m\ge2a\log_4 d-d\ge d$ for sufficiently large $a$. Since $\gcd(d,m)=1$, Theorem~\ref{thm:qua-det} rules out this $m$. Combining the resulting lower bound with Theorem~\ref{thm:qua-large} gives
\[
 2a\log_4(4a)-4a<C(a,4a)\le(8a-1)(3+2L_2(a)).
\]
Both bounds have order $a\log a$ as $a\to\infty$.
\end{proof}

\subsection{Realizability When the Smallest Pair Parameter Is Two}\label{sec:equal-a2}
We return to the general type~C profile~\eqref{eq:C} with $a=2$. The pair support graph is $2$-regular. The two slice degrees satisfy $1\le K/c\le K/b\le2$. When both equal two, Section~\ref{sec:qua-boundary} applies. Otherwise a direct construction suffices. This reduction will be used in the proof of Theorem~\ref{thm:small-equal}.

\begin{corollary}\label{cor:equal-a2}
Let $b,c,m,K$ be positive integers with $2\le b\le c\le m$ such that the profile $(m,m,m;2m,mb,mc;mK)$ is admissible.
If $(c,K)\ne(b,2b)$, the profile is realizable. If $(c,K)=(b,2b)$, it is realizable if and only if $m\in\mathcal M(2,b)$.
\end{corollary}
\begin{proof}
When $c=b$ and $K=2b$, the assertion follows from the definition of $\mathcal M(2,b)$.
By~\eqref{eq:Cconditions}, $b\mid K$ and $K\le2b$, so either $K=b$ or $K=2b$. If $K=2b$, then $b\le c$ and $c\mid 2b$ imply $c=b$ or $c=2b$. In the latter case use
\[
   (x,x+i,x+2j),\qquad x\in\mathbb Z_m,\quad i\in[2],\quad j\in[b].
\]
The differences $i$ and $2j$ take $2$ and $b$ values, respectively, with multiplicities $b$ and $2$. The $2b$ differences $2j-i$ run from $-1$ to $2b-2$ without repetition modulo $m\ge2b$. Thus~\eqref{eq:Cseed} gives the required profile.

If $K=b$, then $c\mid b$ and $c\ge b$ give $c=b$, and $2\mid K$ makes $b$ even. Now $g_{13}=g_{23}=N$, so Theorem~\ref{thm:pair-determines} applies.
\end{proof}

\Needspace{12\baselineskip}
\section{Symmetric Profiles With Pair Multiplicity Near Its Maximum}\label{sec:dense-symmetric}

For the symmetric profile $(m,m,m;md,md,md;md\ell)$ of Section~\ref{sec:C}, Theorem~\ref{thm:slices} requires a $d$-regular bipartite graph on two sets of $m$ vertices. Each of the $m$ slices has $d$ nonisolated vertices of degree $\ell$ on each side, and every edge belongs to $\ell$ slices. Put $k=d-\ell$. At each nonisolated vertex of a slice, exactly $k$ incident edges lie outside it. When $k=0$, the slice therefore consists of whole components, as in Section~\ref{sec:qua-boundary}.

For $k\ge1$ and $d\ge(k+1)^2$, we prove Theorem~\ref{thm:symmetric-near} by bounding component sizes in Section~\ref{sec:sym-components} and constructing realizations of sizes $d$ through $d+k$ in Sections~\ref{sec:sym-cyclic} and~\ref{sec:sym-mixed}. Section~\ref{sec:sym-cutoff} gives the exact cutoff and applies the case $k=1$ to prove Theorem~\ref{thm:all-symmetric} and Corollary~\ref{cor:trade-four}. Section~\ref{sec:sym-boundary} treats small degrees and maximum multiplicity.

\subsection{Symmetric Profiles and the Graph-Covering Criterion}\label{sec:sym-cover}

\Needspace{7\baselineskip}
\begin{lemma}[A necessary condition from one slice]\label{lem:sym-slice}
If the symmetric profile with parameters $(m,d,\ell)$ is realizable, then
\[
 (m-d)(2d-m)\le d(d-\ell).
\]
\end{lemma}
\begin{proof}
Fix a slice and mark its $d$ nonisolated vertices on each side. In the pair support graph, the $m-d$ unmarked right vertices have total degree $(m-d)d$. Each marked left vertex has at most $d-\ell$ unmarked neighbors. The unmarked left vertices contribute at most $(m-d)^2$ edges to the total. Thus $(m-d)d\le d(d-\ell)+(m-d)^2$, as required.
\end{proof}

Lemma~\ref{lem:missing-pairs} extends this count to unequal pair parameters. For $(m,d,\ell)=(7,5,4)$, Lemma~\ref{lem:sym-slice} would give $6\le5$. For $m\ge2d$ the bound is automatic. For example, $(13,5,4)$ satisfies it, yet $13=2\cdot5+3$ gives $r=3>2=hk$, so Theorem~\ref{thm:symmetric-near}(i) excludes this profile.

To see why the two arithmetic criteria in Theorem~\ref{thm:symmetric-near}(i) agree, write $m=hd+r$ with $0\le r<d$. If $r\le hk$, distribute $r$ units among $h$ summands initially equal to $d$, adding at most $k$ to each. Conversely, any representation with $j$ summands from $d$ through $d+k$ has $j\le h$ and $r\le m-jd\le jk\le hk$.

\Needspace{10\baselineskip}
\subsection{Component Decomposition and Necessary Conditions}\label{sec:sym-components}

To obtain restrictions even when $m\ge2d$, we decompose the support into smaller realizations and apply Lemma~\ref{lem:sym-slice} to each. The equality case requires a further restriction.

\begin{lemma}\label{lem:dense-split}
Let $m,d,k$ be integers with $k\ge1$ and $m\ge d\ge4k$. Suppose a support realizes the symmetric profile with parameters $(m,d,d-k)$. Regard its alphabets as disjoint parts $X,Y,Z$ and its supported pairs as edges. On $X$ join two distinct vertices if they share a neighbor in $Y$ or $Z$.

Let $M$ be the number of vertices in a connected component of this graph. The component has exactly $M$ neighbors in each of $Y$ and $Z$. The rows whose first symbol lies in the component realize the symmetric profile with parameters $(M,d,d-k)$. For each component, $s=M-d$ is nonnegative and satisfies
\[
                         s(d-s)\leq dk .
\]
If equality holds, then $s>0$ and $(d/s)^3$ is an integer at most $M-1$.
For $d>4k$ each component is a clique. Every clique component satisfies
\[
              s\leq2k+\frac{2k(2k-1)}{d-2k}.
\]
\end{lemma}

\begin{proof}
Consider a component on $X$ with $M$ vertices and its neighbors in $Y,Z$.
Each such neighbor in $Y$ has all its $X$-neighbors in the component. Counting edges from both sides gives $Md$ edges and hence $M$ such neighbors. The same holds in $Z$, and $M\ge d$. Every supported $YZ$ pair occurs in a row, so it cannot join different components. Restricting to the component therefore preserves every symbol and pair multiplicity within it.

Two vertices of $X$ sharing a neighbor
in $Y$ each use at least $d-k$ of that neighbor's $d$ neighbors in $Z$.
Hence their $Z$-neighborhoods intersect in at least $d-2k$ vertices.
Since $d-2k>0$, the vertices also share a neighbor in $Z$. Exchanging $Y$ and $Z$ now shows that any adjacent pair in $X$ has at least $d-2k$ common neighbors in each of the two parts.
For $d>4k$, any two subsets of size at least $d-2k$ of a $d$-set intersect. Along a path of length two, the endpoints therefore share a $Y$-neighbor of the middle vertex. Thus each component is a clique.

In a clique component, each of the $d$ neighbors in $Y$ of a fixed $X$ vertex gives $d-1$ walks of length two to other $X$ vertices. Each of the $M-1$ possible endpoints is reached at least $d-2k$ times. Substituting $M=d+s$ in $(M-1)(d-2k)\leq d(d-1)$ gives the asserted upper bound on $s$.

Applying Lemma~\ref{lem:sym-slice} within a component gives $s(d-s)\le dk$. To analyze equality, let $A,B,C\in\{0,1\}^{M\times M}$ indicate the \emph{absent} pairs, with rows and columns indexed in the orders $XY,YZ,ZX$, respectively. Work over $\mathbb R$. Each matrix has
row and column sums $s$. The number of common $Y$-neighbors of
$x\in X,z\in Z$ in the component is $M-2s+(AB)_{xz}$. For a supported pair this is at least $d-k$, the number of distinct extensions in $Y$. Since $M-2s=d-s$, we obtain
\[
                   AB\geq (s-k)(J-C^{\mathsf T})
\]
entrywise, where $J$ is the $M\times M$ all-ones matrix. The row sums of the two sides are $s^2$ and $(s-k)d$, respectively.
If $s(d-s)=dk$, then $s>0$ and $\alpha=s-k=s^2/d>0$. The two sides of the entrywise bound have equal row sums, so $AB=\alpha(J-C^{\mathsf T})$, and similarly for $BC$ and $CA$.
In $(AB)C=A(BC)$ substitute these expressions and cancel $\alpha$. Since $JC=AJ=sJ$, this gives $C^{\mathsf T}C=AA^{\mathsf T}$ and, cyclically, $BB^{\mathsf T}=A^{\mathsf T}A$.
All three matrices and their transposes preserve the subspace of $\mathbb R^M$ orthogonal to the all-ones vector, on which $J$ vanishes. Hence on this subspace
\[
 (AA^{\mathsf T})^2=A BB^{\mathsf T} A^{\mathsf T}
     =\alpha^2 C^{\mathsf T}C=\alpha^2 AA^{\mathsf T}.
\]
The symmetric matrix $AA^{\mathsf T}$ has only $0$ and $\alpha^2$ as possible eigenvalues on that subspace. Its full trace is $Ms$, and the all-ones vector has eigenvalue $s^2$. Thus the restricted trace is $Ms-s^2=ds$. The multiplicity of $\alpha^2$ is $ds/\alpha^2=(d/s)^3$, an integer at most $M-1$.
\end{proof}

\Needspace{7\baselineskip}
Under $d\ge(k+1)^2$, the strict inequality $d>4k$ fails only at $(d,k)=(4,1)$. In this case the clique conclusion of Lemma~\ref{lem:dense-split} is unavailable, so we treat it separately.

\begin{lemma}\label{lem:dense-four}
Consider a support realizing the symmetric profile with parameters $(m,4,3)$, $m\ge4$. Use the graph on $X$ of Lemma~\ref{lem:dense-split}. Each connected component of the resulting graph has $4$, $5$ or $8$ vertices, with the same number of neighbors in each of $Y$ and $Z$.
\end{lemma}

\begin{proof}
Here $d=4$ and $k=1$. First suppose the component is a clique and write $M$ for its size. By Lemma~\ref{lem:dense-split}, $4\le M\le7$. If $M=6$, then $s=2$ and $s(d-s)=4=dk$, so the lemma would give $8\le5$. If $M=7$, the $4\cdot3$ walks from any fixed $X$ vertex via $Z$ to the other six $X$ vertices reach each of them at least twice. Thus any two distinct $X$ vertices have exactly two common $Z$-neighbors. Within the component their sets of $Z$-nonneighbors
are triples meeting in exactly one element. Fix $y\in Y$ in the component. For each of its four $X$-neighbors $x$, the $Z$-neighborhoods of $x$ and $y$ have at least three common elements. Their union has size at most five, so choose a pair of $Z$ vertices outside it. The four chosen pairs are distinct, since two different $X$ vertices have just one common nonneighbor in $Z$. Yet the three nonneighbors of $y$ in $Z$ contain only three pairs.

If a component is not a clique, take a path $x,u,x'$ with $x,x'$
nonadjacent. Write $Y_0,Y_1$ for the disjoint neighborhoods in $Y$
of $x,x'$ and similarly $Z_0,Z_1$. Let $D$ be the set of $X$ vertices adjacent to both $x$ and $x'$. It contains $u$.
Each vertex of $D$ has exactly two neighbors in each of
$Y_0,Y_1,Z_0,Z_1$ by the intersection bound of
Lemma~\ref{lem:dense-split}.

If $y\in Y_0$ has a neighbor in $D$, that supported pair has
three extensions. At least one lies in $Z_1$, since the vertex in $D$ has just two neighbors in $Z_0$ and none outside $Z_0\cup Z_1$. The resulting pair
$(y,z)$ with $z\in Z_1$ has three extensions in $X$, all belonging
to $D$ since they share $y$ with $x$ and $z$ with $x'$.
Consequently the four $X$-neighbors of $y$ are $x$ and three vertices
of $D$. The same assertion holds on $Z_0$, and on $Y_1,Z_1$ with
$x'$ in place of $x$.

The slice at $x$ is a $3$-regular graph on $Y_0,Z_0$, hence a connected $K_{4,4}$ minus a perfect matching. If one endpoint of a slice edge has a neighbor in $D$, three of its four $X$-neighbors belong to $D$. The edge itself has three extensions in $X$, so at least two are in $D$ and the other endpoint also has a neighbor in $D$.
Starting from a neighbor of $u$ propagates the assertion to all of
$Y_0,Z_0$. The same holds for $Y_1,Z_1$. Thus all neighbors of
these four sets in $X$ are confined to $\{x,x'\}\cup D$, and these
$X$ vertices have no neighbors outside the four sets. Counting
incidences between $Y_0$ and $D$ gives $2|D|=4\cdot3$, so the
component has size $8$.
\end{proof}

\Needspace{5\baselineskip}
\begin{proof}[Necessity in Theorem~\ref{thm:symmetric-near}\textup{(i)}]\phantomsection\label{proof:sym-necessity}
For $(d,k)=(4,1)$, Lemma~\ref{lem:dense-four} gives a decomposition of $m$ into summands $4,5,8$. In this sum we may replace each $8$ by $4+4$, so $m\in\langle4,5\rangle$.
Otherwise $d\geq(k+1)^2$ implies $d>4k$. For every component,
write $s=M-d$. The clique bound in Lemma~\ref{lem:dense-split} gives $s\le d-k-1$. Indeed, for $k=1$ and $d\ge5$ it gives $s\le2$, and for $k=2$ and $d\ge9$ it gives $s\le6$. For $k\ge3$ the denominator $d-2k\ge k^2+1$ gives $s<2k+4\le d-k-1$.
If $s\ge k+1$, then $(s-k-1)(d-k-1-s)\ge0$. Using the same lemma and $d\ge(k+1)^2$ yields
\[
 dk\geq s(d-s)\geq(k+1)(d-k-1)\geq dk.
\]
The last two expressions differ by $d-(k+1)^2$. Hence equality throughout requires $d=(k+1)^2$ with $k\ge2$, and
$s=k+1$ or $s=k(k+1)$. In the first case $(d/s)^3=(k+1)^3>M-1$.
In the second, $(d/s)^3=((k+1)/k)^3$ is not an integer.
Both contradict Lemma~\ref{lem:dense-split}. Thus every component has size in $\{d,\ldots,d+k\}$. Summing the sizes gives the claimed representation of $m$.
\end{proof}

\Needspace{10\baselineskip}
\subsection{A Cyclic Construction With Prescribed Missing Differences}\label{sec:sym-cyclic}

For a block of size $M=d+s$, each vertex must have $s$ nonneighbors in each pair support graph. We use Theorem~\ref{thm:cyclic} to prescribe these missing pairs by forbidding $s$ differences. The construction gives pair multiplicity $M-2s$, the desired value $d-k$ when $s=k$.

For a positive integer $n$, a \emph{difference triple} $(u,v,w)\in\mathbb Z_n^3$ with $u+v+w=0$ represents the $n$ rows $(x,y,z)\in\mathbb Z_n^3$ satisfying
\[
 y-x=u,\qquad z-y=v,\qquad x-z=w.
\]
These rows form one orbit under the simultaneous cyclic shift. In each of the three displayed orientations, every pair with the specified difference occurs once in the orbit. Its multiplicity in a union of orbits is therefore the number of chosen triples with that difference in the corresponding position.

\Needspace{12\baselineskip}
\begin{lemma}\label{lem:cyclic-small-complements}
Let $n,s$ be positive integers with $n>2s$. Suppose $\beta\in\{1,2\}$ satisfies $n\equiv\beta(s-1)\pmod 2$ and $n>3\beta(s-1)$. Set
\[
 S=\left\{\frac{n-\beta(s-1)}{2}+\beta i:i\in[s]\right\}\subseteq\mathbb Z_n.
\]
There exists a quasi-uniform support $Q\subseteq\mathbb Z_n^3$ with symmetric parameters $(n,n-s,n-2s)$ and the following properties.
\begin{enumerate}[label=\textup{(\roman*)}]
\item $Q$ is invariant under $(x,y,z)\mapsto(x+1,y+1,z+1)$.
\item In each of the three orientations, a pair occurs in $Q$ if and only if its difference lies outside $S$.
\item If $(x,y,z)\notin Q$ but all three of its pairs occur in $Q$, then each of $y-x$, $z-y$ and $x-z$ has an integer representative in $[-\beta(s-1),\beta(s-1)]$.
\end{enumerate}
\end{lemma}
\begin{proof}
Put $R=\beta(s-1)$. The forbidden set $S$ lies outside
$[-R,R]$ modulo $n$ since $n>3R$.
Begin with all rows for which the three differences lie outside $S$.
For an allowed difference $u$, there are $n$ ordered pairs of remaining differences with sum $-u$. Excluding $S$ in each coordinate leaves $n-2s$ plus the number of such pairs in $S^2$. In the progression defining $S$, the entries with indices $s-1-i$ and $j$ sum to $n-\beta(i-j)$. Thus the excess is the number of pairs $(i,j)\in[s]^2$ with $\beta(i-j)\equiv u\pmod n$.
For each $(i,j)\in[s]^2$ let $e=(i+j)\bmod s$ and delete the rows represented by
\[
       \bigl(\beta(i-j),\beta(j-e),\beta(e-i)\bigr)\pmod n .
\]
All entries are in the indicated interval. The deleted difference triples are distinct,
since their first two entries lift uniquely to that interval and,
after integer division by $\beta$, give $i-j$ and $-i$ modulo $s$.
Each coordinate removes the required excess since the pairs
$(i,j),(j,e),(e,i)$ each run through $[s]^2$. Each allowed pair therefore has $n-2s>0$ extensions, and each symbol has $n-s$ neighbors in either other column. Removing whole difference triples preserves invariance under the simultaneous shift.
\end{proof}

\Needspace{12\baselineskip}
\subsection{Construction by Adjoining Symbols and Reducing Pair Multiplicities}\label{sec:sym-mixed}

For $M=d+s$ with $0<s<k$, put $t=k-s$. We first extend a cyclic support from Lemma~\ref{lem:cyclic-small-complements} to alphabets of size $M$, with pair multiplicity $M-2s$. We then remove $t$ disjoint sets of rows, each covering every supported pair once in each projection onto two columns. Each removal lowers the covering multiplicity and both nonzero slice degrees in Theorem~\ref{thm:slices} by one. The pair support graphs are unchanged, and the final multiplicity is $M-2s-t=d-k$.

\begin{lemma}\label{lem:mixed-symmetric}
Let $n,s,t$ be positive integers and $q$ a prime power with $t\le s(q-2)$. Put $H=sq$ and $M=n+H$. Assume
\[
 n\geq H+s,\quad n\equiv\beta(s-1)\pmod 2,\quad
 n\geq 4\beta(s-1)+2+t
\]
for some $\beta\in\{1,2\}$. Then the symmetric profile with parameters $(M,M-s,M-2s-t)$ is realizable.
\end{lemma}

\begin{proof}
Use $n$ old and $H$ new symbols in each part. Since $q\ge3$ and $n\ge H+s>2s$, use Lemma~\ref{lem:cyclic-small-complements} on the old symbols. Label the new symbols
by $\mathbb F_q\times\mathbb Z_s$, allowing two new symbols in
different columns to occur together exactly when their field
coordinates differ. Initially include all triples of new symbols
with pairwise distinct field coordinates. Allow every mixed pair (one old and one new symbol),
and include all mixed triples whose two symbols of the same kind
form an allowed pair. Every vertex has degree $M-s$ in either
incident pair support. Every supported pair has $M-2s$ extensions,
since an old pair gains $H$ new extensions, a new pair has
$H-2s$ new and $n$ old extensions, and a mixed pair has
$n-s$ old and $H-s$ new extensions.

We remove $t$ sets of rows, each covering every supported pair once.
On the new symbols alone we have $s(q-2)$ disjoint choices.
For $\lambda\in\mathbb F_q\setminus\{0,1\}$ and $j\in\mathbb Z_s$
use the triples
\[
 ((x,u),(y,v),((1-\lambda)x+\lambda y,u+v+j)),\quad x,y\in\mathbb F_q,\quad x\ne y,\quad u,v\in\mathbb Z_s.
\]
Both field coefficients are nonzero, so any two symbols with distinct field coordinates determine the third. Its field coordinate differs from both, and the last component is determined by addition in $\mathbb Z_s$. Conversely, a row determines $\lambda$ since $x\ne y$, and then determines $j$. Thus the sets are disjoint. Choose any $t$ of them.

We next select rows consisting entirely of old symbols. Put $R=\beta(s-1)$ and define
$\epsilon_i=0$ for $0\leq i<n$ when $n$ is odd.
For even $n$, take $0\leq i<n-1$ and put
$\epsilon_i=0$ for $i<n/2$ and $\epsilon_i=1$ otherwise.
Choose $t$ distinct integer shifts $2R+1\le\tau\le n-2R-2$, one per selected set of new rows. For each shift consider the difference triples
\[
          (i,\ i+\tau+\epsilon_i,\ -2i-\tau-\epsilon_i)\pmod n .
\]
There are $n-4R-2\ge t$ possible shifts. Within a shift no
coordinate repeats. For odd $n$ this follows from invertibility of $2$ modulo $n$. For even $n$, the residues $2i+\epsilon_i$
run first through the even residues, then through distinct odd
residues, and $i+\epsilon_i$ is strictly increasing below $n$.
The first two entries recover $i$ and $\tau$, so different shifts give disjoint sets of triples. The second entry minus the first is $\tau+\epsilon_i\in[2R+1,n-2R-1]$. Hence the first two entries cannot both have representatives in $[-R,R]$, which excludes the deletions of Lemma~\ref{lem:cyclic-small-complements}.

Discard triples containing a forbidden difference. Each coordinate rules out at most $s$ triples, leaving at least $n-1-3s$ per shift. Since $H\ge3s\ge2s+1$ and $n\ge H+s$, we have $0\le n-s-H\le n-1-3s$. Retain exactly $n-s-H$ triples in each shift and add their rows to the corresponding removal set. This leaves $H$ of the $n-s$ allowed old differences uncovered in each orientation for each shift.

To cover the remaining old pairs and all mixed pairs, fix an orientation. Form the bipartite graph whose left vertices
are the shifts, whose right vertices are the allowed old differences,
and whose edges record the uncovered differences for each shift.
Its left degrees are $H$ and its right degrees are at most $t\leq H$.
As in the proof of Theorem~\ref{thm:pair-determines}, color the edges properly with the $H$ new symbols of the remaining column. Every shift then uses each new symbol exactly once.

For an edge colored $h$ in the first--second orientation, with difference
$u$, include $(x,x+u,h)$ for every $x\in\mathbb Z_n$ in the removal
set of its shift. Do the same cyclically in the other orientations.
Within each shift, every previously uncovered old pair now receives one new symbol. For each shift and each new symbol $h$, proper coloring assigns $h$ to exactly one uncovered difference $u$ in that orientation. Since $x\mapsto x+u$ permutes $\mathbb Z_n$, each mixed pair involving $h$ occurs once in this set. No other orientation places a new symbol in that column. At the right vertices, proper coloring prevents the same $(u,h)$ from recurring in different shifts. Thus the removal sets are disjoint and each supported pair has $M-2s-t\ge n>0$ extensions left.
\end{proof}

\Needspace{6\baselineskip}
\begin{proof}[Sufficiency in Theorem~\ref{thm:symmetric-near}\textup{(i)}]\phantomsection\label{proof:sym-sufficiency}
It suffices to realize the symmetric profile with parameters $(M,d,d-k)$ for $M=d+s$ and $0\le s\le k$, since
the disjoint union in Proposition~\ref{prop:disjoint-union} preserves the symbol multiplicity $d(d-k)$ and pair multiplicity $d-k$. For $s=0$ use Proposition~\ref{prop:Cfamilies}(ii) with $\ell=d-k$.

For $s=k$ the target multiplicity is $M-2s$. When $M$ and $s$ have
opposite parity use Lemma~\ref{lem:cyclic-small-complements} with
$\beta=1$, and when both are even use $\beta=2$. The size bound holds since
$M\geq s^2+3s+1>6(s-1)$ and $M>2s$. If both are odd, $d$ is even. First use the lemma with $n=M-s=d$ and $\beta=1$, which is possible since $d\ge(s+1)^2>\max\{2s,3(s-1)\}$. Then adjoin $s$ new symbols in each column.
Forbid all pairs of new symbols. Include every triple with exactly
one new symbol and an allowed old pair. Each old pair gains $s$
extensions and each mixed pair has $n-s=M-2s$ extensions. Each old symbol now has $(n-s)+s=n$ neighbors in each other column, and each new symbol has all $n$ old neighbors.

Finally suppose $1\leq s<k$. Write $t=k-s$ and
$p=\lceil k/s\rceil\geq2$. If $s$ is odd and $M$ is even take the
smallest power of two strictly exceeding $p$ for $q$. Otherwise
take an odd prime $p<q<2p$ by Bertrand's postulate.
Set $H=sq$ and $n=M-H$. In either case $p<q\le2p$, so $t=k-s\le s(p-1)\le s(q-2)$. Since $sp\le k+s-1$ and $s\le k-1$,
\[
 H\leq2sp\leq 2(k+s-1),\;
 d\geq k^2+2k+1\geq4(k+s-1)\geq2H ,
\]
where $(k+1)^2-4(k+s-1)\ge(k-3)^2$. Thus $n\ge H+s$. If $s$ is odd, $q$ has the parity of $M$, making $n$ even. Take
$\beta=1$. Using $s\le k-1$ and $t=k-s$ gives
\[
 n\geq k^2+3-s\geq4(s-1)+2+t .
\]
If $s$ is even, take $\beta=1$ for odd $n$ and $\beta=2$ for even $n$.
Here $q\leq2p-1$ yields $H\leq 2k+s-2$, whence
\[
 n\geq k^2+3\geq8k-13\geq8(s-1)+2+t .
\]
The last two comparisons follow from $(k-4)^2\ge0$ and $s\le k-1$, respectively. All hypotheses of Lemma~\ref{lem:mixed-symmetric} hold.
Its multiplicity $M-2s-t$ is exactly $d-k$.
\end{proof}

\Needspace{9\baselineskip}
\subsection{The Exact Cutoff, Pair Multiplicities, and Latin Trades}\label{sec:sym-cutoff}

Part~(i) identifies the realizable sizes with the positive part of the semigroup generated by $d,d+1,\ldots,d+k$. Its largest missing integer is the classical Frobenius number for consecutive integers~\cite{Brauer1942}. We include the short calculation to show where the cutoff occurs.

\begin{proof}[Proof of Theorem~\ref{thm:symmetric-near}\textup{(ii)}]\phantomsection\label{proof:sym-cutoff}
Put $m_0=d\lceil(d-1)/k\rceil$. For $m\ge m_0$, write $m=hd+r$ with $0\le r<d$. Then $hk\ge d-1$, so every remainder satisfies the criterion in part~(i). At $m=m_0-1$ the remainder is $d-1$ and $hk=(\lceil(d-1)/k\rceil-1)k<d-1$. Thus $m_0$ is the least cutoff.
\end{proof}

\emph{Homogeneous Latin trades.}
An $(\ell,d,m)$-Latin trade~\cite{Bagheri2012,MarbachJi2015} consists of $\ell$ partial Latin squares of order $m$ on $[m]$ with the same occupied cells. In each square, every row and column has $d$ entries, no symbol repeats in a row or column, and each symbol occurs $d$ times. The entries of any occupied cell are distinct across the squares. For each fixed row, the set of symbols in that row is the same in all squares, and likewise for each fixed column.

Take the union of the triples $(x,y,z)$ obtained by recording the entry $z$ in cell $(x,y)$ of each square. The common cells, row symbol sets and column symbol sets give the same three pair supports in every square. Each supported pair occurs once per square, and the triples from different squares are distinct. Thus the union realizes
\[
 (m,m,m;md,md,md;md\ell).
\]
In particular, any obstruction to the symmetric profile applies to the trade.

Existing trade constructions already give (i) from (iii) in Theorem~\ref{thm:all-symmetric}. For order $d$, take $\ell$ distinct translates of the cyclic Latin square. For order $d+1\ne6$, use the idempotent trades in~\cite[Th.~16]{MarbachJi2015}. For $d+1=6$, any $\ell$ layers of the $(4,5,6)$-Latin trade in~\cite[p.~20]{MarbachJi2015} suffice. Placing the blocks on disjoint row, column and symbol sets adds their orders~\cite{Bagheri2012}. For $\ell=1$ one simply retains a single square. The component bound used to deduce (iii) from (ii) applies to every realizing support, whether or not it decomposes into a trade. We give a direct proof for supports below.

\begin{proof}[Proof of Theorem~\ref{thm:all-symmetric}]\phantomsection\label{proof:all-symmetric}
Statement (i) implies (ii). Since $d\ge4$, (ii) implies (iii) by Theorem~\ref{thm:symmetric-near}(i) with $k=1$. Assume (iii) and fix $1\le\ell<d$. By Proposition~\ref{prop:disjoint-union}, it suffices to realize sizes $d$ and $d+1$, since the symbol multiplicity $d\ell$ and the pair multiplicity $\ell$ agree across the blocks.
Proposition~\ref{prop:Cfamilies}(ii) supplies the block of size $d$.

Set $n=d+1\ge5$. We use the large-set theorem for idempotent quasigroups. Teirlinck and Lindner~\cite{Teirlinck} established the construction outside orders $6,14,62$, and Chang~\cite{Chang62,Chang} settled orders $62$ and $14$, respectively. See also~\cite{Gupta} for an application of these designs.
For $n\ne6$ there are $n-2$ Latin squares $L:[n]^2\to[n]$ with diagonal
entries $L(i,i)=i$ whose entries at each off-diagonal position are
pairwise distinct. Each square gives the rows $(x,y,L(x,y))$ with $x\ne y$. The Latin property gives each ordered pair once in every two-column projection of a full square. Omitting its diagonal removes exactly the pairs of equal symbols in each projection. The off-diagonal entries ensure that different squares give disjoint sets of rows. Choosing any $\ell$ squares gives multiplicity $\ell$ for each unequal pair, and $(n-1)\ell=d\ell$ occurrences of each symbol.
For $n=6$, use the following two idempotent Latin squares. Each line lists the six rows of one square, with one digit per entry.
\[
\begin{array}{cccccc}
053214&215430&432501&104352&521043&340125\\
035421&314502&142053&520314&253140&401235
\end{array}
\]
Each row and column of either square contains every symbol in $[6]$ once, and the two squares agree exactly on the diagonal. This covers $\ell=1,2$.
All ordered triples of distinct symbols give $\ell=4$. Removing the triples $(x,y,L(x,y))$ with $x\ne y$ for one of the two squares leaves $\ell=3$.

Thus (iii) implies (i). By the equivalence of (i) and (ii), the least cutoff for all multiplicities below $d$ is the cutoff for $\ell=d-1$. Theorem~\ref{thm:symmetric-near}(ii) with $k=1$ gives $d(d-1)$.
\end{proof}

For example, the support of all ordered triples of distinct symbols on $[6]$ in the preceding proof cannot be decomposed into a $(4,5,6)$-Latin trade. In each square the occupied cells would be exactly the off-diagonal cells, and row $i$ and column $i$ would both omit symbol $i$. Inserting $i$ in cell $(i,i)$ in every square would give a large set of idempotent Latin squares of order six, which does not exist~\cite[p.~20]{MarbachJi2015}.

\Needspace{11\baselineskip}
Bagheri Gh., Donovan, and Mahmoodian~\cite{Bagheri2012} obtained the positive cases for $(3,4,m)$-Latin trades and excluded $m=6,7$, leaving $m=11$ undecided. Marbach and Ji~\cite[Th.~44 and Conj.~45]{MarbachJi2015} retained this case as an exception to their existence theorem and conjectured nonexistence. The following result proves the degree-four part of their conjecture.

\begin{corollary}[Three-way $4$-homogeneous Latin trades]\label{cor:trade-four}
For an integer $m\ge4$, a $(3,4,m)$-Latin trade exists if and only if
\[
 m\in\langle4,5\rangle,\qquad\text{equivalently,}\qquad m\notin\{6,7,11\}.
\]
\end{corollary}
\begin{proof}
A trade would realize $(m,m,m;4m,4m,4m;12m)$. Theorem~\ref{thm:symmetric-near}(i) applies with $d=4$ and $k=1$. Writing $m=4h+r$ with $0\le r<4$, we must have $r\le h$. For $m\ge4$ this fails exactly at $6,7,11$. In particular, $11=2\cdot4+3$, so even the profile $(11,11,11;44,44,44;132)$ is unrealizable.

Conversely, on $\Z_4$ take the three full squares with entries $x+y+t$ for $t=0,1,2$. On $\Z_5$ fill only the cells $x\ne y$ and use the three entries
\[
 L_t(x,y)=(1-t)x+ty,\qquad t=2,3,4.
\]
Both coefficients are nonzero, so each full square is Latin. Since $L_t(i,i)=i$, deleting the diagonal leaves row $i$ and column $i$ with every symbol except $i$, and each symbol occurs four times. The entries at a fixed off-diagonal cell are distinct because $y-x\ne0$. These blocks give the two required trades. Taking disjoint blocks for any representation of $m$ as a sum of fours and fives completes the construction.
\end{proof}

\Needspace{10\baselineskip}
\subsection{Small Degrees and Maximum Pair Multiplicity}\label{sec:sym-boundary}

Theorem~\ref{thm:all-symmetric} concerns $d\ge4$ and $\ell<d$. The next proposition covers the remaining degrees and the endpoint $\ell=d$. Section~\ref{sec:small-general} uses both results to realize symmetric profiles in the proof of Theorem~\ref{thm:small-equal}.

\begin{proposition}[Small degrees and maximum pair multiplicity]\label{prop:smallD}
Let $m,d$ be integers with $m\ge d\ge1$. For $d\in\{2,3\}$, the symmetric profile with parameters $(m,d,\ell)$ is realizable for every integer $1\le\ell<d$.
For every $d\ge1$, the symmetric profile with parameters $(m,d,d)$ is realizable if and only if $d\mid m$.
\end{proposition}
\begin{proof}
For $\ell=1$, Proposition~\ref{prop:Cfamilies}(iii) applies for every $m\ge d$. For $d=3$ and $\ell=2$, every $m\ge3$ is a sum of copies of $3,4,5$. By Proposition~\ref{prop:disjoint-union}, it suffices to realize these three sizes. For sizes three and four use Proposition~\ref{prop:Cfamilies}(ii) and (iv), respectively. For size five, take all six permutations of $(-1,0,1)$ as difference triples modulo five. Each of the three differences occurs twice in each position, as required.

At $\ell=d$, the equalities in~\eqref{eq:all-CI} hold since $v_iN=m^2d^2=g_{ij}g_{ik}$ for all distinct $i,j,k$. Theorem~\ref{thm:blocks} gives $t=m/d$ in~\eqref{eq:block-parameters}. Thus realizability is equivalent to $d\mid m$, and every realizing support is a disjoint union of $m/d$ Cartesian products of three $d$-element sets.
\end{proof}

For any fixed $d\ge2$, arbitrarily large $m$ fail the divisibility condition of Proposition~\ref{prop:smallD}. Thus no cutoff covers all multiplicities through $d$. For example, every odd $m\ge3$ fails at $d=\ell=2$. Also, for each $m\ge3$ the choice $d=\ell=m-1$ gives an admissible profile with $d\nmid m$.

\Needspace{12\baselineskip}
\section{Classification for Small Equal Alphabets}\label{sec:small}

Of the $357$ admissible type~C profiles with $m\le9$ up to column permutation, the results of Sections~\ref{sec:general}, \ref{sec:equal} and~\ref{sec:dense-symmetric} exclude $78$ and realize $231$. We complete the proof of Theorem~\ref{thm:small-equal} by ruling out two more coverings and constructing the remaining $46$.

\subsection{Equal Alphabet Sizes and the Graph-Covering Criterion}\label{sec:small-cover}

Write $(m,a,b,c,K)$ for the parameters of the profile $(m,m,m;ma,mb,mc;mK)$ in~\eqref{eq:C}, with $1\le a\le b\le c\le m$. To enumerate the admissible profiles, take each such quadruple $(m,a,b,c)$ with $m\le9$ and, by~\eqref{eq:Cconditions}, let $K$ run through the positive multiples of $\lcm(a,b,c)$ up to $ab$. Table~\ref{tab:small-equal} gives the resulting counts and the classification by alphabet size.

We apply Theorem~\ref{thm:slices} with the first column indexing the slices. The pair support graph $G$ for columns $2,3$ is $c$-regular on two sets of $m$ vertices. The slice at a first symbol $x$ has $K$ edges. Its $a$ nonisolated second symbols have degree $K/a$, and its $b$ nonisolated third symbols have degree $K/b$. Each edge of $G$ must belong to exactly $K/c$ of the $m$ slices.

When $K=ab$, each slice is a complete bipartite graph $K_{a,b}$. Equivalently, a uniform random row of a realizing support satisfies $I(X_2;X_3\mid X_1)=0$. If also $b=c$, a second conditional independence holds and Theorem~\ref{thm:qua-parts} applies. Both exceptional profiles in Theorem~\ref{thm:small-equal}(iii) have $b<c$.

\begin{table}[!htb]
\centering
\caption{Numbers of profiles at each common alphabet size $m\le9$, up to column permutation.}
\label{tab:small-equal}
\small
\begin{tabular}{@{}rrrr@{}}
\hline
$m$ & Admissible & Realizable & Unrealizable\\ \hline
1&1&1&0\\
2&4&4&0\\
3&9&8&1\\
4&18&16&2\\
5&27&21&6\\
6&46&39&7\\
7&59&42&17\\
8&84&65&19\\
9&109&81&28\\ \hline
Total&357&277&80\\ \hline
\end{tabular}
\end{table}

\Needspace{10\baselineskip}
\subsection{Two Obstructions Under a Single Conditional Independence}\label{sec:equal-obstructions}

We first bound the number of edges in one slice for arbitrary $m$ and $K$.

\begin{lemma}[A bound from missing pairs]\label{lem:missing-pairs}
If a type~C profile with parameters $(m,a,b,c,K)$ is realizable, then
\begin{equation}\label{eq:missing-pair-bound}
 K\le ab-(m-c)\max\{a+b-m,0\}.
\end{equation}
In particular, if $K=ab$ and $c<m$, then $a+b\le m$.
\end{lemma}
\begin{proof}
Fix a slice and let $A$ and $B$ be its sets of nonisolated second and third symbols, respectively. The bipartite complement of $G$ is $(m-c)$-regular. Of its $a(m-c)$ edges incident with $A$, at most $(m-b)(m-c)$ end outside $B$. Thus at least $(m-c)\max\{a+b-m,0\}$ pairs in $A\times B$ are absent from $G$. All $K$ edges of the slice must lie among the remaining pairs.
\end{proof}

For $a=b=c=d$ and $K=d\ell$, \eqref{eq:missing-pair-bound} gives $(m-d)(2d-m)\le d(d-\ell)$ when $m<2d$. For $m\ge2d$ this last inequality is automatic. We thus recover Lemma~\ref{lem:sym-slice}.

For $(9,4,6,8,24)$, each slice would be a $K_{4,6}$, which is impossible since $4+6>9$. For $(8,3,4,6,12)$, the bound allows a $K_{3,4}$. We now use the fact that every edge must be covered exactly twice.

\Needspace{7\baselineskip}
\begin{proposition}[A parity obstruction]\label{prop:binary-eight}
The type~C profile with parameters $(8,3,4,6,12)$ is unrealizable.
\end{proposition}
\begin{proof}
Suppose a realizing support exists. For each first symbol $x$, let $v_x\in\mathbb F_2^8$ be the indicator vector of its four third neighbors. Each second symbol $y$ has three first neighbors. Since each slice is a $K_{3,4}$, coordinate $z$ of the sum of the three corresponding vectors counts the extensions of $(y,z)$ modulo two. There are zero or two extensions, so the sum vanishes. The three vectors are distinct since none is zero.

Call a set of three nonzero vectors in $\mathbb F_2^8$ with sum zero a \emph{line}. Two vectors determine the third, so distinct lines meet in at most one vector. The eight second symbols give eight lines counted with repetitions. Each vector occurs a multiple of three times since each $x$ has three second neighbors.

Remove identical lines in groups of three. The remaining $r\in\{2,5,8\}$ lines still cover each of their $n$ distinct vectors a positive multiple of three times, so $n\le r$. Each vector lies on at least two distinct lines since no line occurs three times. These lines pair off other vectors, so at most $\lfloor(n-1)/2\rfloor$ pass through a given vector. Hence $n\ge5$.

If $n\le6$, each vector lies on exactly two distinct lines. Its total multiplicity is at most four and divisible by three, so it equals three. Thus $3n=3r$ and $n=r=5$. Each vector lies on exactly one doubled line, but triples cannot partition five vectors.

If $n=7$, then $r=8$. Of the $24$ incidences, six belong to one vector $u$ and three to each of the others. At most three distinct lines pass through $u$, so all three must be doubled. They partition the other six vectors into pairs, each with sum $u$. The six vectors thus sum to $3u=u\ne0$, although the two remaining lines partition them into triples of sum zero.

If $n=8$, every vector occurs three times. Summing the lines with multiplicity shows that the eight vectors sum to zero. The doubled lines are disjoint, and $3\nmid8$, so some vector $u$ lies on no doubled line. Its three lines pair six other vectors, each pair summing to $u$. These six vectors together with $u$ sum to $u+3u=0$. The eighth vector would therefore be zero, a contradiction.
\end{proof}

\Needspace{8\baselineskip}
\subsection{Exclusion of Unrealizable Profiles}\label{sec:small-exclude}

\emph{Two conditional independences.}
If $b=c$ and $K=ab$, then $mN=g_{12}g_{13}=g_{12}g_{23}$. In Corollary~\ref{cor:two-CI-gcd}, $d_{12}=m$ and $w=b$. If $\gcd(m,b)<a$, then $a\ge2$ and
\[
 \min\{b,m-b\}\le\lfloor m/2\rfloor\le4\le2a.
\]
The necessary condition in that corollary fails. This excludes the $70$ profiles in part~(i).

\emph{Symmetric profiles.}
For $a=b=c=d\ge4$ and $K=d(d-1)$, the pair multiplicity is $d-1$. Theorem~\ref{thm:symmetric-near}(i) with $k=1$ requires $m\bmod d\le\lfloor m/d\rfloor$. The eight profiles in part~(ii) violate this inequality.

\emph{One conditional independence.}
Proposition~\ref{prop:binary-eight} excludes $(8,3,4,6,12)$, and Lemma~\ref{lem:missing-pairs} excludes $(9,4,6,8,24)$. These are the two profiles in part~(iii).

The first two classes have $b=c$, and only the first has $K=ab$. The third has $b<c$. The classes are therefore disjoint and exclude $80$ profiles in total.

\Needspace{8\baselineskip}
\subsection{Realizations From the General Constructions}\label{sec:small-general}

Consider the $277$ profiles left after the exclusions in Section~\ref{sec:small-exclude}. We count each profile only at the first construction that applies, in the order below.

\emph{Small values of $a$.}
For $a=1$, Proposition~\ref{prop:Cfamilies}(i) gives the support in~\eqref{eq:Cdeterministic}. For $a=2$, apply Corollary~\ref{cor:equal-a2}. In the case $b=c$ and $K=2b$, we have $\gcd(m,b)\ge2$ after the exclusions, so the equal-part construction in Section~\ref{sec:qua-boundary} applies. These two steps realize $45$ and $49$ profiles, respectively.

\emph{Complete pair supports and pairs that determine the row.}
When $b=c=m$, both pair supports involving column~$3$ are complete. When $b=c=K$, each of these pairs determines the row. Theorems~\ref{thm:two-complete} and~\ref{thm:pair-determines} give $74$ and $25$ further realizations, respectively.

\Needspace{7\baselineskip}
\emph{Partitions and the arithmetic construction.}
When $b=c$ and $K=ab$, we have $g=\gcd(m,b)\ge a$. The partition of $b$ into $b/g$ parts of size $g$ from Section~\ref{sec:qua-boundary} gives five more realizations by Theorem~\ref{thm:qua-parts}.

Theorem~\ref{thm:equal-arithmetic} realizes seven more profiles. For each of them, $\lcm(a,b,c)$ divides both $m$ and $\gcd(ab,ac,bc)$, and $K\le\gcd(ab,ac,bc)$.

\emph{Symmetric profiles.}
Write $a=b=c=d$ and $K=d\ell$. For $d\ge4$, write $m=hd+r$ with $0\le r<d$. When $r\le h$, the equality $m=(h-r)d+r(d+1)$ allows us to apply Theorem~\ref{thm:all-symmetric} for every $\ell<d$. Proposition~\ref{prop:smallD} covers $\ell<d$ for $d\in\{2,3\}$ and $\ell=d$ for every $d$ dividing $m$. This step gives $26$ further realizations, bringing the total to $231$.

\Needspace{9\baselineskip}
\subsection{Additional Constructions for the Remaining Profiles}\label{sec:small-extra}

The remaining $46$ profiles consist of two symmetric profiles with $d=4$ and $\ell=2$, the $42$ profiles in Table~\ref{tab:extra-seeds}, and the two profiles in Propositions~\ref{prop:six-cycles} and~\ref{prop:grid-nine} below.

\emph{A common set of offsets for two symmetric profiles.}
At $m\in\{6,7\}$ and $d=4$, Theorem~\ref{thm:symmetric-near}(i) excludes $\ell=3$. Both sizes admit $\ell=2$. To see this, take
\[
 D=\{(0,1),(0,2),(1,0),(1,3),(2,0),(2,3),(3,1),(3,2)\}
\]
in~\eqref{eq:Cseed}. Both $u$ and $v$ take the values $0,1,2,3$ twice, and $v-u$ takes the four distinct residues $\pm1,\pm2$ twice. These offsets work for every $m\ge5$.

\emph{Offsets for the profiles in Table~\ref{tab:extra-seeds}.}
For each row, take the offsets $(u,v)$ for which bit $v$ of $r_u$ is one. In~\eqref{eq:Cseed}, use the group specified in the caption. The matching argument of Section~\ref{sec:equal-direct} uses only translation and therefore applies also to the additive group of $\mathbb F_3^2$.

To verify a row, list $u$, $v$ and $v-u$ in three separate columns. For example, the first row gives all combinations of $u\in\{0,2,4\}$ and $v\in[4]$, with frequencies $4,3,2$ on $3,4,6$ residues, respectively. In each of the $42$ rows the three columns take $a,b,c$ distinct values with respective frequencies $K/a,K/b,K/c$, as required by Section~\ref{sec:equal-direct}.

\begin{table}[!htbp]
\centering
\caption{Offsets for equal alphabet sizes. For $u,v\in[m]$, bit $v$ of $r_u$ is one exactly when $(u,v)$ is an offset, counting from bit zero at the least significant end. Use $\mathbb Z_m$ except at $(m,a,b,c,K)=(9,6,6,6,24)$, where $i+3j$ denotes $(i,j)\in\mathbb F_3^2$ for $i,j\in[3]$.}
\label{tab:extra-seeds}
\footnotesize
\setlength{\tabcolsep}{11pt}
\begin{tabular}{@{}rcl@{}}
\hline
$m$ & $(a,b,c,K)$ & $(r_0,\ldots,r_{m-1})$\\ \hline
$6$ & $(3,4,6,12)$ & $(15,0,15,0,15,0)$\\
$6$ & $(4,4,6,12)$ & $(49,0,56,41,0,25)$\\
$7$ & $(3,3,6,6)$ & $(33,48,0,0,0,17,0)$\\
$7$ & $(3,4,6,12)$ & $(83,0,0,0,83,83,0)$\\
$7$ & $(3,6,6,12)$ & $(57,46,0,0,0,0,23)$\\
$7$ & $(4,4,6,12)$ & $(11,42,41,35,0,0,0)$\\
$7$ & $(4,6,6,12)$ & $(41,28,81,0,0,100,0)$\\
$7$ & $(5,5,5,10)$ & $(3,12,20,0,9,18,0)$\\
$7$ & $(5,5,5,15)$ & $(19,67,73,0,26,88,0)$\\
$8$ & $(3,3,6,6)$ & $(129,132,0,0,0,0,5,0)$\\
$8$ & $(3,6,6,12)$ & $(57,0,0,0,0,116,0,77)$\\
$8$ & $(4,4,6,12)$ & $(69,0,0,0,133,193,196,0)$\\
$8$ & $(4,6,6,12)$ & $(67,0,0,21,0,0,98,52)$\\
$8$ & $(4,6,8,24)$ & $(123,0,123,0,123,0,123,0)$\\
$8$ & $(5,5,5,10)$ & $(33,0,0,96,0,132,192,5)$\\
$8$ & $(5,5,5,15)$ & $(41,0,37,0,28,21,56,0)$\\
$8$ & $(6,6,6,12)$ & $(3,0,0,24,6,17,40,36)$\\
$8$ & $(6,6,6,18)$ & $(131,25,0,152,208,67,0,74)$\\
$8$ & $(6,6,6,24)$ & $(29,0,29,216,197,201,212,0)$\\
$8$ & $(6,6,8,24)$ & $(23,51,57,0,46,60,15,0)$\\
$9$ & $(3,3,6,6)$ & $(3,0,0,0,0,5,0,0,6)$\\
$9$ & $(3,4,6,12)$ & $(27,0,0,27,0,0,27,0,0)$\\
$9$ & $(3,6,6,12)$ & $(77,393,0,0,0,0,0,0,452)$\\
$9$ & $(3,6,9,18)$ & $(219,0,0,0,219,0,0,0,219)$\\
$9$ & $(4,4,6,12)$ & $(69,133,0,0,0,193,0,196,0)$\\
$9$ & $(4,4,8,8)$ & $(9,0,0,5,0,136,132,0,0)$\\
$9$ & $(4,6,6,12)$ & $(137,0,0,0,0,304,0,296,145)$\\
$9$ & $(4,8,8,16)$ & $(353,308,0,27,0,0,0,78,0)$\\
$9$ & $(4,8,8,24)$ & $(335,0,0,318,0,0,0,123,373)$\\
$9$ & $(5,5,5,10)$ & $(65,160,192,40,0,0,0,9,0)$\\
$9$ & $(5,5,5,15)$ & $(193,0,193,0,0,13,76,140,0)$\\
$9$ & $(6,6,6,12)$ & $(65,260,0,34,66,33,0,260,0)$\\
$9$ & $(6,6,6,18)$ & $(131,385,388,22,0,22,0,0,273)$\\
$9$ & $(6,6,6,24)$ & $(393,418,424,139,0,291,43,0,0)$\\
$9$ & $(6,6,8,24)$ & $(267,0,269,278,0,23,27,0,284)$\\
$9$ & $(6,6,9,18)$ & $(137,0,0,352,321,73,168,0,416)$\\
$9$ & $(6,6,9,36)$ & $(287,0,287,287,0,287,287,0,287)$\\
$9$ & $(6,8,8,24)$ & $(401,393,0,120,116,325,0,0,172)$\\
$9$ & $(7,7,7,14)$ & $(65,12,3,160,6,96,0,0,136)$\\
$9$ & $(7,7,7,21)$ & $(259,0,261,274,0,28,137,138,148)$\\
$9$ & $(7,7,7,28)$ & $(135,0,166,306,53,402,305,0,389)$\\
$9$ & $(7,7,7,35)$ & $(421,227,453,167,327,0,358,0,482)$\\
\hline
\end{tabular}
\end{table}

\Needspace{9\baselineskip}
\begin{proposition}[A decomposition of $K_{6,6}$ into $6$-cycles]\label{prop:six-cycles}
The type~C profile with parameters $(6,3,3,6,6)$ is realizable. No realization is invariant under the simultaneous cyclic shift.
\end{proposition}
\begin{proof}
Theorem~\ref{thm:slices} requires a partition of the edges of $K_{6,6}$ into six slices, each $2$-regular on three nonisolated vertices on each side. Each slice is therefore a cycle of length six. In the following decomposition the row indexed by $x$ gives the edges of its slice, with $yz$ denoting the pair $(y,z)$.
\[
\begin{array}{c|cccccc}
0&00&05&10&12&22&25\\
1&20&23&30&34&43&44\\
2&11&13&40&41&50&53\\
3&21&24&31&35&54&55\\
4&01&03&32&33&51&52\\
5&02&04&14&15&42&45
\end{array}
\]
Every pair $yz$ occurs once. In each row three second symbols and three third symbols each occur twice. Thus the six slices give the required covering.

An invariant support would give a set $D$ of six offsets over $\Z_6$ by Theorem~\ref{thm:cyclic} and~\eqref{eq:Cseed}. Each of $u$ and $v$ would take three values twice, so $\sum_{(u,v)\in D}(v-u)$ would be even modulo six. Yet the six differences must run through all residues once, with sum $0+1+\cdots+5\equiv3\pmod6$.
\end{proof}

\Needspace{10\baselineskip}
\begin{proposition}[A grid covering]\label{prop:grid-nine}
The type~C profile with parameters $(9,4,4,8,16)$ is realizable.
\end{proposition}
\begin{proof}
Use the grid $[3]^2$ for each alphabet. Take $(x,y,z)$ when $x,y$ agree in exactly one coordinate and $x,z$ agree in neither. Each $x$ gives four choices each for $y$ and $z$, hence a $K_{4,4}$.

If $y=z$, no $x$ works. If distinct $y,z$ share a row or column, the perpendicular line through $y$ supplies two choices of $x$. Otherwise, the row and column through $y$ each supply one. Thus the nine slices cover each edge of $K_{9,9}$ minus the diagonal perfect matching twice, as required by Theorem~\ref{thm:slices}.
\end{proof}

Up to relabeling, $(9,4,6,8,24)$ requires the same graph. The count in Lemma~\ref{lem:missing-pairs} shows that it contains no $K_{4,6}$, even though Proposition~\ref{prop:grid-nine} gives a twofold covering by copies of $K_{4,4}$.

\Needspace{10\baselineskip}
\subsection{Completion of the Proof of Theorem~\ref{thm:small-equal}}\label{sec:small-equal}

\begin{proof}[Proof of Theorem~\ref{thm:small-equal}]\phantomsection\label{proof:small-equal}
By Section~\ref{sec:small-exclude}, the $70+8+2=80$ profiles in parts~(i)--(iii) are unrealizable. For the converse, enumerate the admissible tuples as in Section~\ref{sec:small-cover}, discard these three classes, and apply the constructions in the order of Table~\ref{tab:small-methods}. Section~\ref{sec:small-general} realizes $45+49+74+25+5+7+26=231$ profiles.

Of the $46$ tuples left, two use the same eight offsets in Section~\ref{sec:small-extra} and $42$ occur in Table~\ref{tab:extra-seeds}. The last two are $(6,3,3,6,6)$ and $(9,4,4,8,16)$, realized by Propositions~\ref{prop:six-cycles} and~\ref{prop:grid-nine}, respectively. This accounts for all $80+231+46=357$ admissible profiles up to column permutation.
\end{proof}

The supplementary program \texttt{small\_paper.py} verifies one support for each of the $277$ realizable profiles by checking all seven nonempty projections (Table~\ref{tab:verification}).

\begin{table}[!htbp]
\centering
\caption{Classification by proof method for $m\le9$, up to column permutation. Each realizable profile is counted at the first applicable construction.}
\label{tab:small-methods}
\small
\renewcommand{\arraystretch}{1.17}
\setlength{\tabcolsep}{6pt}
\begin{tabular*}{.97\linewidth}{@{\extracolsep{\fill}}llr@{}}
\toprule
Condition or construction & Result used & Profiles\\
\midrule
\multicolumn{3}{@{}l}{\emph{Exclusions}}\\
$b=c$, $K=ab$, $\gcd(m,b)<a$ & Corollary~\ref{cor:two-CI-gcd} & 70\\
$d\ge4$, $\ell=d-1$, $m\bmod d>\lfloor m/d\rfloor$ & Theorem~\ref{thm:symmetric-near}(i) & 8\\
$(8,3,4,6,12)$ & Proposition~\ref{prop:binary-eight} & 1\\
$(9,4,6,8,24)$ & Lemma~\ref{lem:missing-pairs} & 1\\
\multicolumn{2}{@{}l}{\textbf{Unrealizable profiles}} & \textbf{80}\\
\midrule
\multicolumn{3}{@{}l}{\emph{General constructions}}\\
$a=1$ & Proposition~\ref{prop:Cfamilies}(i) & 45\\
$a=2$ & Corollary~\ref{cor:equal-a2} and Theorem~\ref{thm:qua-parts} & 49\\
$b=c=m$ & Theorem~\ref{thm:two-complete} & 74\\
$b=c=K$ & Theorem~\ref{thm:pair-determines} & 25\\
$b=c$, $K=ab$ & Theorem~\ref{thm:qua-parts} & 5\\
Arithmetic construction & Theorem~\ref{thm:equal-arithmetic} & 7\\
Symmetric profiles & Theorem~\ref{thm:all-symmetric} and Proposition~\ref{prop:smallD} & 26\\
\multicolumn{2}{@{}l}{Subtotal} & 231\\
\midrule
\multicolumn{3}{@{}l}{\emph{Additional constructions}}\\
$d=4$, $\ell=2$, $m\in\{6,7\}$ & Offsets in Section~\ref{sec:small-extra} & 2\\
Offsets over $\mathbb Z_m$ or $\mathbb F_3^2$ & Table~\ref{tab:extra-seeds} & 42\\
$(6,3,3,6,6)$ & Proposition~\ref{prop:six-cycles} & 1\\
$(9,4,4,8,16)$ & Proposition~\ref{prop:grid-nine} & 1\\
\multicolumn{2}{@{}l}{Subtotal} & 46\\
\multicolumn{2}{@{}l}{\textbf{Realizable profiles}} & \textbf{277}\\
\midrule
\multicolumn{2}{@{}l}{\textbf{All admissible profiles}} & \textbf{357}\\
\bottomrule
\end{tabular*}
\end{table}

\Needspace{12\baselineskip}
\section{Entropy Functions and Faces of the Polymatroidal Region}\label{sec:geometry}

For an admissible three-column profile $g$, the elementary conditions~\eqref{eq:divisibility}--\eqref{eq:conditional} place $h=\log g$ in $\Gamma_3$. We use the divisibility conditions in Section~\ref{sec:entropic-proof} to prove that $h$ is an entropy function (Theorem~\ref{thm:entropic}). Realizability further requires the graph covering of Theorem~\ref{thm:slices}. The elemental inequalities that hold with equality determine the smallest face containing $h$ and restrict the covering. In Sections~\ref{sec:geo-B} and~\ref{sec:geo-C}, we apply the results of Sections~\ref{sec:B} and~\ref{sec:C} to compare profiles on the same face that differ in realizability.

\subsection{Entropy Functions and Faces for Two Columns}\label{sec:geo-two}

For each nonempty $A\subseteq N_n$, let $\ra_A:2^{N_n}\to\{0,1\}$ be the rank function of the rank-one matroid with nonloops $A$, so $\ra_A(S)=\one_{\{S\cap A\ne\emptyset\}}$ for $S\subseteq N_n$. For $n=2$ and $h=\log g$ the decomposition is
\[
 h=\log\frac{g_{12}}{v_2}\,\ra_1+
   \log\frac{g_{12}}{v_1}\,\ra_2+
   \log\frac{v_1v_2}{g_{12}}\,\ra_{12}.
\]
For a uniform random row $(X_1,X_2)$ the coefficients are $H(X_1\mid X_2)$, $H(X_2\mid X_1)$ and $I(X_1;X_2)$, respectively. The three linearly independent rank functions generate the simplicial cone $\Gamma_2$. The dimension of the smallest face containing $h$ is therefore the number of positive coefficients.

Suppose $v_1,v_2>1$. The smallest face has dimension two when $g_{12}=v_1v_2$, or when $g_{12}=\max(v_1,v_2)$ and $v_1\ne v_2$. It is a ray when $g_{12}=v_1=v_2$. In all other cases with $v_1,v_2>1$, $h$ is an interior point. If only column $i$ has more than one symbol, $h=(\log v_i)\ra_i$. If both alphabets are singletons, $h=0$. Theorem~\ref{thm:two-columns} gives the realizable levels in each case.

\Needspace{12\baselineskip}
\subsection{Elemental Inequalities and the Graph-Covering Criterion}\label{sec:geo-slices}

Use the coordinate order $1,2,3,12,13,23,123$. For $h\in\mathbb R^7$ and distinct $i,j,k\in N_3$, the first equality for each of $U_i,P_{ij},C_{ij}$ below defines a linear form in $h$. The logarithmic expressions apply when $h=\log g$ for a profile with levels $v_i,g_{ij},N$.
\begin{align}
 U_i&=h(123)-h(jk)=\log(N/g_{jk}),\label{eq:geometry-U}\\
 P_{ij}&=h(i)+h(j)-h(ij)=\log(v_iv_j/g_{ij}),\label{eq:geometry-P}\\
 C_{ij}&=h(ik)+h(jk)-h(k)-h(123)\notag\\
       &=\log(g_{ik}g_{jk}/(v_kN)).\label{eq:geometry-C}
\end{align}
We have $P_{ij}=P_{ji}$ and $C_{ij}=C_{ji}$, so there are nine forms. Their nonnegativity gives the nine elemental Shannon inequalities defining $\Gamma_3$. If $h$ is the entropy function of $(X_1,X_2,X_3)$, then $U_i$, $P_{ij}$ and $C_{ij}$ equal $H(X_i\mid X_j,X_k)$, $I(X_i;X_j)$ and $I(X_i;X_j\mid X_k)$, respectively.

For a realizing support, apply Theorem~\ref{thm:slices} with column $k$ indexing the slices. The equality $U_k=0$ means that every supported pair in columns $i,j$ occurs in exactly one slice. The equality $P_{ij}=0$ means that the pair support graph on columns $i,j$ is complete bipartite. Finally, $C_{ij}=0$ means that every slice contains all pairs of its nonisolated vertices on opposite sides. Indeed, the number $N/v_k$ of edges in the slice then equals the product $(g_{ik}/v_k)(g_{jk}/v_k)$ of the numbers of nonisolated vertices on its two sides.

For example, take column~$3$ as the slice index. If $U_1=U_2=0$, the two nonzero slice degrees are both one, so each slice is a matching. If $C_{23}=C_{13}=0$, the degree of each nonisolated vertex in a slice equals its degree in the union. Hence every slice containing an edge contains its entire connected component, as in Theorem~\ref{thm:two-CI}.

\Needspace{14\baselineskip}
\begin{proposition}[The smallest face containing a polymatroid]\label{prop:smallest-face}
For any $h\in\Gamma_3$, let $A_0\in\mathbb R^{s\times7}$ have as rows the coefficient vectors of the $s$ elemental forms vanishing at $h$, in the coordinate order $1,2,3,12,13,23,123$. If $s=0$, take $\ker A_0=\mathbb R^7$. The smallest face of $\Gamma_3$ containing $h$ is
\[
 F(h)=\Gamma_3\cap\ker A_0,\qquad
 \dim F(h)=7-\operatorname{rank}A_0.
\]
\end{proposition}
\begin{proof}
The set $\Gamma_3\cap\ker A_0$ is a face containing $h$, since it is obtained by imposing equality in valid inequalities. The finitely many remaining forms are strictly positive at $h$. By continuity, a neighborhood of $h$ in $\ker A_0$ therefore lies in this face.

For any other point $x$ of this face, $h+\epsilon(h-x)$ belongs to that neighborhood for sufficiently small $\epsilon>0$. Since $h$ lies strictly between $x$ and $h+\epsilon(h-x)$, every face containing $h$ must contain $x$. This proves minimality. The neighborhood also shows that the face spans $\ker A_0$, so rank--nullity gives its dimension. The argument includes $s=0$ and $\ker A_0=\{0\}$.
\end{proof}

Table~\ref{tab:face-covers} applies Proposition~\ref{prop:smallest-face} to the families in Sections~\ref{sec:two-complete}--\ref{sec:all-CI}. The indicated equalities define the face in each row. Further equalities may place a particular profile on a smaller face. For the profile $(9,9,6;54,54,54;216)$ in~\eqref{eq:216-profile}, only $P_{13}$ and $P_{23}$ vanish, so the smallest face has dimension five.

\begin{table}[!htbp]
\centering\small
\caption{Faces of $\Gamma_3$ and the coverings of Theorem~\ref{thm:slices}. Column $3$ indexes the slices. The graph $G$ is the pair support graph for columns $1,2$.}\label{tab:face-covers}
\renewcommand{\arraystretch}{1.14}
\setlength{\tabcolsep}{4pt}
\begin{tabular*}{\linewidth}{@{\extracolsep{\fill}}lcll@{}}
\toprule
Defining equalities & Dimension & Property of a realizing support & Section\\
\midrule
$P_{13}=P_{23}=0$ & 5 & Each slice has no isolated vertices. & \ref{sec:two-complete}\\
$P_{12}=P_{13}=P_{23}=0$ & 4 & All three pair support graphs are complete bipartite. & \ref{sec:two-complete}\\
$U_1=U_2=0$ & 5 & Each slice is a matching. & \ref{sec:pair-determines}\\
$U_1=U_2=U_3=0$ & 4 & The matchings partition the edges of $G$. & \ref{sec:pair-determines}\\
$C_{23}=C_{13}=0$ & 5 & Each slice is a union of components of $G$. & \ref{sec:two-CI}\\
$C_{12}=C_{13}=C_{23}=0$ & 4 & Each slice uses one complete bipartite component. & \ref{sec:all-CI}\\
\bottomrule
\end{tabular*}
\end{table}

\Needspace{11\baselineskip}
\subsection{Extreme Rays and Faces of the Polymatroidal Region of Degree Three}\label{sec:geo-rays}

Let $\mathbf u:2^{N_3}\to\{0,1,2\}$ be the rank function of the uniform matroid $U_{2,3}$, given by $\mathbf u(S)=\min(2,|S|)$. We use the extreme-ray description of $\Gamma_3$~\cite{ChenYeung2012} to separate two cases of the entropy construction. For any $h\in\Gamma_3$, define
\[
 \tau=h(1)+h(2)+h(3)-h(12)-h(13)-h(23)+h(123).
\]
Then $P_{ij}-C_{ij}=\tau$ for every pair $i,j$. For an entropy function $\tau$ is the interaction information. In particular, for $h=\log g$ we have
\[
\tau=\log\frac{v_1v_2v_3N}{g_{12}g_{13}g_{23}}.
\]
Direct substitution gives the two decompositions
\begin{align}
 h&=\sum_i U_i\ra_i+\sum_{i<j} C_{ij}\ra_{ij}+\tau\ra_{123},\label{eq:geo-rank-one}\\
 h&=\sum_i U_i\ra_i+\sum_{i<j} P_{ij}\ra_{ij}-\tau\mathbf u.\label{eq:geo-rank-two}
\end{align}
The second follows from the first by using $\ra_{12}+\ra_{13}+\ra_{23}=\ra_{123}+\mathbf u$. For $\tau\ge0$ all coefficients in~\eqref{eq:geo-rank-one} are nonnegative, and for $\tau\le0$ the same holds in~\eqref{eq:geo-rank-two}.

Thus the seven functions $\ra_A$ and the function $\mathbf u$ generate $\Gamma_3$. At each of these eight vectors the vanishing elemental forms have rank six, so each spans an extreme ray by Proposition~\ref{prop:smallest-face}. Assigning the same fair bit to every column in $A$ and a constant to each remaining column gives entropy function $\ra_A$. Two independent fair bits and their sum modulo two give $\mathbf u$. Since the almost entropic region is a convex cone contained in $\Gamma_3$, these realizations give $\overline{\Gamma_3^*}=\Gamma_3$. To prove Theorem~\ref{thm:entropic}, we will need to attain the specified entropies exactly.

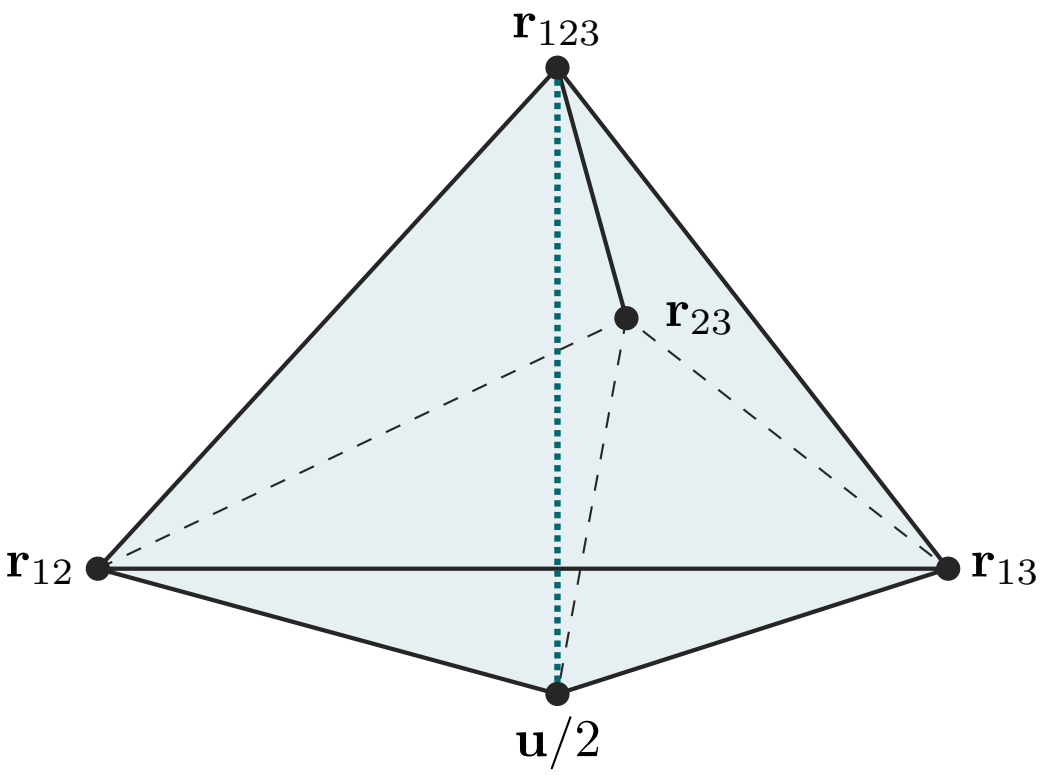
\begin{figure}[!htb]
\centering
\begin{tikzpicture}[font=\small,scale=1.52]
\coordinate (A) at (-1.85,-.24);
\coordinate (B) at (1.85,-.24);
\coordinate (C) at (.45,.85);
\coordinate (D) at (.15,1.94);
\coordinate (E) at (.15,-.785);
\fill[pale] (A)--(D)--(B)--(E)--cycle;
\draw[ink,thick] (A)--(B)--(D)--(A)--(E)--(B);
\draw[ink,thick] (D)--(C);
\draw[ink,dashed] (A)--(C)--(B) (C)--(E);
\draw[tealfig,very thick,densely dotted] (D)--(E);
\foreach \p in {A,B,C,D,E}{\fill[ink] (\p) circle (1.5pt);}
\node[left] at (A) {$\ra_{12}$};
\node[right] at (B) {$\ra_{13}$};
\node[right=3pt] at (C) {$\ra_{23}$};
\node[above] at (D) {$\ra_{123}$};
\node[below] at (E) {$\mathbf u/2$};
\end{tikzpicture}
\caption{The triangular bipyramid obtained by intersecting the tight face of $\Gamma_3$ with $h(123)=1$. The dotted segment joins $\ra_{123}$ and $\mathbf u/2$. All points strictly between these endpoints lie in the relative interior of the bipyramid.}
\label{fig:tight}
\end{figure}

\Needspace{7\baselineskip}
The \emph{tight face}, defined by $U_1=U_2=U_3=0$, is generated by $\ra_{12},\ra_{13},\ra_{23},\ra_{123}$ and $\mathbf u$. Its section by $h(123)=1$ is the triangular bipyramid in Fig.~\ref{fig:tight}. For the Latin rectangle in~\eqref{eq:truncated-Latin} with $2\le s<m$,
\[
 h=\log(m/s)\ra_{23}+\log s\,\mathbf u.
\]
The two coefficients are positive. The normalized vector therefore lies in the relative interior of the edge joining $\ra_{23}$ and $\mathbf u/2$, and $\dim F(h)=2$.

For complete pair supports, the equalities $P_{12}=P_{13}=P_{23}=0$ define the four-dimensional face generated by $\ra_1,\ra_2,\ra_3,\mathbf u$. A type~A profile has $h=\sum_i(\log v_i)\ra_i$ by Proposition~\ref{prop:minimal}. Hence $h$ is modular and $\dim F(h)=|\{i:v_i>1\}|$.

The equalities $C_{23}=C_{13}=0$ in Theorem~\ref{thm:two-CI} define the five-dimensional face generated by $\ra_1,\ra_2,\ra_3,\ra_{12},\ra_{123}$. Imposing $C_{12}=0$ removes $\ra_{12}$ and gives the four-dimensional face corresponding to Theorem~\ref{thm:blocks}. On this face the block structure determines which entropy functions are quasi-uniform.

\Needspace{10\baselineskip}
\begin{corollary}[Three conditional independences]\label{cor:geo-blocks}
Let $h\in\Gamma_3$ satisfy $C_{12}=C_{13}=C_{23}=0$. Then $h$ is a quasi-uniform entropy function if and only if there exist positive integers $t,r_1,r_2,r_3$ such that
\[
 h=(\log t)\ra_{123}+\sum_{i=1}^3(\log r_i)\ra_i.
\]
\end{corollary}
\begin{proof}
By Theorem~\ref{thm:blocks}, any realizing support consists of $t$ disjoint Cartesian products with $r_i$ symbols in column $i$ of each product. The blocks use disjoint symbol sets in every column, so for each nonempty $A\subseteq N_3$ the level is $t\prod_{i\in A}r_i$. Taking logarithms gives the formula. Conversely, take independent random variables $T,R_1,R_2,R_3$ uniform on sets of sizes $t,r_1,r_2,r_3$, respectively. Then $X_i=(T,R_i)$ gives a quasi-uniform random vector with entropy function $h$.
\end{proof}

In the opening example, $h=\log(3/2)\ra_{123}+\sum_i\ra_i$. The common Bernoulli variable contributes $\log(3/2)$ bits and the private fair bits contribute one bit each. Since the four generators are linearly independent, Corollary~\ref{cor:geo-blocks} would require $t=3/2$. This explains the failure of quasi-uniform realizability for $(3,3,3;6,6,6;12)$.

\Needspace{30\baselineskip}
\subsection{Entropicity of Admissible Three-Column Profiles}\label{sec:entropic-proof}

When $\tau\ge0$, we construct random variables directly from~\eqref{eq:geo-rank-one}. For $\tau<0$, the coefficient of $\mathbf u$ in~\eqref{eq:geo-rank-two} need not be the logarithm of an integer. In this case we use~\eqref{eq:divisibility} to choose a cyclic group and vary a probability distribution on that group.

\begin{proof}[Proof of Theorem~\ref{thm:entropic}]\phantomsection\label{proof:entropic}
Let $g\in\Theta_3$ and put $h=\log g$. We use the following operation on a triple $(X_1,X_2,X_3)$. For $u\ge0$, choose a finite-valued random variable $T$ of entropy $u$ independent of the triple. We may take $\lfloor u\rfloor$ independent fair bits and an independent Bernoulli variable of entropy $u-\lfloor u\rfloor$, by continuity of binary entropy. For a nonempty $A\subseteq N_3$, append the same $T$ to each $X_i$ with $i\in A$. A subvector indexed by $B$ then contains $T$ exactly when $A\cap B\ne\emptyset$, and repeated copies contribute no additional entropy. This adds $u\ra_A$ to the entropy function.

\emph{Nonnegative interaction information.}
If $\tau\ge0$, start with three constants and apply this construction to each term of~\eqref{eq:geo-rank-one}, using independent variables for distinct terms. This gives $h$.

\emph{Negative interaction information.}
Suppose $\tau<0$ and permute the columns so that $U_1=\min_i U_i$. Set $q=g_{13}/v_3$. By~\eqref{eq:divisibility}, both $q$ and $N/g_{23}$ are positive integers. By~\eqref{eq:geometry-U}--\eqref{eq:geometry-C},
\[
 \log q=h(13)-h(3)=U_1+C_{12}=U_1+P_{12}-\tau.
\]
In particular, $0\le U_1<U_1-\tau\le\log q$. Take $Y$ uniform on $\Z_q$ and, independently, take $W$ uniform on any $N/g_{23}=2^{U_1}$ elements of $\Z_q$.

Choose $V$ on $\Z_q$ independent of $(Y,W)$ so that, with $S=V+W$ in $\Z_q$,
\begin{equation}\label{eq:geo-noise}
 H(S)=U_1-\tau.
\end{equation}
Indeed, let the distribution of $V$ be a mixture of a point mass at zero and the uniform distribution on $\Z_q$. As the weight of the uniform distribution increases from zero to one, $H(S)$ varies continuously from $H(W)=U_1$ to $\log q$. This proves existence, including the endpoint $P_{12}=0$.

Let $h'$ be the entropy function of
\[
 (X'_1,X'_2,X'_3)=(Y+S,Y,V),
\]
and use primes for the linear forms evaluated at $h'$. Since $Y$ is uniform and independent of $(V,W)$, so is $Y+S$. Thus $P'_{13}=P'_{23}=0$. Since $H(Y+S\mid Y)=H(S)$ and $H(Y+S\mid Y,V)=H(W)$, \eqref{eq:geo-noise} gives
\[
 P'_{12}=\log q-H(S)=P_{12},\qquad
 C'_{12}=\log q-H(W).
\]
Consequently $\tau'=P'_{12}-C'_{12}=H(W)-H(S)=\tau$.

Given $Y,V$, the uncertainty in $Y+S$ is $H(W)$. Given $Y+S,V$, recovering $Y$ is equivalent to recovering $W$, which is independent of this pair. Hence $U'_1=U'_2=H(W)=U_1$. The pair $(Y+S,Y)$ determines $(S,Y)$ and conversely. Since $Y$ is independent of $(V,S)$ and $V,W$ determine each other given $S$,
\[
 U'_3=H(V\mid S,Y)=H(V\mid S)=H(W\mid S)\le U_1.
\]
Subtracting~\eqref{eq:geo-rank-two} for $h'$ from the same decomposition for $h$ gives
\[
 h-h'=(U_2-U_1)\ra_2+(U_3-U'_3)\ra_3
       +P_{13}\ra_{13}+P_{23}\ra_{23}.
\]
All coefficients are nonnegative by the choice of $U_1$ and the elemental inequalities. Appending independent variables as in the first paragraph gives exactly $h$ on all seven nonempty subsets. Undoing the permutation completes the proof.
\end{proof}

\emph{Relation to the two-dimensional criterion.}
Suppose $\tau<0$ and put $b=-\tau$. The known criterion for the face generated by $\ra_{12}$ and $\mathbf u$~\cite{Matus2006,ChenYeung2012}, in the form stated in~\cite[Th.~2, eq.~(17)]{ThakorSaleem2022}, gives
\[
 P_{12}\ra_{12}+b\mathbf u\in\Gamma_3^*
 \quad\Longleftrightarrow\quad
 P_{12}+b\ge\log\lceil 2^b\rceil.
\]
If $U_1=\min_i U_i=0$, then $P_{12}+b=\log(g_{13}/v_3)$. The ratio is an integer by~\eqref{eq:divisibility}, and $P_{12}\ge0$ makes it at least $2^b$. The criterion therefore applies, and one can realize the remaining rank-one terms in~\eqref{eq:geo-rank-two} by appending independent variables. When every $U_i$ is positive, the integer ratio gives $U_1+P_{12}+b=\log(g_{13}/v_3)$ instead. The construction above uses the available conditional entropy $U_1$ in the noise variable $W$ and treats both cases at once. This is how the divisibilities yield exact entropicity without assuming that $\log g$ lies on a particular face.

For a set $\Theta$ of level functions, write $\log\Theta=\{\log g:g\in\Theta\}$. The opening example, Theorem~\ref{thm:entropic} and the relation between the entropy and polymatroidal regions in Section~\ref{sec:preliminaries} give
\[
 \log\Theta_3^*\subsetneq\log\Theta_3\subsetneq\Gamma_3^*
 \subsetneq\overline{\Gamma_3^*}=\Gamma_3.
\]
To see that the middle inclusion is strict, take the Bernoulli variable $W$ from Section~\ref{sec:problem} and two constants. Their entropy function is $\log(3/2)\ra_1$, whose first coordinate cannot be the logarithm of a positive integer. No inequality valid for all entropy functions can exclude an admissible three-column profile. The covering in Theorem~\ref{thm:slices} imposes the additional requirements on support sizes and multiplicities.

\Needspace{10\baselineskip}
\subsection{Geometry of Type B Profiles}\label{sec:geo-B}

Table~\ref{tab:ratios} specializes~\eqref{eq:geometry-U}--\eqref{eq:geometry-C} to the two families in Sections~\ref{sec:B} and~\ref{sec:C}. Each ratio equal to one contributes a row to the matrix $A_0$ of Proposition~\ref{prop:smallest-face}.

\begin{table}[!htb]
\centering\small
\caption{Arguments of the logarithms in the nine elemental forms, in the order indicated in each row. A ratio of one means that the corresponding inequality holds with equality.}\label{tab:ratios}
\begin{tabular}{@{}lcc@{}}
\toprule
Forms & Type B & Type C\\
\midrule
$U_1,U_2,U_3$ & $K/c,\ K/b,\ K/a$ & $K/c,\ K/b,\ K/a$\\
$P_{12},P_{13},P_{23}$ & $p/a,\ q/b,\ r/c$ & $m/a,\ m/b,\ m/c$\\
$C_{23},C_{13},C_{12}$ & $abr/K,\ acq/K,\ bcp/K$ & $ab/K,\ ac/K,\ bc/K$\\
\bottomrule
\end{tabular}
\end{table}

For the type~B profile in~\eqref{eq:B}, substitution gives
\[
 \tau=\log\frac{K}{abc}.
\]
Thus the range $K\le abc$ of the balanced offsets in Theorem~\ref{thm:Boffset} is precisely $\tau\le0$. For pairwise coprime factors, Corollary~\ref{cor:coprime-cyclic} shows that this is also the exact range for a realization invariant under the simultaneous cyclic shift. The hyperplane $\tau=0$ meets the interior of $\Gamma_3$. For instance, $(p,q,r;a,b,c,K)=(2,3,5;1,2,2,4)$ gives $K=abc$ and all nine ratios in Table~\ref{tab:ratios} are strictly greater than one.

When $K>abc$, the first case of the proof of Theorem~\ref{thm:entropic} gives an entropy function for every admissible profile of the form~\eqref{eq:B}, even if $p,q,r$ have common divisors. For type~B, Theorem~\ref{thm:main} decides realizability for $K\le3$, while Theorems~\ref{thm:linear-iiib} and~\ref{thm:max-all} give sufficient conditions on the factors for larger $K$. Even the smallest face containing $\log g$ can admit both outcomes.

\Needspace{9\baselineskip}
\begin{example}[Two profiles on the same facet]\label{ex:geo-B}
Let $a=b=c=1$, $K=3$ and $(p,q,r)=(3,5,7)$ or $(3,5,8)$. Both logarithms satisfy $\tau=\log3$ and $C_{12}=\log(p/3)=0$. The other eight elemental forms are positive. Thus both points lie in the relative interior of the same six-dimensional facet. With column~$3$ indexing the slices, the equality $C_{12}=0$ forces each slice to be a $K_{3,3}$ in any realization. By Theorem~\ref{thm:main}, the required threefold covering exists for $(3,5,8)$ and is impossible for $(3,5,7)$.
\end{example}

\Needspace{11\baselineskip}
\subsection{Geometry of Type C Profiles}\label{sec:geo-C}

For the type~C profile in~\eqref{eq:C}, the interaction information is
\[
 \tau=\log\frac{mK}{abc}.
\]
When $b=c=d$ and $K=ad$, we obtain $\tau=\log(m/d)$ and $C_{23}=C_{13}=0$. Hence the entire family studied in Theorems~\ref{thm:qua-parts} and~\ref{thm:qua-eventual} lies on the five-dimensional face in Table~\ref{tab:face-covers} corresponding to two conditional independences. Theorem~\ref{thm:qua-parts} determines which sizes $m$ admit the required covering by unions of components. Theorem~\ref{thm:qua-eventual} determines when every sufficiently large $m$ does.

Type~C profiles can also lie in the interior of $\Gamma_3$. For $(m,a,b,c,K)=(4,3,3,3,6)$, all nine ratios in Table~\ref{tab:ratios} exceed one. Proposition~\ref{prop:smallD} gives a realization.

\Needspace{12\baselineskip}
\emph{Symmetric profiles.}
For $(m,m,m;md,md,md;md\ell)$ the three groups of elemental forms reduce to
\[
 U_i=\log\ell,\qquad P_{ij}=\log(m/d),\qquad C_{ij}=\log(d/\ell).
\]
At the endpoint multiplicities the decompositions become
\begin{align*}
 \ell=1:\quad &h=\log(m/d)\ra_{123}+\log d\,\mathbf u,\\
 \ell=d:\quad &h=\log(m/d)\ra_{123}+\log d\sum_i\ra_i .
\end{align*}
At $\ell=1$ and $m>1$, the normalized vector $h/h(123)$ lies on the dotted segment in Fig.~\ref{fig:tight}. For $1<d<m$ both coefficients are positive, so $h$ lies in the relative interior of the tight face. At $\ell=d$ and $1<d<m$, the smallest face is the four-dimensional face of three conditional independences. Corollary~\ref{cor:geo-blocks} requires $t=m/d$ to be an integer, recovering the criterion $d\mid m$ in Proposition~\ref{prop:smallD}.

For $1<\ell<d<m$ all nine forms are positive. Even in this range, Theorem~\ref{thm:symmetric-near} gives obstructions to realizability. Theorem~\ref{thm:all-symmetric} characterizes when \emph{every} multiplicity below $d$ is attainable. The following example distinguishes that question from the one for an individual multiplicity.

\Needspace{8\baselineskip}
\begin{example}[Two profiles in the interior]\label{ex:geo-C}
Fix $m=6$ and $d=4$. Both $\ell=2$ and $\ell=3$ give points in the interior of $\Gamma_3$. In both cases Theorem~\ref{thm:slices} requires a $4$-regular bipartite graph on two sets of six vertices. Each slice has four nonisolated vertices on each side, all of degree $\ell$, and each edge must occur in $\ell$ slices. The eight offsets in Section~\ref{sec:small-extra} give such a covering for $\ell=2$. For $\ell=3$, Theorem~\ref{thm:symmetric-near}(i) with $k=1$ excludes a covering since $6=1\cdot4+2$ and $2>1$.
\end{example}

\emph{Classification through alphabet size nine.}
All $357$ profiles in Theorem~\ref{thm:small-equal} have entropic logarithms by Theorem~\ref{thm:entropic}. Table~\ref{tab:face-dimensions} groups them by the dimension of the smallest face. To obtain the counts, enumerate the profiles as in Section~\ref{sec:small-cover}. For each tuple, select the rows of $A_0$ by testing the type~C ratios in Table~\ref{tab:ratios} for equality to one, compute $7-\operatorname{rank} A_0$ over the rationals, and apply the three exclusions of Theorem~\ref{thm:small-equal}.

\begin{table}[!htbp]
\centering\small
\caption{Type~C profiles with $m\le9$ by dimension of the smallest face of $\Gamma_3$ containing $\log g$, up to column permutation.}\label{tab:face-dimensions}
\setlength{\tabcolsep}{11pt}
\begin{tabular}{@{}crrr@{}}
\toprule
$\dim F(\log g)$ & Admissible & Realizable & Unrealizable\\
\midrule
0 & 1 & 1 & 0\\
1 & 16 & 16 & 0\\
2 & 8 & 8 & 0\\
3 & 42 & 42 & 0\\
4 & 116 & 94 & 22\\
5 & 93 & 45 & 48\\
6 & 12 & 10 & 2\\
7 & 69 & 61 & 8\\
\midrule
Total & 357 & 277 & 80\\
\bottomrule
\end{tabular}
\end{table}

The $70$ exclusions in Theorem~\ref{thm:small-equal}(i) split according to whether $a=b$. For $22$ profiles, $a=b=c$ and all three $C_{ij}$ vanish, giving dimension four. For the other $48$, $a<b=c$ and only $C_{23}$ and $C_{13}$ vanish, giving dimension five. The two exceptions in part~(iii) have only $C_{23}=0$, giving dimension six. All eight exclusions in part~(ii), including the one in Example~\ref{ex:geo-C}, lie in the interior. Thus in each dimension from four through seven, both outcomes occur.

All $80$ unrealizable profiles have $\tau>0$. In parts~(i) and~(iii), $K=ab$ and $c<m$, so $\tau=\log(m/c)>0$. In part~(ii), $m\ge d+2$ and $d\ge4$ imply $m(d-1)>d^2$, giving $\tau=\log(m(d-1)/d^2)>0$. Hence the construction for $\tau\ge0$ in Section~\ref{sec:entropic-proof} suffices for all $80$.

\Needspace{18\baselineskip}
\section{Exact Feasibility and Counting}\label{sec:exact}
Sections~\ref{sec:B} and~\ref{sec:C} give realizability criteria for families of profiles. Here we fix an admissible profile $\profile$ with arbitrary alphabet sizes $\vv$. Sections~\ref{sec:count-covers} and~\ref{sec:count-binary} give two finite tests based on Theorem~\ref{thm:slices}. The first groups identical slices in a graph covering, and the second determines their entries directly. Section~\ref{sec:count-exact} counts labeled realizing supports by extracting a constant term and by assigning slices to symbols. Sections~\ref{sec:count-B} and~\ref{sec:count-C} apply these results to types~B and~C.

Throughout this section, $C(\profile)$ denotes the number of subsets of $[v_1]\times[v_2]\times[v_3]$ realizing $\profile$. We keep the columns and symbol labels fixed and disregard row order. Thus distinct supports related by symbol permutations are counted separately. We use $\rho_i=N/v_i$ and $\lambda_{ij}=N/g_{ij}$ as in~\eqref{eq:rho-lambda}. The indices $x,y,z$ range over $[v_1],[v_2],[v_3]$, respectively.

\subsection{Enumeration of Graph Coverings}\label{sec:count-covers}
Let $\mathcal H$ be the set of matrices in $\{0,1\}^{v_1\times v_2}$ satisfying condition~(i) of Theorem~\ref{thm:slices}. Each has exactly $g_{13}/v_3$ nonzero rows of sum $\lambda_{13}$ and $g_{23}/v_3$ nonzero columns of sum $\lambda_{23}$. The rows and columns retain their labels. For $H\in\mathcal H$, let $m_H$ count the symbols $z$ for which $B_z=H$.

\Needspace{10\baselineskip}
\begin{proposition}[Enumeration of slice multisets]\label{prop:count-covers}
An admissible profile $\profile$ is realizable if and only if there are multiplicities $(m_H)_{H\in\mathcal H}$ and a $v_1\times v_2$ matrix $U$ satisfying
\begin{equation}\label{eq:sliceILP}
 \begin{gathered}
 m_H\in\Z_{\ge0}\ (H\in\mathcal H),\qquad U_{xy}\in\{0,1\},\\
 \sum_{H\in\mathcal H}m_H=v_3,\qquad
 \sum_{H\in\mathcal H}m_H H_{xy}=\lambda_{12}U_{xy},\\
 \sum_y U_{xy}=g_{12}/v_1,\qquad
 \sum_x U_{xy}=g_{12}/v_2.
 \end{gathered}
\end{equation}
\end{proposition}

\begin{proof}
In a covering as in Theorem~\ref{thm:slices}, grouping equal terms in $\sum_z B_z=\lambda_{12}U$ gives~\eqref{eq:sliceILP}. Conversely, assign $m_H$ copies of each $H$ to the $v_3$ symbols of column~$3$, one slice per symbol. Membership in $\mathcal H$ gives condition~(i) of Theorem~\ref{thm:slices}, and~\eqref{eq:sliceILP} gives conditions~(ii) and~(iii).
\end{proof}

There are $\binom{|\mathcal H|+v_3-1}{v_3}$ multisets to test. For each one, the covering equation determines $U$ uniquely. It suffices to divide $\sum_Hm_H H$ by $\lambda_{12}$ and check that the result is binary and has the required row and column sums.

\subsection{A Binary Feasibility Criterion}\label{sec:count-binary}
A support is also a three-way binary table. In the classical problem with prescribed two-dimensional margins, each entry of each margin is given in advance~\cite{DeLoeraOnn2004}. Here each entry in margin $ij$ can be either zero or $\lambda_{ij}$, and the locations of the positive entries must be found. The singleton constraints impose the required degrees on those locations.

We can avoid listing $\mathcal H$ by writing $(B_z)_{xy}=X_{xyz}$ in Theorem~\ref{thm:slices}. Let $X\in\{0,1\}^{v_1\times v_2\times v_3}$ indicate the full support. Let $U,V,W$ be binary matrices of sizes $v_1\times v_2$, $v_1\times v_3$, $v_2\times v_3$, respectively, indicating the three pair supports.

\Needspace{11\baselineskip}
\begin{proposition}[Binary feasibility]\label{prop:count-binary}
An admissible profile $\profile$ is realizable if and only if the following system has a binary solution $(X,U,V,W)$. The number of solutions is $C(\profile)$.
\begin{align}
 \sum_z X_{xyz}&=\lambda_{12}U_{xy},&
 \sum_y X_{xyz}&=\lambda_{13}V_{xz},\label{eq:binary-fibers}\\
 \sum_x X_{xyz}&=\lambda_{23}W_{yz},& &\nonumber\\
 \sum_yU_{xy}&=g_{12}/v_1,&
 \sum_xU_{xy}&=g_{12}/v_2,\label{eq:binary-U}\\
 \sum_zV_{xz}&=g_{13}/v_1,&
 \sum_xV_{xz}&=g_{13}/v_3,\label{eq:binary-V}\\
 \sum_zW_{yz}&=g_{23}/v_2,&
 \sum_yW_{yz}&=g_{23}/v_3.\label{eq:binary-W}
\end{align}
\end{proposition}

\begin{proof}
Every realizing support gives a solution by projection counting. Conversely, the first equality in~\eqref{eq:binary-fibers} gives $\sum_z B_z=\lambda_{12}U$, and~\eqref{eq:binary-U} gives the degrees of the union. For each $z$, the row and column sums of $B_z$ are $\lambda_{13}V_{xz}$ and $\lambda_{23}W_{yz}$ by~\eqref{eq:binary-fibers}. Equations~\eqref{eq:binary-V} and~\eqref{eq:binary-W} give exactly $g_{13}/v_3$ nonzero rows and $g_{23}/v_3$ nonzero columns. Theorem~\ref{thm:slices} now gives a realizing support. Since $X$ determines $U,V,W$ uniquely by~\eqref{eq:binary-fibers}, this correspondence is bijective.
\end{proof}

A mixed-integer solver can produce a candidate support whose projection counts can be checked by exact integer arithmetic. The exclusions in our classifications follow from combinatorial arguments, including the finite enumeration in Theorem~\ref{thm:fivecover}.

\subsection{Exact Counting and Construction}\label{sec:count-exact}
Each entry of $X$ in Proposition~\ref{prop:count-binary} specifies whether a possible row belongs to the support. We encode these choices in a polynomial and impose the multiplicities in all three columns and all three pairs of columns by extracting a single coefficient.

Work over $\mathbb Z$ with commuting indeterminates $s_x,t_y,u_z$ for symbols and $p_{xy},q_{xz},r_{yz}$ for pairs. Define the polynomial
\begin{equation}\label{eq:countF}
 F=\prod_{x,y,z}
       \big(1+s_xt_yu_zp_{xy}q_{xz}r_{yz}\big),
\end{equation}
with one factor per possible row. Define the Laurent polynomial
\begin{equation}\label{eq:countW}
 \begin{aligned}
 W_{\profile}={}&
 \prod_xs_x^{-\rho_1}\prod_yt_y^{-\rho_2}\prod_zu_z^{-\rho_3}\\[-2pt]
 &\cdot\prod_{x,y}(1+p_{xy}^{-\lambda_{12}})
       \prod_{x,z}(1+q_{xz}^{-\lambda_{13}})
       \prod_{y,z}(1+r_{yz}^{-\lambda_{23}}).
 \end{aligned}
\end{equation}
The constant-term operator $\CT$ maps a Laurent polynomial in all these indeterminates to its integer coefficient of the monomial $1$.

\Needspace{9\baselineskip}
\begin{theorem}[Exact counting and construction]\label{thm:count}
For every $\profile\in\Theta_3(\vv)$, the integer
\begin{equation}\label{eq:countcriterion}
 C(\profile)=\CT\big(FW_{\profile}\big)
\end{equation}
counts the subsets of $[v_1]\times[v_2]\times[v_3]$ realizing $\profile$, with the symbol labels fixed.
In particular,
\[
 \profile\in\Theta_3^*(\vv)\quad\Longleftrightarrow\quad C(\profile)>0.
\]
If $C(\profile)>0$, a realizing support can be constructed by constant-term evaluations with at most $v_1v_2v_3$ decisions on whether to include a row.
\end{theorem}

\begin{proof}
In the expansion of $F$, choosing a row monomial selects that row and choosing $1$ omits it. Each choice of terms therefore specifies one labeled subset. The exponent of each symbol or pair indeterminate counts its occurrences in the subset.

For a contribution to the constant term of $FW_{\profile}$, the singleton factors of $W_{\profile}$ force each symbol in column $i$ to occur $\rho_i$ times. Thus the subset has $v_i\rho_i=N$ rows. For a pair in columns $i,j$, the corresponding factor of $W_{\profile}$ can cancel only exponents $0$ and $\lambda_{ij}$. Since $\lambda_{ij}>0$, exactly one choice cancels each allowed exponent. Summing the original exponents over these pairs gives $N$, so exactly $N/\lambda_{ij}=g_{ij}$ pairs occur.

Consequently each realizing support contributes once and every other subset contributes zero. If several subsets give the same monomial in $F$, its coefficient counts all of them.

For construction, process one row factor of $F$ at a time. With earlier choices fixed, the current constant term counts the realizing supports extending those choices. It is the sum of the two nonnegative counts obtained by fixing the next factor to $1$ or to its row monomial. Exclude the row if the first count is positive and include it otherwise. Starting from $C(\profile)>0$, this rule keeps the count positive. After at most $v_1v_2v_3$ decisions all factors are fixed and the selected rows form a realizing support.
\end{proof}

The constant term in~\eqref{eq:countcriterion} counts the binary solutions of Proposition~\ref{prop:count-binary} directly. In Proposition~\ref{prop:count-covers}, several labeled supports can give the same multiset. The following formula accounts for their multiplicities.

\Needspace{9\baselineskip}
\begin{corollary}[Counting by slice multiplicities]\label{cor:count-slices}
For every admissible profile $\profile$,
\begin{equation}\label{eq:count-slices}
 C(\profile)=\sum_{(m_H)}\frac{v_3!}{\displaystyle\prod_{H\in\mathcal H}m_H!},
\end{equation}
where the sum is over the multiplicity vectors for which~\eqref{eq:sliceILP} holds for some $U$.
\end{corollary}

\begin{proof}
For each feasible vector, the multinomial coefficient in~\eqref{eq:count-slices} counts the assignments of the slices to the $v_3$ labeled symbols. By Proposition~\ref{prop:count-covers}, each assignment gives a realizing support. Conversely, the support specifies the slice at every symbol and hence determines both the vector and the assignment.
\end{proof}

Thus~\eqref{eq:sliceILP} and~\eqref{eq:binary-fibers}--\eqref{eq:binary-W} are feasible exactly when the common value of~\eqref{eq:countcriterion} and~\eqref{eq:count-slices} is positive. Neither formula guarantees polynomial running time. A search that times out without finding a support leaves realizability undecided.

\Needspace{21\baselineskip}
\begin{table}[!htb]
\centering\small
\caption{Exact counts of labeled supports for selected profiles. The pair levels are listed in the order $12,13,23$.}\label{tab:counts}
\begin{tabular}{@{}ccrr@{}}
\toprule
$(v_1,v_2,v_3)$ & $(g_{12},g_{13},g_{23})$ & $N$ & $C(\profile)$\\
\midrule
$(2,2,2)$ & $(2,2,2)$ & 2 & 4\\
$(2,2,2)$ & $(2,4,4)$ & 4 & 2\\
$(2,2,2)$ & $(4,4,4)$ & 4 & 2\\
$(2,2,2)$ & $(4,4,4)$ & 8 & 1\\
$(2,3,3)$ & $(6,6,3)$ & 6 & 6\\
$(2,3,3)$ & $(6,6,6)$ & 6 & 12\\
$(2,3,3)$ & $(6,6,6)$ & 12 & 6\\
$(2,3,3)$ & $(6,6,9)$ & 18 & 1\\
$(3,3,3)$ & $(6,6,6)$ & 12 & 0\\
\bottomrule
\end{tabular}
\end{table}

To compute Table~\ref{tab:counts}, process the possible rows in a fixed order as in Theorem~\ref{thm:count}. At each step, partial choices with the same exponent vector admit the same completions, so we compute their completion count only once. Section~\ref{sec:count-C} explains the last entry.

Of the $2^{12}-1=4095$ nonempty subsets of a $2\times2\times3$ box, direct enumeration gives just three quasi-uniform supports using every symbol, two with profile $(2,2,3;2,6,6;6)$ and one with $(2,2,3;4,6,6;12)$.

\Needspace{10\baselineskip}
\subsection{Applications to Type B Profiles}\label{sec:count-B}
For type~B, each of the $qr$ slices has $bp$ and $cp$ nonisolated vertices of degrees $K/b$ and $K/c$, and every edge of the union occurs in $K/a$ slices (Table~\ref{tab:slice-special}). By Theorems~\ref{thm:Boffset} and~\ref{thm:main}, $C(\profile)>0$ for $K\le abc$ and all zeros are known for $K\le3$. For $K\ge4$, Theorem~\ref{thm:linear-iiib} guarantees positivity if $\min\{p,q,r\}\ge3K-1$. For fixed $K\ge2$, Theorem~\ref{thm:max-all} bounds the largest factor of any exception.

\Needspace{8\baselineskip}
\begin{corollary}[Computation of the type~B exceptions]\label{cor:count-exceptions}
For any fixed positive integer $K$, one can list all unrealizable admissible type~B profiles of multiplier $K$ up to column permutation and compute the least positive integer $R$ such that every admissible type~B profile of multiplier $K$ with $\max\{p,q,r\}\ge R$ is realizable.
\end{corollary}

\begin{proof}
For $K=1$ there are no exceptions by Theorem~\ref{thm:main}. For $K\ge2$, take $R(K)=(16K^2)^{20K+25}$ as in Corollary~\ref{cor:explicit-max}. Enumerate all pairwise coprime triples $p,q,r<R(K)$ and divisors $a,b,c$ of $K$ satisfying~\eqref{eq:Bconditions}. Proposition~\ref{prop:count-covers} decides each case by finite enumeration. The least threshold is one if the list of exceptions is empty and one plus the largest exceptional value of $\max\{p,q,r\}$ otherwise.
\end{proof}

Theorem~\ref{thm:Boffset} gives a realization for each of the seven profiles at $(2,3,6)$ in Section~\ref{sec:B}. Table~\ref{tab:count-B} gives their exact counts. Here $(p,q,r)=(1,2,3)$ and $a=1$, so the six slices cover each edge of the complete bipartite graph $K_{2,3}$ exactly $K$ times.

\begin{table}[!htb]
\centering\small
\caption{Labeled supports for the seven type~B profiles at $(2,3,6)$ with $a=1$. Each summand counts the assignments of one feasible slice multiset.}\label{tab:count-B}
\setlength{\tabcolsep}{10pt}
\begin{tabular}{@{}cccr@{}}
\toprule
$(b,c,K)$ & Feasible multisets & Assignments & $C(\profile)$\\
\midrule
$(1,1,1)$ & 1 & $6!$ & 720\\
$(1,2,2)$ & 1 & $6!$ & 720\\
$(1,3,3)$ & 1 & $6!/(3!)^2$ & 20\\
$(2,1,2)$ & 1 & $6!/(2!)^3$ & 90\\
$(2,2,2)$ & 3 & $90+720+90$ & 900\\
$(2,2,4)$ & 1 & $6!/(2!)^3$ & 90\\
$(2,3,6)$ & 1 & $6!/6!$ & 1\\
\bottomrule
\end{tabular}
\end{table}

In six cases $K=bc$, so each slice is a rectangle $A\times D$ with $A\subseteq[2]$, $D\subseteq[3]$, $|A|=b$ and $|D|=c$. The distinct choices of $A$ are disjoint for either value of $b$. Fix $A$. Each second symbol occurs in exactly $K$ rectangles of the form $A\times D$. For $c=1$ each singleton $D$ therefore occurs $K$ times, and for $c=3$ the only choice $D=[3]$ occurs $K$ times. For $c=2$ there are $3K/2$ rectangles for this $A$, of which $K/2$ omit each second symbol. This determines a unique multiset in each of the six cases. Corollary~\ref{cor:count-slices} gives the counts in Table~\ref{tab:count-B}.

For $(b,c,K)=(2,2,2)$ each slice is a matching $\{(0,i),(1,j)\}$ with $i,j\in[3]$ and $i\ne j$. Represent it by the arc $i\to j$. Each vertex has indegree and outdegree two, counting repetitions. If $0\to1$ occurs $u$ times, the indegree at $1$ forces $2\to1$ to occur $2-u$ times. Continuing around the triangle gives multiplicity $u$ on $0\to1\to2\to0$ and $2-u$ on the reverse cycle. Thus $u=0,1,2$ gives three multisets, contributing $6!/(2!)^3$, $6!$ and $6!/(2!)^3$ labeled supports, respectively.

\Needspace{11\baselineskip}
\subsection{Applications to Type C Profiles}\label{sec:count-C}
For a type~C profile~\eqref{eq:C}, the $m$ slices cover each edge of an $a$-regular bipartite graph $K/a$ times. Each slice has $b$ and $c$ nonisolated vertices of degrees $K/b$ and $K/c$, respectively (Table~\ref{tab:slice-special}). When $b=c=d$ and $K=ad$, Theorem~\ref{thm:qua-parts} decides positivity of $C(\profile)$ using partitions of $d$. The number of variables in that criterion depends only on $a,d$. Theorem~\ref{thm:qua-eventual} determines when this count is positive for every sufficiently large $m$.

For symmetric profiles with pair multiplicity $d-k$, where $k\ge1$ and $d\ge(k+1)^2$, Theorem~\ref{thm:symmetric-near} gives $C(\profile)>0$ exactly when $m$ is a sum of integers from $d$ to $d+k$, with repetition allowed. For $d\ge4$, Theorem~\ref{thm:all-symmetric} shows that positivity for multiplicity $d-1$ is equivalent to positivity for every multiplicity from $1$ to $d-1$. At the maximum multiplicity $d$, all three conditional independences hold. Theorem~\ref{thm:blocks} then forces every slice to coincide with a connected component of the union, apart from isolated vertices. Thus the union determines the entire multiset in Proposition~\ref{prop:count-covers}. This observation gives an exact count for arbitrary alphabet sizes under the same three conditional independences.

\Needspace{18\baselineskip}
\begin{proposition}[Counting under three conditional independences]\label{prop:count-blocks}
Let $\profile$ be an admissible profile satisfying~\eqref{eq:all-CI}. Let $t$ be the common ratio in~\eqref{eq:block-parameters} and $r_i=N/g_{jk}$ for $\{i,j,k\}=N_3$. Then
\begin{equation}\label{eq:count-blocks}
 C(\profile)=
 \begin{cases}
 \displaystyle\frac{v_1!\,v_2!\,v_3!}{t!\,(r_1!\,r_2!\,r_3!)^t}, & t\in\Z_{>0},\\[6pt]
 0, & \text{otherwise}.
 \end{cases}
\end{equation}
\end{proposition}

\begin{proof}
Theorem~\ref{thm:blocks} rules out nonintegral $t$. For integral $t$, the pair support graph for columns $1,2$ consists of $t$ disjoint copies of $K_{r_1,r_2}$. For $i=1,2$, partition $[v_i]$ into an ordered list of $t$ blocks of size $r_i$. Matching blocks in the same position gives the components. Each graph determines these matched blocks up to a simultaneous permutation of the $t$ positions. The number of possible graphs is therefore
\[
 \frac{1}{t!}\,\frac{v_1!}{(r_1!)^t}\,\frac{v_2!}{(r_2!)^t}.
\]
For each graph, Theorem~\ref{thm:blocks} requires exactly $r_3$ copies of each component as slices. Conversely, assigning these slices to the third symbols gives a union of Cartesian products as in~\eqref{eq:blocks-construction}, up to relabeling. By Corollary~\ref{cor:count-slices} each graph contributes $v_3!/(r_3!)^t$ labeled supports. Multiplication gives~\eqref{eq:count-blocks}.
\end{proof}

For example, the profile $(2,4,6;4,6,12;12)$ has two blocks of dimensions $1\times2\times3$. Equation~\eqref{eq:count-blocks} gives $2!\,4!\,6!/(2!\,(1!\,2!\,3!)^2)=120$ labeled supports.

For the symmetric profile $\profile=(m,m,m;md,md,md;md^2)$ with $1\le d\le m$, we have $r_1=r_2=r_3=d$ and $t=m/d$. Proposition~\ref{prop:count-blocks} gives
\[
 C(\profile)=
 \begin{cases}
 \displaystyle\frac{(m!)^3}{t!\,(d!)^{3t}}, & d\mid m,\\[6pt]
 0, & d\nmid m.
 \end{cases}
\]
For $(m,d)=(2,1),(2,2),(4,2),(6,3)$ the counts are $4$, $1$, $108$ and $4000$, respectively. For $(m,d)=(3,2)$ the count is zero since $2\nmid3$. This explains the last entry in Table~\ref{tab:counts}. The same profile $(3,3,3;6,6,6;12)$ appears in the introduction and is excluded by Theorem~\ref{thm:small-equal}(i). Among all $357$ admissible type~C profiles with $m\le9$ up to column permutation, Theorem~\ref{thm:small-equal} identifies the $277$ profiles with $C(\profile)>0$ and the $80$ with $C(\profile)=0$.

\Needspace{14\baselineskip}
\section{Verification and Open Problems}\label{sec:discussion}
Theorem~\ref{thm:slices} gives a common basis for two kinds of verification. In Section~\ref{sec:verify-positive} we check individual coverings from the rows of proposed supports. In Section~\ref{sec:verify-negative} we verify the exhaustive enumeration used to exclude $(3,5,7)$ in Theorem~\ref{thm:main}. Sections~\ref{sec:open-B}--\ref{sec:open-scale} pose four problems. Open Problem~\ref{op:largest} concerns type~B factors, Open Problems~\ref{op:common-size} and~\ref{op:symmetric-degree} concern equal alphabets, and Open Problem~\ref{op:scale-period} concerns scaling two alphabets.

\subsection{Verification of Realizing Supports}\label{sec:verify-positive}
The supplementary file \texttt{README.md} describes the verification programs. Running \texttt{verify\_all.py} checks the stored and generated supports, both enumerations in Section~\ref{sec:verify-negative} and the numerical examples in Sections~\ref{sec:count-exact}--\ref{sec:count-C}. In particular, \texttt{counting.py} compares the constant-term and slice counts in Tables~\ref{tab:counts} and~\ref{tab:count-B}. The program \texttt{latin\_trades.py} checks all $275$ choices of block counts in Corollary~\ref{cor:trade-four} for orders $4$ through $100$. The exclusion of $6,7,11$ follows from Theorem~\ref{thm:symmetric-near}, independently of these checks.

For each nonempty $A\subseteq N_3$, the supplementary programs check that the projection onto $A$ contains exactly $g_A$ distinct tuples, each occurring $N/g_A$ times. For $A=N_3$ this verifies that the rows are distinct. Fixing a third symbol $z$ gives a slice with $N/v_3$ edges. The counts for pairs $13$ and $23$ give the degrees $\lambda_{13}$ and $\lambda_{23}$ of its nonisolated vertices, and hence their numbers on the two sides. The count for pair $12$ gives the covering multiplicity $\lambda_{12}$. Together with the singleton counts in columns $1,2$, it gives the two degrees of the union. These are precisely conditions~(i)--(iii) of Theorem~\ref{thm:slices}.

Each verified support therefore gives a binary solution in Proposition~\ref{prop:count-binary} and proves $C(\profile)>0$ in Theorem~\ref{thm:count}. Table~\ref{tab:verification} records one support per verified profile. For comparison, Table~\ref{tab:count-B} counts \emph{all} labeled supports of each of seven profiles.

\begin{table}[!htb]
\centering\small
\caption{Verification of realizing supports. The families overlap. The $K=3$ sample consists of selected examples. For both families of Theorem~\ref{thm:two-three-family}, $r\le59$ and $\gcd(r,6)=1$.}\label{tab:verification}
\setlength{\tabcolsep}{5pt}
\begin{tabular*}{.99\linewidth}{@{\extracolsep{\fill}}llrrrr@{}}
\toprule
Family & Result & Admissible & Supports & Rows & Projections\\
\midrule
Type~B, $\vv=(6,10,15)$ & Corollary~\ref{thm:Bcomplete} & 52 & 50 & $11\,490$ & 350\\
Type~B, $K=3$ (selected) & Theorem~\ref{thm:main} & --- & 17 & $15\,450$ & 119\\
Type~B, $(1,1,c,2c)$ & Theorem~\ref{thm:two-three-family} & 290 & 112 & $261\,480$ & 784\\
Type~B, $(1,2,2d,6d)$ & Theorem~\ref{thm:two-three-family} & 190 & 49 & $187\,236$ & 343\\
Type~C, $m\le9$ & Theorem~\ref{thm:small-equal} & 357 & 277 & $31\,466$ & $1\,939$\\
\bottomrule
\end{tabular*}
\end{table}

\Needspace{7\baselineskip}
For the two families of Theorem~\ref{thm:two-three-family}, the tuples in Table~\ref{tab:verification} give $(a,b,c,K)$ with $(p,q)=(2,3)$. For each $r\le59$ coprime to six, the admissible values of $c$ and $d$ range from one to $\lfloor r/2\rfloor$ and $\lfloor r/3\rfloor$, respectively, by~\eqref{eq:Bconditions}. Summing these bounds gives $290$ and $190$ profiles. For realizability, Theorem~\ref{thm:two-three-family} reduces the upper bounds to $\lfloor r/5\rfloor$ and $\lfloor r/10\rfloor$ and excludes $(r,d)=(13,1)$. The corresponding counts are
\[
 \sum_{\substack{1\le r\le59\\ \gcd(r,6)=1}}\left\lfloor\frac r5\right\rfloor=112,
 \qquad
 \sum_{\substack{1\le r\le59\\ \gcd(r,6)=1}}\left\lfloor\frac r{10}\right\rfloor-1=49.
\]
Each of these supports has $6rK$ rows. The case $r=5$ and $(a,b,c,K)=(1,1,1,2)$ also occurs in Corollary~\ref{thm:Bcomplete}. For the separate sample at $K=3$, the program \texttt{check\_csv.py} reads the $17$ stored supports and checks all $17\cdot7=119$ projections.

For type~C we count profiles up to column permutation. The $277$ supports comprise $231$ from Section~\ref{sec:small-general} and $46$ from Section~\ref{sec:small-extra}. The $70+8+2=80$ exclusions follow from the arguments in Sections~\ref{sec:equal-obstructions} and~\ref{sec:small-exclude}, as summarized in Table~\ref{tab:small-methods}.

\Needspace{12\baselineskip}
\subsection{Verification of the Nonexistence Proof for \texorpdfstring{$(3,5,7)$}{(3,5,7)}}\label{sec:verify-negative}
For $a=b=c=1$, $K=3$ and $(p,q,r)=(3,5,7)$, the profile is
\[
 \profile=(15,21,35;105,105,105;315).
\]
By Theorem~\ref{thm:slices}, its realization requires a bipartite graph with $15$ left vertices of degree seven and $21$ right vertices of degree five. Each of the $35$ slices is a copy of $K_{3,3}$ after isolated vertices are removed, and each edge must occur in three slices.

The proof of Theorem~\ref{thm:fivecover} forms the auxiliary graph $H$ on the $15$ left vertices by joining vertices with a common right neighbor. It enumerates the possible local records at each vertex of $H$. The program \texttt{verify\_35r.py} enumerates ordered degree sequences and adjacency matrices. The independent program \texttt{independent\_357.py} adjoins edges successively and identifies isomorphic multigraphs. Both give $102$ distinct initial records and then $22$, $6$ and $2$ after successive rounds of deletion. Every record of an actual covering survives each round, since the record at the opposite end of each edge supplies the required reverse entry.

The two remaining records describe vertices of degrees six and eight in $H$. Both implementations give the same neighbor counts. Each vertex of degree six has two neighbors of degree eight, and each vertex of degree eight has seven neighbors of degree six. Writing $n_6,n_8$ for the sizes of the two classes and counting edges between them gives
\[
 2n_6=7n_8,\qquad n_6+n_8=15.
\]
The first equality forces $9\mid n_6+n_8$, contradicting the second. This completes the exclusion used in Section~\ref{sec:finish}. The contradiction depends on the exhaustive local enumeration. A failed search for a cyclically invariant support or a numerical report of infeasibility would not suffice.

\Needspace{11\baselineskip}
\subsection{The Optimal Bound on the Largest Factor for Type B Profiles}\label{sec:open-B}
For each positive integer $K$, let $R_{\min}(K)$ be the least positive integer $R$ such that every admissible type~B profile with multiplier $K$ and $\max\{p,q,r\}\ge R$ is realizable. Theorem~\ref{thm:max-all} guarantees such a bound for $K\ge2$, and Corollary~\ref{cor:count-exceptions} gives a finite procedure to determine the least one. By Theorem~\ref{thm:main},
\[
 R_{\min}(1)=R_{\min}(2)=1,\qquad R_{\min}(3)=18,
\]
since the largest factor among the five exceptions at $K=3$ is $17$.

For $K\ge4$, Theorems~\ref{thm:Boffset} and~\ref{thm:linear-iiib} restrict the exceptions to $K>abc$ and $\min\{p,q,r\}\le3K-2$. Corollary~\ref{cor:explicit-max} gives $R_{\min}(K)\le(16K^2)^{20K+25}$. At $K=4$, take $(p,q,r)=(2,3,7)$ and $(a,b,c)=(1,1,2)$. This profile satisfies~\eqref{eq:Bconditions} but fails the condition $r\ge5c$ in Theorem~\ref{thm:two-three-family}. Hence $R_{\min}(4)\ge8$.

\begin{openproblem}\label{op:largest}
Determine $R_{\min}(4)$. Is $R_{\min}(K)$ bounded above by a polynomial in $K$? More generally, determine its asymptotic order as $K$ tends to infinity.
\end{openproblem}

\Needspace{12\baselineskip}
\subsection{Realizable Alphabet Sizes for Type C Profiles}\label{sec:open-C}
Fix positive integers $a,b,c,K$. For each positive integer $m$, write
\[
 \profile_m=(m,m,m;ma,mb,mc;mK),\qquad
 \mathcal M(a,b,c,K)=\{m\ge1:\profile_m\text{ is realizable}\}.
\]
For $1\le a\le d$, Theorems~\ref{thm:qua-parts} and~\ref{thm:qua-eventual} concern $\mathcal M(a,d,d,ad)=\mathcal M(a,d)$. Sections~\ref{sec:qua-short} and~\ref{sec:qua-large} determine this set.

The singleton and pair multiplicities $K,K/a,K/b,K/c$ are independent of $m$. By Proposition~\ref{prop:disjoint-union}, disjoint unions of the coverings in Theorem~\ref{thm:slices} give closure under addition. For $m,n\in\mathcal M(a,b,c,K)$,
\begin{equation}\label{eq:union-count}
 C(\profile_{m+n})\ \ge\
 \binom{m+n}{m}^{\!2}C(\profile_m)C(\profile_n).
\end{equation}
Fix the first $m$ symbols of column~$1$ for the first support. Choose its $m$ symbols independently in the other two columns and use the complementary alphabets for the second support. The first coordinate separates the two supports in their union, so all choices in~\eqref{eq:union-count} give distinct labeled supports.

\Needspace{14\baselineskip}
The next argument uses least representatives of residue classes, as in the Ap\'ery set of a numerical semigroup~\cite{Rosales2009}. We work with positive sizes, so we take the least \emph{positive} representative also in the zero class.

\begin{proposition}[Counting realizable alphabet sizes]\label{prop:realizable-sizes}
Suppose that $S=\mathcal M(a,b,c,K)$ is nonempty. Let $D=\gcd S$ and fix $s\in S$. The residues of $S$ modulo $s$ are precisely $jD$ for $j\in[s/D]$. Let $u_j$ be the least positive member of $S$ in residue class $jD$ modulo $s$. These $u_j$ generate $S$ under addition. For each positive integer $L$,
\begin{equation}\label{eq:size-count}
 \big|\{m\in S:m\le L\}\big|
 =\sum_{j=0}^{s/D-1}\max\left\{0,1+\left\lfloor\frac{L-u_j}{s}\right\rfloor\right\}.
\end{equation}
Every sufficiently large positive multiple of $D$ belongs to $S$, and $D$ is the least eventual period of membership in $S$.
\end{proposition}

\begin{proof}
The residues of $S$ form a subgroup of $\Z_s$ because they are closed under addition and each residue has finite order. This subgroup is the image modulo $s$ of the subgroup of $\Z$ generated by $S$, namely $D\Z$. Since $D\mid s$, its distinct representatives are $jD$ for $j\in[s/D]$.

By minimality of $u_j$ and closure under addition, the members in class $jD$ are exactly $u_j+qs$ for $q\in\Z_{\ge0}$. Since $u_0=s$, these progressions prove the generating assertion. Counting their terms gives~\eqref{eq:size-count}. Every positive multiple of $D$ exceeding $\max_j u_j-s$ lies in one of them. Thus $D$ is an eventual period. For any eventual period $e$, take a sufficiently large multiple $m$ of $D$. Then $m,m+e\in S$, so $D\mid e$.
\end{proof}

For example, Theorem~\ref{thm:qua-short} gives the generators $6,8,9,10$ for $\mathcal M(2,6,6,12)$. Taking $s=6$ and $D=1$ gives
\[
 (u_0,u_1,u_2,u_3,u_4,u_5)=(6,19,8,9,10,17).
\]
The largest missing size is $19-6=13$. Equation~\eqref{eq:size-count} gives exactly $L-8$ realizable sizes up to $L$ for every $L\ge14$.

Proposition~\ref{prop:realizable-sizes} separates the existence of a finite generating set from its computation. If nonemptiness and $D$ are known, the tests in Section~\ref{sec:exact} find a first member $s$ and then the least representatives of the $s/D$ occurring classes. Without this information, a finite sequence of failed tests need not rule out larger sizes.

\begin{openproblem}\label{op:common-size}
Given $a,b,c,K$, decide whether $\mathcal M(a,b,c,K)$ is empty. If it is nonempty, compute its greatest common divisor and a finite generating set. For a given modulus, determine the least member of each occurring residue class.
\end{openproblem}

\Needspace{12\baselineskip}
For symmetric profiles with multiplicity $d-k$, fix a positive integer $k$. Let $d_0(k)$ be the least integer greater than $k$ such that, for every $d\ge d_0(k)$ and $m\ge d$,
\[
 m\in\mathcal M(d,d,d,d(d-k))
 \quad\Longleftrightarrow\quad
 m\in\langle d,d+1,\ldots,d+k\rangle.
\]
Theorem~\ref{thm:symmetric-near} gives $d_0(k)\le(k+1)^2$. For $k=1$, this bound is sharp. Proposition~\ref{prop:smallD} gives a realization at $m=5$, $d=3$ and $\ell=2$, although $5\notin\langle3,4\rangle$. Thus $d_0(1)=4$, the first degree covered by Theorem~\ref{thm:all-symmetric}.

Theorem~\ref{thm:small-equal} gives two further lower bounds. At $m=9$ the symmetric profiles with $(d,\ell)=(6,4)$ and $(5,2)$ are realizable. Yet $9$ belongs to neither $\langle6,7,8\rangle$ nor $\langle5,6,7,8\rangle$. Hence
\[
 7\le d_0(2)\le9,\qquad 6\le d_0(3)\le16.
\]

\begin{openproblem}\label{op:symmetric-degree}
Determine $d_0(k)$ for $k\ge2$. For which $k$ is the bound $d_0(k)\le(k+1)^2$ sharp?
\end{openproblem}

\Needspace{12\baselineskip}
\subsection{The Least Eventual Period Under Scaling}\label{sec:open-scale}
In Section~\ref{sec:open-C} all three alphabets vary together. We now fix the first alphabet of an admissible profile $\profile$ and consider the profiles
\[
 \profile^{(t)}=(v_1,tv_2,tv_3;tg_{12},tg_{13},tg_{23};tN),
 \qquad t\in\Z_{>0}.
\]
Applying Theorem~\ref{thm:slices} in the column order $(2,3,1)$ gives $v_1$ slices on the other two alphabets. The number of slices covering each edge is $N/g_{23}$, independently of $t$. As shown in Section~\ref{sec:scale-graph}, the possible local patterns stay fixed. Theorem~\ref{thm:scale} determines the least eventual period $\delta(\profile)$ from the integer matrix of these patterns and gives, for all sufficiently large $t$,
\[
 C(\profile^{(t)})>0\quad\Longleftrightarrow\quad \delta(\profile)\mid t.
\]

By Corollary~\ref{cor:scale-type-b}, every admissible type~B profile has least eventual period one. For instance, the profile excluded in Section~\ref{sec:verify-negative} has $C(\profile)=0$, yet Example~\ref{ex:scale-357} gives $C(\profile^{(t)})>0$ for every $t\ge2$. Proposition~\ref{prop:period} shows that every positive integer occurs as a least eventual period, even when the initial profile has equal alphabet sizes.

\begin{openproblem}\label{op:scale-period}
Can one compute $\delta(\profile)$ directly from the seven levels of $\profile$ without constructing the integer matrix of local patterns?
\end{openproblem}

\Needspace{12\baselineskip}
\emph{Conclusion.}
Theorem~\ref{thm:entropic} separates exact entropicity from quasi-uniform realizability. The logarithm of every admissible three-column profile is entropic. The example in Section~\ref{sec:problem} shows that such a profile can still fail the covering criterion of Theorem~\ref{thm:slices}. The graph formulation provides a common way to construct, exclude and count realizing supports.

For type~B, Theorem~\ref{thm:main} gives the five exceptions through multiplier three, and Theorems~\ref{thm:linear-iiib} and~\ref{thm:max-all} bound the possible exceptions at each larger multiplier. For type~C, the component sizes determine the partition constraints under two conditional independences and the exact range of alphabet sizes near maximum pair multiplicity. These results yield the sharp order of the cutoff in Theorem~\ref{thm:qua-eventual} and the exclusion of $(3,4,11)$-Latin trades in Corollary~\ref{cor:trade-four}. For arbitrary alphabet sizes, Theorem~\ref{thm:scale} computes the least eventual period from signed combinations of local patterns. Determining realizability from the seven levels by a general arithmetic criterion remains open.

\section*{Acknowledgment}
\emph{AI disclosure.} Without AI assistance, the authors conceived the initial idea for this work, developed the decomposition of a profile's alphabet sizes into factors of types~A, B, and~C, and devised the cyclic construction in Section~\ref{sec:cyclic}.
The authors used OpenAI's ChatGPT to assist with all other aspects of the work, including developing the remaining constructions and proofs, writing and testing the verification programs, and organizing and editing the manuscript.

\end{document}